\pdfoutput=1

\documentclass[english]{article}

\usepackage[T1]{fontenc}
\usepackage[utf8]{inputenc}
\usepackage{lmodern}
\usepackage[english]{babel}
\usepackage{microtype}
\usepackage{threeparttable}
\usepackage{caption}
\usepackage{tcolorbox}
\tcbuselibrary{breakable}
\usepackage{amsmath, amssymb}
\usepackage{booktabs, longtable, array, calc}

\usepackage{algorithm}
\usepackage{algpseudocode}
\usepackage{float}

\usepackage{graphicx}
\usepackage{subcaption}

\usepackage{xcolor}
\definecolor{HermesOrange}{HTML}{F37021}

\usepackage[left=0.55in,right=0.55in,top=0.4in,bottom=0.5in,includeheadfoot]{geometry}

\usepackage{graphicx}
\usepackage{float}
\usepackage{booktabs}
\usepackage{multirow}
\usepackage{siunitx}

\usepackage{amsmath,amssymb}
\usepackage{amsthm}

\theoremstyle{remark}

\theoremstyle{definition}

\theoremstyle{plain}

\theoremstyle{plain}

\theoremstyle{plain}

\usepackage[numbers,sort&compress]{natbib}
\usepackage{animate}

\usepackage[hidelinks]{hyperref}

\makeatother
\title{Regularised Estimation in Partial Membership Models.}
\author{
  Jared N. Lakhani\\
  \texttt{jaredlakhani@gmail.com}
}
\date{} % You can also write a fixed date or leave blank 
\begin{document}
% \newgeometry{left=0.65in,right=0.65in,top=0.4in,bottom=0.5in,includeheadfoot}
\maketitle
\begin{abstract}
Partial membership models provide a flexible way to
describe individuals who exhibit characteristics of
several latent profiles. Their predictive performance,
however, can suffer when the assumed count or membership
distribution does not adequately describe the data.
We develop a practical framework for improving prediction
under model misspecification by adjusting the relative
influence of individual observations and population
membership patterns. Within a Poisson partial membership
model, we introduce two calibrated powers that control
the contribution of the count likelihood and the scaled
Dirichlet membership density. Both adjustments can be
applied without refitting the underlying model.
Simulation experiments demonstrate that substantial
predictive improvements are possible when counts exhibit
overdispersion, with further benefits observed under
excess zeros. In particular, strengthening the influence
of a correctly specified membership distribution can
improve prediction when the count distribution is
misspecified. An application to Bitcoin trading activity demonstrates
the practical value of the approach, with calibrated
membership estimation improving out-of-sample log
scores. These findings suggest that tempering can
improve prediction without requiring prior knowledge
of which model assumption is misspecified.

\end{abstract}

\section*{Introduction}

Multivariate count data often describe observations that
combine characteristics of several groups. A football
player, for example, may contribute to attacking and
defensive activities rather than belong entirely to one
role. Partial membership models represent this using
weights that sum to one. These weights describe how much
each latent profile contributes to an observation; they
are not simply probabilities of assigning the observation
to one group. For count data, \citet{Seri2025} develop a
Poisson partial membership model in which profile
intensities are combined through a weighted geometric
mean. This provides an interpretable link between profile
memberships and expected counts.\\

Estimating memberships requires more than specifying
the profiles. The model also describes how memberships
vary across the population. In this paper, we use a
scaled Dirichlet (SD) distribution for this purpose.
An individual's membership estimate therefore combines
two sources of information: their observed counts and
the membership patterns favoured by the population
distribution.\\

The effectiveness of this combination depends on how
well the model describes the data. For example, suppose
a football player records an unusually large number
of tackles. If the Poisson model understates the
variation in tackle counts, it may interpret this
observation as stronger evidence of a defensive role
than is warranted. Since the same memberships are
used to predict other activities, this can also affect
predictions of the player's remaining performance
measures. Similarly, an incorrectly specified membership
distribution may favour membership patterns that
poorly represent the individuals being studied.\\

This raises a natural question.
\emph{Can prediction be improved under model
misspecification by adjusting the relative influence
of individual observations and population membership
patterns?}\\

We investigate two approaches to this problem.
The first applies a power $\gamma$ to the fitted SD
membership density, while the second applies a power
$\beta$ to the count likelihood. Ordinary estimation
is recovered when both powers equal one. Increasing
$\gamma$ gives greater influence to membership patterns
favoured by the fitted population distribution, while
reducing $\beta$ gives less influence to the observed
counts. Both adjustments can therefore reduce the
sensitivity of membership estimates to unusually noisy
observations. The reverse adjustments are also possible
when supported by the calibration data. We refer to
these power transformations as tempering and investigate
their use in regularising membership estimation.\\

Likelihood tempering is connected to general Bayesian
updating, which allows the contribution of observations
to be specified through a loss function
\citep{Bissiri2016}. Our contribution concerns the
implementation and evaluation of these adjustments
in an SD partial membership model. We retain ordinary
marginal maximum likelihood estimation for the global
parameters and apply the powers only when estimating
individual memberships. Global parameters are fitted
using training data, and the powers are selected using
a separate calibration sample. Memberships are
estimated from observed features and used to predict
withheld counts. Calibration uses the Poisson log
score evaluated at these predicted means. A separate
test sample assesses whether the selected adjustment
improves prediction on new observations.\\

The simulation study examines whether the benefits
of tempering depend on which model assumption is
misspecified. We first establish a benchmark under
correctly specified SD memberships and Poisson counts.
We then introduce overdispersion and excess zeros
while retaining the SD membership distribution.
A separate investigation examines whether the benefits
of tempering arise from inaccurate global parameter
estimates, noisy individual observations, or both.
Additional experiments consider different levels of
profile separation and a misspecified membership
distribution. Throughout, we distinguish improvements
in count prediction from improvements in the recovery
of expected counts and latent memberships.\\

The results show that the benefits of tempering
depend on the nature of the misspecification.
The clearest predictive improvements occur when
the counts exhibit greater variation than the
Poisson model allows. Interestingly, these improvements
can be achieved either by reducing the influence
of the count likelihood or by increasing the influence
of the fitted membership distribution, even when the
latter is correctly specified. In contrast, the
membership misspecification considered produces
little consistent benefit from either adjustment.
These findings suggest that tempering can improve
prediction without requiring us to identify in
advance which model assumption is responsible
for poor predictive performance.\\

We also apply the method to daily Bitcoin event counts
constructed from five-minute market data. Global
parameters are estimated using 2023, powers are
selected using 2024, and prediction is evaluated
using 2025. On each calibration or test day, the
first eighteen hours are used to estimate memberships
and predict four event counts in the final six hours.
This evaluation illustrates how the
method can be used when future counts are genuinely
unavailable at the time of estimation. \\

The paper
first presents the model and estimation procedure,
then develops the tempered membership estimates,
evaluates them in simulations, and concludes with
the BTC application and its implications.

\section{Model Framework}
\subsection{Scaled Dirichlet Partial Membership Model}

Consider an $N\times J$ matrix of observed counts $\mathbf X=(x_{ij})$,
where $N$ is the number of individuals and $J$ is the number of features.
Let $\mathbf x_i=(x_{i1},\ldots,x_{iJ})^{\top}$ denote the count vector for
individual $i$. We consider a fixed number of latent profiles, $K\geq2$.
The membership vector
\[
\boldsymbol\tau_i=(\tau_{i1},\ldots,\tau_{iK})^{\top}
\]
records the degree to which individual $i$ exhibits each profile.
The weights sum to one. They describe partial membership in several
profiles, rather than uncertainty about assignment to a single profile.\\

Define the simplex $\Delta_{K-1}=\left\{\boldsymbol\tau\in[0,1]^K:
\sum_{k=1}^{K}\tau_k=1\right\}$, where every weight is non-negative. We assume independent membership vectors
\[
\boldsymbol\tau_i\overset{\mathrm{iid}}{\sim}
\operatorname{ScaledDirichlet}_K(\mathbf a,\boldsymbol\rho),
\qquad i=1,\ldots,N.
\]
Here $\mathbf a=(a_1,\ldots,a_K)^{\top}$ contains positive shape parameters
and $\boldsymbol\rho=(\rho_1,\ldots,\rho_K)^{\top}$ contains positive relative
scales. We fix $\rho_K=1$, leaving $K-1$ free scale parameters.\\

Let $a_+=\sum_{k=1}^{K}a_k$ and
$\mathrm B(\mathbf a)=\prod_{k=1}^{K}\Gamma(a_k)/\Gamma(a_+)$.
The scaled Dirichlet density is
\begin{equation}
 f_{\mathrm{SD}}(\boldsymbol\tau_i\mid\mathbf a,\boldsymbol\rho)
 =\frac{1}{\mathrm B(\mathbf a)}
 \left(\prod_{k=1}^{K}\rho_k^{-a_k}\right)
 \frac{\prod_{k=1}^{K}\tau_{ik}^{a_k-1}}
 {\left(\sum_{k=1}^{K}\tau_{ik}/\rho_k\right)^{a_+}},
 \qquad \boldsymbol\tau_i\in\Delta_{K-1}.
  \label{eq:sd_density}
\end{equation}
This distribution can be represented as
\begin{equation}
 \mathbf U_i\sim\operatorname{Dirichlet}_K(\mathbf a),
 \qquad
 \tau_{ik}=\frac{\rho_k U_{ik}}{\sum_{h=1}^{K}\rho_h U_{ih}},
 \qquad k=1,\ldots,K.
\label{eq:sd_transformation}
\end{equation}
The shapes determine the underlying Dirichlet distribution. The scales
reweight its components before normalisation. Multiplying every scale
by the same positive constant leaves the memberships unchanged, which
explains the constraint $\rho_K=1$.
The ordinary Dirichlet distribution is recovered when all scales equal
one. The scaled Dirichlet distribution is discussed by \citet{NgTianTang2011}.

\subsection{Conditional Model for the Observed Data}
\label{sec:cond_obs}

Each profile is a vector of positive feature parameters,
$\boldsymbol\lambda_k=(\lambda_{k1},\ldots,\lambda_{kJ})^{\top}$.
The parameter $\lambda_{kj}$ is the expected count of feature $j$ for an
individual belonging entirely to profile $k$, at unit exposure.
The matrix $\boldsymbol\lambda=(\lambda_{kj})$ contains all $KJ$ profile
parameters.\\

Let $e_i>0$ be the known exposure or count multiplier for individual $i$.
For example, it may represent the length of the observation period
relative to a baseline period. Set $e_i=1$ when no adjustment is needed.
Conditional on memberships, the expected feature count is
\begin{equation*}
 \mu_{ij}
 =e_i\exp\left\{\sum_{k=1}^{K}\tau_{ik}\log\lambda_{kj}\right\}
 =e_i\prod_{k=1}^{K}\lambda_{kj}^{\tau_{ik}}.
\end{equation*}
At unit exposure, this is the geometric Poisson construction used by
\citet{Seri2025}. Thus, the count model follows their partial membership
formulation, while the scaled Dirichlet specification extends its
membership distribution.\\

For example, suppose there are two profiles with
intensities $\lambda_{1j}=4$ and $\lambda_{2j}=16$
for a particular feature. At unit exposure, an
individual with equal membership in both profiles,
$\boldsymbol\tau_i=(0.5,0.5)^\top$, has expected count $\mu_{ij}=4^{0.5}16^{0.5}=8$. An individual belonging entirely to the first profile
has expected count 4, while one belonging entirely
to the second has expected count 16. Increasing
membership in the second profile therefore increases
the expected count for this feature.\\

We assume that features are conditionally independent and
\[
 X_{ij}\mid\boldsymbol\tau_i,\boldsymbol\lambda,e_i
 \sim\operatorname{Poisson}(\mu_{ij}).
\]
The conditional probability mass function is
\begin{equation*}
 f(\mathbf x_i\mid\boldsymbol\tau_i,\boldsymbol\lambda,e_i)
 =\prod_{j=1}^{J}\frac{\mu_{ij}^{x_{ij}}\exp(-\mu_{ij})}{x_{ij}!}.
\end{equation*}
Different individuals are independent under the model. Known exposures
are conditioned on throughout and are not estimated parameters.
The shared membership vector can induce dependence between an individual's
features after it is integrated out, despite conditional independence.\\

Let $\boldsymbol\theta=(\mathbf a,\boldsymbol\rho,\boldsymbol\lambda)$.
The joint density of an individual's counts and memberships is
\begin{equation}
 f(\mathbf x_i,\boldsymbol\tau_i\mid\boldsymbol\theta,e_i)
 =f(\mathbf x_i\mid\boldsymbol\tau_i,\boldsymbol\lambda,e_i)
 f_{\mathrm{SD}}(\boldsymbol\tau_i\mid\mathbf a,\boldsymbol\rho).
\label{eq:sdpm_joint}
\end{equation}

\subsection{Identification and Membership Information}

The constraint $\rho_K=1$ removes the common scale ambiguity, but profile
labels remain interchangeable. Fitted profiles are therefore relabelled
consistently for interpretation and comparison. In simulations, true
profiles are used for label alignment only after estimation.\\

To understand when memberships can be uniquely determined by the
expected count vector, first suppose that the profile parameters
$\lambda_{kj}$, exposures $e_i$ and expected counts, $\mu_{i1},\ldots,\mu_{iJ}$, are known. Since the $K$ membership
weights sum to one, only $K-1$ weights are free: the final weight is
determined by the others. Taking logs of the mean equation gives $\log(\mu_{ij}/e_i)
=
\sum_{k=1}^{K}\tau_{ik}\log\lambda_{kj}$. Each of the $J$ features therefore contributes one equation for the
$K-1$ free weights. We need at least as many equations as unknowns,
giving $J\geq K-1$, or $K\leq J+1$. This condition is necessary but
not sufficient: the equations must also contain independent information
about differences between profiles. Formally, the $J\times(K-1)$
matrix with columns
$\log\boldsymbol\lambda_k-\log\boldsymbol\lambda_K$\footnote{For example, with $K=3$, substitute
$\tau_{i3}=1-\tau_{i1}-\tau_{i2}$ into the mean equation: $
\log(\mu_{ij}/e_i) =\log\lambda_{3j}
+\tau_{i1}(\log\lambda_{1j}-\log\lambda_{3j})
+\tau_{i2}(\log\lambda_{2j}-\log\lambda_{3j})$. Writing this equation for each feature and collecting the coefficients
of $\tau_{i1}$ and $\tau_{i2}$ give $
\begin{bmatrix}
\log\lambda_{11}-\log\lambda_{31}
& \log\lambda_{21}-\log\lambda_{31}\\
\vdots & \vdots\\
\log\lambda_{1J}-\log\lambda_{3J}
& \log\lambda_{2J}-\log\lambda_{3J}
\end{bmatrix}$.
Each row corresponds to a feature, and each column contains the
coefficients of one free membership weight. For general $K$, the
same substitution gives columns
$\log\boldsymbol\lambda_k-\log\boldsymbol\lambda_K$,
for $k=1,\ldots,K-1$.},
for $k=1,\ldots,K-1$, must have rank $K-1$.\\

For example, suppose $J=1$, $K=2$, and
$\lambda_{11}=\lambda_{21}=2$. Then $\mu_{i1}
=
e_i\,2^{\tau_{i1}}2^{\tau_{i2}}
=
2e_i$ for every membership vector whose weights sum to one. Thus, even though
$K=J+1$, different memberships produce the same expected count and
the same conditional count distribution. When the rank condition holds,
memberships are distinguishable in principle, but similar profiles or
low counts can still make their estimation imprecise.

\section{Marginal Likelihood Estimation} \label{sec:marginal_likelihood_estimation}
\subsection{Integrating Out the Memberships}
Let $\boldsymbol\theta=(\mathbf a,\boldsymbol\rho,
\boldsymbol\lambda)$ denote the global parameters.
The individual membership vectors are unobserved.
We account for them by integrating the count likelihood
over their SD distribution:
\[
m_i(\boldsymbol\theta)
=
\int_{\Delta_{K-1}}
f(\mathbf x_i\mid\boldsymbol\tau_i,
\boldsymbol\lambda,e_i)
f_{\mathrm{SD}}(\boldsymbol\tau_i\mid
\mathbf a,\boldsymbol\rho)
\,d\boldsymbol\tau_i.
\]
This averages the count likelihood over possible
membership vectors, weighted by their SD density.
The resulting marginal probability
$m_i(\boldsymbol\theta)$ depends only on the global
parameters.\\

For independent individuals, the marginal likelihood
and log-likelihood are
\[
L(\boldsymbol\theta;\mathbf X)
=
\prod_{i=1}^{N}m_i(\boldsymbol\theta),
\qquad
\ell(\boldsymbol\theta;\mathbf X)
=
\sum_{i=1}^{N}\log m_i(\boldsymbol\theta).
\]
We estimate the global parameters by maximising this
log-likelihood.\\

With $\rho_K=1$, there are $K$ shapes, $K-1$ free
scales and $KJ$ profile intensities. Thus, the
optimisation involves
\[
K+(K-1)+KJ
\]
parameters. For fixed $K$ and $J$, this number does
not increase with the sample size $N$: the individual
memberships are integrated out rather than estimated
as additional optimisation parameters.\\

After estimating the global parameters, we hold them
fixed and estimate each individual's memberships from
their observed counts. Section~\ref{sec:regularised_memberships} introduces the powers
used to regularise this second stage.

\subsection{Scaled Dirichlet Transformation}
The main computational difficulty is evaluating
the integral defining $m_i(\boldsymbol\theta)$.
The membership weights must sum to one, so they
cannot vary independently. To simplify the
integration, we first express the SD memberships
using an ordinary Dirichlet vector. We then construct
this vector from independent Beta variables, allowing
us to approximate the integral using Gaussian
quadrature.\\

Recall the Dirichlet representation in Equation~\eqref{eq:sd_transformation}
and define
\[
 T_{\boldsymbol\rho}(\mathbf u)_k
 =\frac{\rho_k u_k}{\sum_{h=1}^{K}\rho_h u_h}.
\]
The marginal contribution can then be written as
\begin{equation}
 m_i(\boldsymbol\theta)
 =\mathbb E_{\mathbf U_i\sim\operatorname{Dirichlet}(\mathbf a)}
 \left[f(\mathbf x_i\mid T_{\boldsymbol\rho}(\mathbf U_i),
 \boldsymbol\lambda,e_i)\right].
\label{eq:marginal_expectation}
\end{equation}
This expectation is evaluated numerically using the Beta representation
and quadrature described below.

\subsection{Beta Representation of the Dirichlet Distribution and Numerical Quadrature}

Connor and Mosimann \citep{ConnorMosimann1969} established the complete-neutrality representation of the Dirichlet distribution, under which a Dirichlet random vector can be constructed from a sequence of independent Beta random variables. Specifically, let
\begin{equation*}
V_{ik}
\sim
\operatorname{Beta}
\left(
a_k,
\sum_{h=k+1}^{K}a_h
\right),
\qquad
k=1,\ldots,K-1,
\end{equation*}
where the \(V_{ik}\)'s are mutually independent. Under the Connor-Mosimann representation, the components of
\(\mathbf U_i=(U_{i1},\ldots,U_{iK})^{\top}\) are constructed sequentially as
\begin{align*}
U_{i1}
&=
V_{i1},
\\
U_{ik}
&=
V_{ik}
\prod_{h=1}^{k-1}
(1-V_{ih}),
\qquad
k=2,\ldots,K-1,
\\
U_{iK}
&=
\prod_{h=1}^{K-1}
(1-V_{ih}).
\end{align*}
A key result of the Connor-Mosimann representation is that, for the particular independent Beta distributions specified above, the resulting vector is exactly Dirichlet distributed, $\mathbf U_i
\sim
\operatorname{Dirichlet}_{K}(\mathbf a)$ which implies $U_{ik}>0$ and $\sum_{k=1}^{K}U_{ik}=1$.\\

Using the Beta representation, the expectation in Equation~\eqref{eq:marginal_expectation} can be evaluated with respect to \(K-1\) independent Beta variables. Numerical integration of latent-variable likelihoods using Gaussian quadrature is well established, such as in \citet{BockLieberman1970,ButlerMoffitt1982}; here, product Gaussian quadrature is applied to the independent Beta dimensions, as detailed in Algorithm~\ref{alg:gauss_quad} in Appendix~\ref{app:num_eval}. Let \(\{\mathbf U_g,w_g\}_{g=1}^{G}\) denote the resulting Dirichlet quadrature nodes and associated weights. Each node is transformed to the corresponding scaled Dirichlet membership vector according to $\boldsymbol{\tau}_g = 
T_{\boldsymbol\rho}(\mathbf U_g)$.\\

The observation-specific marginal likelihood contribution, from Equation \eqref{eq:marginal_expectation}, is then approximated by
\begin{equation*}
m_i(\boldsymbol{\theta})
\approx
\sum_{g=1}^{G}
w_g
f(
\mathbf x_i
\mid
\boldsymbol{\tau}_g,
\boldsymbol\lambda,e_i
). 
\end{equation*}

Consequently, the approximated marginal log-likelihood is 
\begin{align}
    \widetilde{\ell}
(
\boldsymbol{\theta};
\mathbf X
)
=
\sum_{i=1}^{N}
\log
\left[
\sum_{g=1}^{G}
w_g
f(
\mathbf x_i
\mid
\boldsymbol{\tau}_g,
\boldsymbol\lambda,e_i
)
\right]. \label{eq:marg_lik}
\end{align} 
The Beta nodes and integration weights depend on $\mathbf a$, while
the transformed membership nodes also depend on $\boldsymbol\rho$.
They are updated as the parameters change during optimisation.\\

The global parameters \((\mathbf a,\boldsymbol\rho,\boldsymbol\lambda)\) can therefore be estimated by maximising Equation \eqref{eq:marg_lik}, without explicitly estimating the \(N\) latent membership vectors during the optimisation procedure.

\subsection{Numerical Estimation}

Let $\Theta$ contain positive shapes, scales and
profile parameters, with $\rho_K=1$. Restricted
fits additionally require $a_k\geq1$. The approximate
marginal maximum likelihood estimate is
\[
\widehat{\boldsymbol\theta}
\in
\operatorname*{arg\,max}_{\boldsymbol\theta\in\Theta}
\widetilde\ell(\boldsymbol\theta;\mathbf X).
\]
Positive parameters are optimised on the logarithmic
scale using L-BFGS-B. We use three starting points
for the joint scaled Dirichlet optimisation and
retain the solution with the highest approximate
marginal log-likelihood.\\

The simulation fits use $n_q=20$ quadrature nodes
per Beta dimension. The product rule therefore uses $G=n_q^{K-1}$
joint integration points, so computational cost
increases rapidly with the number of profiles.

\subsection{Model Selection}

We compare candidate numbers of profiles using the
Bayesian information criterion (BIC):
\[
\mathrm{BIC}
=
-2\widetilde\ell(
\widehat{\boldsymbol\theta};\mathbf X_{\mathrm{train}})
+
p_K\log N_{\mathrm{train}},
\]
where $\widetilde\ell$ is the approximated marginal
log-likelihood at the fitted global parameters,
$N_{\mathrm{train}}$ is the number of training
individuals, and
\[
p_K=K+(K-1)+KJ=K(J+2)-1
\]
is the number of free global parameters.
The first term rewards a better fit, while the
second penalises additional parameters.
Lower BIC values are preferred.\\

The individual memberships are integrated out,
so they are not counted as additional parameters.
Restricted and unrestricted SD fits have the same
parameter count: restricting the shapes changes
their allowed values, rather than their number.
BIC is calculated for the ordinary global fits;
the subsequently calibrated powers are assessed
using withheld-count prediction.

\section{Membership Estimation}
\label{sec:regularised_memberships}

Marginal likelihood estimation provides estimates of the global
parameters, $\theta=(\mathbf a,\boldsymbol\rho,\boldsymbol\lambda)$.
We then estimate each individual's memberships while holding these
parameters fixed.\\

Membership estimates depend on two sources of information. The
conditional count model describes how well a membership vector
explains the individual's observed counts. The fitted scaled
Dirichlet distribution describes which membership vectors are
more common in the population. We consider two ways of adjusting
the influence of these components: a power $\gamma$ applied to the
membership density, and a power $\beta$ applied to the count
likelihood. We refer to this operation as power tempering.
Here, tempering includes both flattening a component
with a power below one and sharpening it with
a power above one.\\

These adjustments provide a way to control
regularisation in membership estimation. In particular,
increasing $\gamma$ or decreasing $\beta$ gives the
fitted SD distribution greater influence relative
to the observed counts. The opposite adjustments
reduce that relative influence. Whether a particular
choice improves prediction is assessed through
calibration and test evaluation.

\subsection{Ordinary Posterior-Mean Memberships}
\label{subsec:ordinary_memberships}

Let $O$ denote the set of features observed for an individual. Write the likelihood contribution from these
features as
\[
L_{i,O}(\boldsymbol\tau;\widehat{\boldsymbol\lambda})
=
\prod_{j\in O}
\operatorname{Pois}
\left(
x_{ij};
e_i\exp\left\{
\sum_{k=1}^{K}\tau_k\log\widehat{\lambda}_{kj}
\right\}
\right).
\]
The exposure $e_i$ is known and is set to one when no exposure
adjustment is needed.\\

Given the fitted global parameters, the ordinary conditional
membership density is
\[
\widehat p_i(\boldsymbol\tau\mid\mathbf x_{i,O})
=
\frac{
L_{i,O}(\boldsymbol\tau;\widehat{\boldsymbol\lambda})
f_{\mathrm{SD}}
(\boldsymbol\tau;\widehat{\mathbf a},\widehat{\boldsymbol\rho})
}{
\displaystyle
\int_{\Delta_{K-1}}
L_{i,O}(\mathbf u;\widehat{\boldsymbol\lambda})
f_{\mathrm{SD}}
(\mathbf u;\widehat{\mathbf a},\widehat{\boldsymbol\rho})
\,d\mathbf u
}.
\]

The posterior-mean membership estimate is
\[
\widehat{\boldsymbol\tau}^{\,\mathrm{PM}}_i
=
\int_{\Delta_{K-1}}
\boldsymbol\tau\,
\widehat p_i(\boldsymbol\tau\mid\mathbf x_{i,O})
\,d\boldsymbol\tau.
\]
This estimate averages membership vectors according to their
conditional density. Each estimated membership lies between zero
and one, and the estimated memberships sum to one.

\subsection{A Common Formulation}
\label{subsec:common_regularisation}

We write the two tempering approaches using
\[
q_{i,\beta,\gamma}(\boldsymbol\tau)
=
\frac{
L_{i,O}(\boldsymbol\tau;\widehat{\boldsymbol\lambda})^\beta
\left[
f_{\mathrm{SD}}
(\boldsymbol\tau;\widehat{\mathbf a},\widehat{\boldsymbol\rho})
\right]^\gamma
}{
\displaystyle
\int_{\Delta_{K-1}}
L_{i,O}(\mathbf u;\widehat{\boldsymbol\lambda})^\beta
\left[
f_{\mathrm{SD}}
(\mathbf u;\widehat{\mathbf a},\widehat{\boldsymbol\rho})
\right]^\gamma
\,d\mathbf u
},
\]
The denominator ensures that
the density integrates to one.\\

The corresponding membership estimate is
\begin{align}
\widehat{\boldsymbol\tau}_i(\beta,\gamma)
=
\int_{\Delta_{K-1}}
\boldsymbol\tau\,
q_{i,\beta,\gamma}(\boldsymbol\tau)
\,d\boldsymbol\tau.
\label{eq:reg_mean}
\end{align}
Ordinary posterior-mean estimation is recovered when
$\beta=\gamma=1$. In the comparisons below, we vary one power at a time. For
membership density tempering, we set $\beta=1$ and select
$\gamma$. For likelihood tempering, we set $\gamma=1$
and select $\beta$.\\

The powers affect individual membership estimation. They are
not included in the marginal-likelihood estimation of the global
parameters. 

\subsection{Membership Density Tempering}
\label{subsec:gamma_regularisation}

The first approach uses
\[
q_{i,1,\gamma}(\boldsymbol\tau)
\propto
L_{i,O}(\boldsymbol\tau;\widehat{\boldsymbol\lambda})
\left[
f_{\mathrm{SD}}
(\boldsymbol\tau;\widehat{\mathbf a},\widehat{\boldsymbol\rho})
\right]^\gamma.
\]

When $\gamma=1$, the fitted SD density has its ordinary influence.
Values $0<\gamma<1$ weaken the influence of the fitted SD
distribution on membership estimation. Values $\gamma>1$
strengthen its influence, placing more weight on membership
vectors with higher fitted SD density.\\

When $\gamma=0$, the SD density drops out. The resulting estimate
is the posterior mean obtained from the count likelihood and a
uniform distribution over the simplex\footnote{Setting
$\gamma=0$ makes the SD contribution constant, since
$f_{\mathrm{SD}}(\boldsymbol\tau)^0=1$. A constant prior density
over the simplex is equivalent to a
$\operatorname{Dirichlet}(1,\ldots,1)$ distribution: its density
is proportional to $\prod_{k=1}^{K}\tau_k^{1-1}=1$.}. It is generally different
from the membership vector that solely maximises the likelihood.\\

The allowable values of $\gamma$ depend on the fitted shapes.
The powered SD density from Equation \eqref{eq:sd_density} contains the factors
\[
\prod_{k=1}^{K}
\tau_k^{\,\gamma(\widehat a_k-1)}.
\]
For positive finite profile parameters, scales and exposure, the
conditional count likelihood remains positive and bounded on
the simplex. The powered conditional density can therefore be
normalised if and only if\footnote{To obtain a valid conditional membership density,
we need its normalising integral
$\int_{\Delta_{K-1}} L_i(\boldsymbol\tau)
f_{\mathrm{SD}}(\boldsymbol\tau)^\gamma\,d\boldsymbol\tau$
to be finite. The possible difficulty occurs near a zero
membership. The SD density contains
$\tau_k^{\widehat a_k-1}$, which becomes
$\tau_k^{\gamma(\widehat a_k-1)}$ after raising the density
to $\gamma$. The relevant integration rule is $\int_0^\varepsilon t^r\,dt<\infty\Longleftrightarrow r>-1$. Applying this rule requires
$\gamma(\widehat a_k-1)>-1$, or equivalently
$1+\gamma(\widehat a_k-1)>0$, for every $k$.}
\[
1+\gamma(\widehat a_k-1)>0,
\qquad k=1,\ldots,K.
\]

For positive fitted shapes, this condition always holds when
$0\leq\gamma\leq1$. If some fitted shapes are below one, larger
powers must satisfy
\[
0\leq\gamma
<
\min_{k:\widehat a_k<1}
\frac{1}{1-\widehat a_k}.
\]
Thus, shapes below one do not prevent all values of $\gamma>1$,
but they impose an upper limit.\\

Our main $\gamma$ analysis uses a restricted SD fit with
$a_k\geq1$ for every profile. This allows any finite
$\gamma\geq0$ and also avoids the unbounded MAP objective
described below. The restriction is imposed during global
estimation; fitted shapes are not adjusted afterwards.

\subsection{Count Likelihood Tempering}
\label{subsec:beta_regularisation}

The second approach uses
\[
q_{i,\beta,1}(\boldsymbol\tau)
\propto
L_{i,O}(\boldsymbol\tau;\widehat{\boldsymbol\lambda})^\beta
f_{\mathrm{SD}}
(\boldsymbol\tau;\widehat{\mathbf a},\widehat{\boldsymbol\rho}).
\]

Here, $\beta$ controls the influence of the observed counts
relative to the fitted membership distribution. When $\beta=1$,
we recover ordinary posterior-mean estimation. Values $0<\beta<1$ reduce the influence of the observed counts
on membership estimation, giving the fitted SD distribution
more influence relative to the likelihood. Values $\beta>1$ increase the influence of the
observed-count likelihood relative to the fitted
SD distribution.\\

When $\beta=0$, the observed counts do not affect membership
inference. The estimate is then the mean of the fitted SD
distribution\footnote{When $\beta=0$, the likelihood contribution becomes
$L_i(\boldsymbol\tau)^0=1$. The conditional membership density
therefore reduces to the fitted SD density, which already
integrates to one. The membership estimate is then $\widehat{\boldsymbol\tau}_i(0, 1)
= \int_{\Delta_{K-1}}\boldsymbol\tau
f_{\mathrm{SD}}(\boldsymbol\tau;
\widehat{\mathbf a},\widehat{\boldsymbol\rho})
\,d\boldsymbol\tau =
\mathbb E_{\widehat{\mathrm{SD}}}[\boldsymbol\tau]$. Since the individual's counts no longer enter this calculation,
every individual receives the same estimated membership vector.}, which is the same for every individual.\\

Likelihood tempering may be useful when the Poisson model
does not adequately describe count variation. For example,
counts may vary more than the Poisson model allows. Under this
misspecification, ordinary inference may respond too strongly
to unusual counts. A value $\beta<1$ can reduce this response.\\

Unlike the $\gamma$ approach, likelihood tempering does not
change the boundary powers of the SD density. For any
$\widehat a_k>0$ and any finite $\beta\geq0$,
\[
\int_{\Delta_{K-1}}
L_{i,O}(\boldsymbol\tau;\widehat{\boldsymbol\lambda})^\beta
f_{\mathrm{SD}}
(\boldsymbol\tau;\widehat{\mathbf a},\widehat{\boldsymbol\rho})
\,d\boldsymbol\tau
\]
is finite and positive. The posterior mean is therefore well
defined without imposing $a_k\geq1$.\\

Our main $\beta$ analysis consequently uses the unrestricted
SD model, with positive shapes that may be below one. \\

Neither $\beta$ nor $\gamma$ is a probability that a component
of the model is correct. Their selected values describe which
power gives better validation predictions under the fitted
model and the chosen prediction rule.

\subsection{MAP Estimation Limitations and the Relationship Between the Powers}
\label{subsec:map_relationship}

An alternative to the posterior mean is the maximum a posteriori
(MAP) estimate. It selects a membership vector that maximises
the conditional density. Equivalently, it maximises
\[
Q_i(\boldsymbol\tau;\beta,\gamma)
=
\beta\log
L_{i,O}(\boldsymbol\tau;\widehat{\boldsymbol\lambda})
+
\gamma\log
f_{\mathrm{SD}}
(\boldsymbol\tau;\widehat{\mathbf a},\widehat{\boldsymbol\rho}).
\]

If a fitted shape satisfies $\widehat a_k<1$, the SD density
grows without limit as $\tau_k$ approaches zero (while the other
memberships remain positive). The Poisson likelihood approaches
a finite positive value along this path. Consequently, for any
$\gamma>0$ and finite $\beta\geq0$, the objective is unbounded
above. Reducing $\beta$ does not remove this MAP limitation. A conditional density can integrate to one even if it grows
without limit near a boundary. Since memberships are bounded
between zero and one, their posterior means still exist.
However, the unbounded density prevents MAP estimation from
having a finite maximum.\\

When all fitted shapes satisfy $\widehat a_k\geq1$, the density
does not grow without limit as a membership approaches zero.
It therefore has a finite maximum, which may occur inside the
simplex or on its boundary: if some shapes equal one, a maximiser
may lie on a boundary. Restricted MAP estimates can therefore
be considered alongside posterior means.\\

There is also a direct relationship between the two powers.
For $\beta>0$, multiplying an objective by $1/\beta$ does not
change its maximisers. Hence,
\begin{align}
\underset{\boldsymbol\tau}{\arg\max}
\left\{
\beta\log L_{i,O}(\boldsymbol\tau)
+
\log f_{\mathrm{SD}}(\boldsymbol\tau)
\right\} =
\underset{\boldsymbol\tau}{\arg\max}
\left\{
\log L_{i,O}(\boldsymbol\tau)
+
\frac{1}{\beta}\log f_{\mathrm{SD}}(\boldsymbol\tau)
\right\},
\nonumber
\end{align}
where the same fitted global parameters are used on both sides
and a finite maximiser exists. Thus, likelihood power $\beta$ and membership density power
$\gamma=1/\beta$ give the same MAP solutions under these
conditions. This equivalence generally does not hold for
posterior means: multiplying the log density by a constant
changes the distribution of mass around its modes, which can
change its mean.\\

Posterior means provide the main comparison in this study
because they remain available for both restricted and
unrestricted SD fits. Restricted MAP estimates provide a
secondary comparison. The powers are selected using validation predictions, as
described in the following section. The numerical calculation
of the tempered posterior means is given in
Appendix~\ref{app:regularised_mean_computation}.

\subsection{Calibration of the Powers}
\label{subsec:power_selection}

The powers are selected using a separate
calibration sample. Global parameters are estimated from the
training sample and held fixed throughout calibration and
test evaluation. We select each power according to how well the resulting
membership estimates predict withheld counts. Let $O$ denote
the observed features and $H$ the withheld features. In our
application, $O$ contains the 12 features from the first
18 hours of the day, while $H$ contains the four features
from the final 6 hours.\\

For each calibration individual, memberships are estimated
using only the features in $O$. Denote the tempered
posterior mean by
\[
\widehat{\boldsymbol\tau}_{i,O}(\beta,\gamma).
\]
The predicted mean of a withheld count is
\[
\widehat\mu_{ij}(\beta,\gamma)
=
e_i\exp\left\{
\sum_{k=1}^{K}
\widehat\tau_{ik,O}(\beta,\gamma)
\log\widehat\lambda_{kj}
\right\},
\qquad j\in H.
\]
This prediction is possible because the same
membership vector describes all features of
an individual. The training sample provides
estimates of the profile intensities for both
observed and withheld features. We therefore
use the observed features to estimate the
individual's memberships and combine these
memberships with the fitted intensities of
the withheld features to predict their counts.\\

For a calibration set $\mathcal C$ containing
$n_{\mathrm{cal}}$ individuals, define the prediction score
\[
S_{\mathcal C}(\beta,\gamma)
=
\frac{1}{n_{\mathrm{cal}}|H|}
\sum_{i\in\mathcal C}
\sum_{j\in H}
\log\operatorname{Pois}
\left(
x_{ij};
\widehat\mu_{ij}(\beta,\gamma)
\right),
\]
where $|H|$ is the number of withheld features.
A higher score indicates better predictions under this
criterion (a higher probability means the predicted mean, $\widehat\mu_{ij}(\beta,\gamma)$, makes the actual count, $x_{ij}$, more plausible under the Poisson model).\\

For membership density tempering, we hold $\beta=1$
and select
\[
\widehat\gamma_{\mathrm{CV}}
\in
\operatorname*{arg\,max}_{\gamma\in\Gamma}
S_{\mathcal C}(1,\gamma),
\]
where $\Gamma$ contains the candidate values of $\gamma$.
For likelihood tempering, we hold $\gamma=1$
and select
\[
\widehat\beta_{\mathrm{CV}}
\in
\operatorname*{arg\,max}_{\beta\in\mathcal B}
S_{\mathcal C}(\beta,1),
\]
where $\mathcal B$ contains the candidate values of $\beta$.
Thus, the two powers are calibrated separately.\\

Every candidate is evaluated using the same calibration
individuals and the same observed and withheld features.
The withheld counts enter the prediction score, but they
are not used to estimate that individual's memberships.
Within each comparison, the fitted global parameters remain
unchanged as the power varies.\\

The score uses the Poisson probability evaluated at the
predicted mean obtained from the estimated memberships. After calibration, the selected power is held fixed.
Memberships for each test individual are estimated using
only the features in $O$, and predictions are evaluated
against the withheld features in $H$. Test counts and true
test memberships are not used to select the power.\\

Calibration targets count prediction, so the selected power
need not give the smallest membership estimation error.
The simulation study therefore reports prediction performance
and membership recovery separately.

\section{Simulation Study}
\label{sec:simulations}

The simulations examine when power tempering improves
count prediction and what may explain any improvement.
We vary the influence of the fitted SD distribution
through $\gamma$ or the count likelihood through $\beta$. The main question is whether selecting these powers
improves prediction of withheld counts. We also examine
whether better predictions are accompanied by more
accurate expected counts and memberships.\\

Experiment~1 provides the clean benchmark: memberships
follow an SD distribution and counts are Poisson.
It examines the cost of restricting the SD shapes
and whether tempering adds any benefit in this setting. Experiments~2 and~3 then change the count distribution
while retaining SD memberships. Experiment~2 introduces
Gamma-Poisson overdispersion, while Experiment~3
introduces excess zeros. These experiments assess
whether tempering helps when the Poisson observation
model is misspecified, and whether its benefits extend
across different forms of count misspecification.\\

Experiment~4 investigates the source of these benefits.
It first supplies the true global parameters to check
whether any benefit remains without global estimation
error. It then separately varies overdispersion in
training counts and in the observed counts used to
estimate memberships.\\

Additional simulations in Appendix \ref{app:add_sims} examine the
scope of the findings. They vary profile separation
and introduce near-pure membership contamination,
allowing us to assess whether tempering's benefits
extend to other settings and misspecified membership distributions.

\subsection{General Simulation Settings}
\label{subsec:general_simulation_settings}

\subsubsection{Model dimensions and membership distributions.}

All experiments use $K=3$ profiles and $J=16$ count features.
The starting membership vectors are generated from an SD
distribution with one of two shape vectors: $\mathbf a^{\mathrm{above}}=(2.5,3,4)$ and $\mathbf a^{\mathrm{below}}=(0.5,0.6,0.8)$.
The first setting has all shapes above one, while the second
has all shapes below one. Both settings use $\boldsymbol\rho=(0.6,1.6,1)$. These choices allow us to examine performance under different
membership distributions, including a setting excluded by
the restriction $a_k\geq1$.\\

To generate an SD membership vector, we independently draw
\[
G_{ik}\sim\operatorname{Gamma}(a_k,\text{rate}=1),
\qquad k=1,2,3,
\]
and calculate
\[
\tau_{ik}^{(0)}
=
\frac{\rho_kG_{ik}}
{\sum_{\ell=1}^{3}\rho_\ell G_{i\ell}}.
\]
In experiments with correctly specified SD memberships,
$\boldsymbol\tau_i=\boldsymbol\tau_i^{(0)}$.
In membership-misspecification experiments, these starting
vectors are modified as described for the relevant experiment.

\subsubsection{Count generation and profile separation.}

Given the final membership vector, the true expected count is
\[
\mu_{ij}
=
\exp\left\{
\sum_{k=1}^{3}\tau_{ik}\log\lambda_{kj}
\right\}.
\]
All simulated individuals have unit exposure. In the correctly specified setting, counts are generated
independently across features conditional on memberships:
\[
X_{ij}\mid\boldsymbol\tau_i
\sim\operatorname{Poisson}(\mu_{ij}).
\]
The observation-misspecification experiments replace this
conditional distribution while retaining the same expected
count $\mu_{ij}$.\\

The profile intensities determine how easily the profiles can
be distinguished from their count patterns. Most experiments
use moderate profile separation. Experiments that vary
separation additionally consider weak and strong separation.
The construction of the profile intensities is specified below.
Within each setting, the true global parameters are fixed
across repetitions.

\subsubsection{Training, calibration and test samples.}

Each setting uses three independent samples:
\[
n_{\mathrm{train}}=300,
\qquad
n_{\mathrm{cal}}=120,
\qquad
n_{\mathrm{test}}=200.
\]
The training sample is used to estimate the global parameters
by marginal maximum likelihood. The calibration sample is
used to select the power. The test sample is
used to evaluate the selected method.\\

For calibration and test individuals, memberships are inferred
from the first 12 features: $O=\{1,\ldots,12\}$. The remaining four features are withheld: $H=\{13,\ldots,16\}$. Thus, the prediction task is to estimate the latter four counts using
the information in the first 12 counts. The same feature
partition is used for every competing method.\\

Global parameters are held fixed during calibration and
test membership estimation. The selected power is also held
fixed before test predictions are evaluated. 

\subsubsection{Competing methods.}

The main comparisons use posterior-mean memberships and include:
\begin{enumerate}
    \item unrestricted SD with $\beta=\gamma=1$;
    \item restricted SD with $\beta=\gamma=1$;
    \item restricted SD with calibrated $\gamma$ and $\beta=1$;
    \item unrestricted SD with calibrated $\beta$ and $\gamma=1$.
\end{enumerate}
The unrestricted model allows positive shapes below one.
The restricted model imposes $a_k\geq1$ during global estimation.\\

Additional comparisons are included where relevant: these
include likelihood tempering applied to the restricted
SD fit, fitted negative binomial models, and restricted MAP
membership estimates. Methods that differ only in their power use
the same fitted global parameters. 

\subsubsection{Calibration and prediction.}

Powers are selected using the calibration
procedure described in Section~\ref{subsec:power_selection}: the criterion is the mean Poisson log score for
the withheld counts. After estimating memberships from the observed features,
the predicted withheld count mean is
\[
\widehat\mu_{ij}
=
\exp\left\{
\sum_{k=1}^{3}
\widehat\tau_{ik,O}\log\widehat\lambda_{kj}
\right\},
\qquad j\in H.
\]
The same prediction rule and scoring criterion are used
across the competing methods.

\subsubsection{Performance measures.}

Test prediction is assessed using the mean log score,
\[
\operatorname{LogScore}
=
\frac{1}{n_{\mathrm{test}}|H|}
\sum_{i=1}^{n_{\mathrm{test}}}
\sum_{j\in H}
\log\operatorname{Pois}
\left(x_{ij};\widehat\mu_{ij}\right),
\]
and count root mean squared error,
\[
\operatorname{RMSE}_{X}
=
\left[
\frac{1}{n_{\mathrm{test}}|H|}
\sum_{i=1}^{n_{\mathrm{test}}}
\sum_{j\in H}
(\widehat\mu_{ij}-x_{ij})^2
\right]^{1/2}.
\]
Higher log scores and lower RMSE values indicate better
prediction performance.\\

Because the true expected counts are known in simulations,
we also calculate
\[
\operatorname{RMSE}_{\mu}
=
\left[
\frac{1}{n_{\mathrm{test}}|H|}
\sum_{i=1}^{n_{\mathrm{test}}}
\sum_{j\in H}
(\widehat\mu_{ij}-\mu_{ij})^2
\right]^{1/2}.
\]
This measures how closely predictions recover the underlying
expected counts, rather than the realised noisy counts.\\

Membership recovery is assessed using
\[
\operatorname{RMSE}_{\tau}
=
\left[
\frac{1}{n_{\mathrm{test}}K}
\sum_{i=1}^{n_{\mathrm{test}}}
\sum_{k=1}^{K}
(\widehat\tau_{ik,O}-\tau_{ik})^2
\right]^{1/2}.
\]
Before calculating membership error, fitted profiles are
aligned with the true profiles to account for interchangeable
profile labels\footnote{Profile labels are arbitrary: fitted profile 1 may
correspond to true profile 2, for example. We therefore examine
all $K!$ permutations of the fitted labels and select:
$\pi^\star
\in
\operatorname*{arg\,min}_{\pi}
\sum_{k=1}^{K}\sum_{j=1}^{J}
\left(
\log\widehat\lambda_{\pi(k),j}
-
\log\lambda_{kj}
\right)^2$. For $K=3$, there are six possible permutations. We apply the
selected permutation to the estimated memberships, so that
$\widehat\tau_{i,\pi^\star(k)}$ is compared with $\tau_{ik}$.
The same permutation is used for every individual.}.

\subsubsection{Repetitions.}

Each setting is repeated five times with newly generated
samples.

\subsection{Experiment 1: Performance under SD-Poisson Truth}
\label{subsec:experiment1}

This experiment provides a benchmark before introducing
misspecification. Memberships follow an SD distribution and
counts follow the Poisson model described in
Section~\ref{subsec:general_simulation_settings}. \\

We examine three questions. First, does restricting the SD
shapes to $a_k\geq1$ materially affect prediction or membership
recovery? Second, does calibrating $\gamma$ or $\beta$ improve
performance when the data follow the SD-Poisson model?
Third, how do these results change when the profiles become
easier to distinguish?\\

Although the data follow an SD distribution, the restricted
model excludes the true shape parameters in the below-one
setting. This allows us to examine the cost of the restriction
without also changing the count distribution.

\subsubsection{Simulation Design}

The sample sizes, shape regimes, scale parameters, feature
partition and five repetitions follow the general settings.
No additional noise or membership perturbation is introduced.

\paragraph{Constructing the profile intensities.}

Let $M_{kj}$ denote the starting multiplier for profile $k$
and feature $j$. Each profile uses a four-feature pattern,
repeated four times to obtain 16 features.
Table~\ref{tab:profile_patterns} shows these multipliers
under weak ($\delta=0.5$), moderate ($\delta=1$) and strong
($\delta=2$) separation. The multipliers are then rescaled
to obtain the final profile intensities $\lambda_{kj}$.

\begin{table}[H]
\centering
\small
\begin{tabular}{@{}llrrrr@{}}
\toprule
Separation & Profile
& Feature 1 & Feature 2 & Feature 3 & Feature 4\\
\midrule
Weak & 1 & 0.7071 & 1.4142 & 1.0000 & 1.4142\\
     & 2 & 1.0000 & 0.7071 & 1.4142 & 0.7071\\
     & 3 & 1.4142 & 1.0000 & 0.7071 & 1.0000\\
\addlinespace
Moderate & 1 & 0.5000 & 2.0000 & 1.0000 & 2.0000\\
         & 2 & 1.0000 & 0.5000 & 2.0000 & 0.5000\\
         & 3 & 2.0000 & 1.0000 & 0.5000 & 1.0000\\
\addlinespace
Strong & 1 & 0.2500 & 4.0000 & 1.0000 & 4.0000\\
       & 2 & 1.0000 & 0.2500 & 4.0000 & 0.2500\\
       & 3 & 4.0000 & 1.0000 & 0.2500 & 1.0000\\
\bottomrule
\end{tabular}
\caption{Starting profile multipliers before rescaling.
The four-feature block is repeated four times.
Larger differences between profiles give stronger separation.}
\label{tab:profile_patterns}
\end{table}

The moderate setting provides the basic pattern. Weak
separation uses the square roots of its entries, while
strong separation uses their squares. For example, the
ratio between the largest and smallest multipliers for
Feature 1 is 2 under weak separation, 4 under moderate
separation and 16 under strong separation.\\

For every separation level $\delta\in\{0.5,1,2\}$ and
each true shape vector $\mathbf a$, we rescale the profile
intensities so that
\[
\mathbb E_{\boldsymbol\tau_i\sim
\mathrm{SD}(\mathbf a,\boldsymbol\rho)}
[\mu_{ij}]
\approx m_j,
\qquad j=1,\ldots,16,
\]
where $m_j$ denotes the target population mean for feature $j$ and $\mathbf m
=
(10,4,10,4,\;10,4,10,4,\;10,4,10,4,\;10,4,10,4)$. Thus, the same target $m_j$ is used across separation levels
and shape regimes. We keep $\mathbb E[\mu_{ij}]\approx m_j$ fixed across
separation levels because count size also affects membership
estimation. Without this adjustment, changing separation
could also change the average count level, making it harder
to distinguish their effects.\\

First, suppose that we use the table's starting multipliers
$M_{kj}$ directly as profile intensities. Individual $i$
would then have expected count
\[
\mu_{ij}^{\mathrm{raw}}
=
\prod_{k=1}^{3}M_{kj}^{\tau_{ik}}.
\]
Its average across the true SD membership population is
\[
c_j
=
\mathbb E_{\boldsymbol\tau\sim\mathrm{SD}(\mathbf a,\boldsymbol\rho)}
\left[
\prod_{k=1}^{3}M_{kj}^{\tau_k}
\right].
\]
The quantity $c_j$ is calculated numerically\footnote{Under Gaussian quadrature, we construct membership
nodes $\boldsymbol\tau_g$ and weights $w_g$ using the
Beta-to-Dirichlet and scale transformations in Appendix~A,
with the true SD parameters $(\mathbf a,\boldsymbol\rho)$.
The population average is approximated by $c_j
\approx
\sum_{g=1}^{G}
w_g\prod_{k=1}^{3}M_{kj}^{\tau_{gk}}$ with $
\sum_{g=1}^{G}w_g=1$.
Thus, we calculate the expected count at each membership
node and take a weighted average.} using the true
membership distribution for the relevant shape regime.\\

To change the average from $c_j$ to $m_j$, we multiply every
profile intensity in that column by
\[
s_j=\frac{m_j}{c_j}.
\]
The final intensities are therefore
\[
\lambda_{kj}
=
\frac{m_j}{c_j}M_{kj}.
\]

This gives the required adjustment because memberships sum
to one:
\[
\begin{aligned}
\mu_{ij}
&=
\prod_{k=1}^{3}\lambda_{kj}^{\tau_{ik}}\\
&=
\prod_{k=1}^{3}(s_jM_{kj})^{\tau_{ik}}\\
&=
s_j^{\sum_{k=1}^{3}\tau_{ik}}
\prod_{k=1}^{3}M_{kj}^{\tau_{ik}}\\
&=
s_j\mu_{ij}^{\mathrm{raw}}.
\end{aligned}
\]
Consequently, the population mean becomes
\[
\mathbb E[\mu_{ij}]
=
s_jc_j
=
\frac{m_j}{c_j}c_j
=
m_j.
\]

For illustration, suppose the starting population mean
for a feature were $c_j=2$ and its target were $m_j=10$.
We would multiply all three profile intensities for that
feature by $10/2=5$. This would multiply every individual's
expected count by five, making the population mean 10.\\

Thus, the rescaling preserves the profile intensity ratios, $\frac{\lambda_{kj}}{\lambda_{\ell j}}
=
\frac{M_{kj}}{M_{\ell j}}$, while keeping $\mathbb E_{\boldsymbol\tau_i}[\mu_{ij}(\delta)]
\approx m_j$ for every $\delta\in\{0.5,1,2\}$. Here, $\mu_{ij}(\delta)$ denotes individual $i$'s expected
count for feature $j$ at separation level $\delta$.
For different separation levels $\delta_1$ and $\delta_2$,
the adjustment does not require $\mu_{ij}(\delta_1)=\mu_{ij}(\delta_2)$ or $
\operatorname{Var}_{\boldsymbol\tau_i}
[\mu_{ij}(\delta_1)]
=
\operatorname{Var}_{\boldsymbol\tau_i}
[\mu_{ij}(\delta_2)]$. Only the population mean is held approximately fixed.

\paragraph{Methods compared.}
The main analysis compares four posterior-mean methods:
ordinary unrestricted SD (U), ordinary restricted SD (R),
restricted SD with calibrated $\gamma$ (R+$\gamma$), and
unrestricted SD with calibrated $\beta$ (U+$\beta$).
The ordinary methods use $\beta=\gamma=1$. A secondary comparison considers restricted MAP estimation.
For this comparison, $\gamma$ is calibrated separately for
the posterior-mean and MAP estimators.

\subsubsection{Results}
\paragraph{Restricting SD has little predictive cost
in most settings.} Table~\ref{tab:exp1_main} reports average test performance.

\begin{table}[H]
\centering
\small
\setlength{\tabcolsep}{4pt}
\begin{tabular}{@{}lllrrrr@{}}
\toprule
Truth & Separation & Method
& Log score
& $\mathrm{RMSE}_{X}$
& $\mathrm{RMSE}_{\mu}$
& $\mathrm{RMSE}_{\tau}$\\
\midrule
Above one & Weak & U
& -2.35833 & 2.7598 & 0.6525 & 0.3185\\
& & R
& -2.35759 & 2.7586 & 0.6411 & \textbf{0.2760}\\
& & R+$\gamma$
& -2.35729 & 2.7579 & 0.6409 & 0.2864\\
& & U+$\beta$
& \textbf{-2.35553} & \textbf{2.7505}
& \textbf{0.6357} & 0.3079\\
\addlinespace

Above one & Moderate & U
& -2.37162 & 2.8342 & 0.9017 & 0.1421\\
& & R
& -2.37089 & 2.8322
& \textbf{0.8980} & \textbf{0.1318}\\
& & R+$\gamma$
& \textbf{-2.37076} & \textbf{2.8300}
& 0.9015 & 0.1367\\
& & U+$\beta$
& -2.37302 & 2.8388 & 0.9119 & 0.1423\\
\addlinespace

Above one & Strong & U
& -2.35052 & \textbf{2.8576} & 1.1325 & 0.1027\\
& & R
& \textbf{-2.35047} & 2.8579
& \textbf{1.1314} & 0.1028\\
& & R+$\gamma$
& -2.35240 & 2.8610 & 1.1320 & \textbf{0.1017}\\
& & U+$\beta$
& -2.35287 & 2.8632 & 1.1381 & 0.1022\\
\midrule

Below one & Weak & U
& -2.36571 & 2.7942 & 0.8775 & 0.1964\\
& & R
& \textbf{-2.36417} & \textbf{2.7892}
& \textbf{0.8747} & \textbf{0.1864}\\
& & R+$\gamma$
& -2.36707 & 2.7970 & 0.8941 & 0.1890\\
& & U+$\beta$
& -2.36597 & 2.7943 & 0.8776 & 0.1951\\
\addlinespace

Below one & Moderate & U
& -2.34308 & 2.7611
& \textbf{1.0148} & \textbf{0.1091}\\
& & R
& \textbf{-2.34225} & \textbf{2.7591}
& 1.0244 & 0.1111\\
& & R+$\gamma$
& -2.34505 & 2.7717 & 1.0344 & 0.1117\\
& & U+$\beta$
& -2.34422 & 2.7638 & 1.0308 & 0.1133\\
\addlinespace

Below one & Strong & U
& \textbf{-2.30090} & \textbf{2.9282}
& \textbf{1.1572} & \textbf{0.0630}\\
& & R
& -2.30359 & 2.9392 & 1.1651 & 0.0678\\
& & R+$\gamma$
& -2.30297 & 2.9385 & 1.1628 & 0.0668\\
& & U+$\beta$
& -2.30256 & 2.9325 & 1.1756 & 0.0640\\
\bottomrule
\end{tabular}
\caption{Experiment 1: posterior-mean performance under
SD-Poisson truth. Results are averages over five repetitions.
Higher log scores and lower RMSE values are better.
U and R denote unrestricted and restricted SD, respectively.}
\label{tab:exp1_main}
\end{table}

The ordinary restricted and unrestricted models give similar
count predictions in most settings. Restricting the shapes
does not produce a consistent deterioration in prediction,
even when the true shapes are below one.\\

There is, however, a small cost under below-one truth with
strong separation. Ordinary unrestricted SD has the best
average performance on all four measures in this setting.
Its membership RMSE is 0.0630, compared with 0.0678 for
ordinary restricted SD. Its log-score advantage over the
restricted model is approximately 0.0027 per withheld count.
The paired 95\% interval for this advantage is
$[0.0019,0.0034]$.\\

Stronger separation improves membership recovery for all
four methods. For example, ordinary unrestricted SD's
membership RMSE falls from 0.3185 to 0.1027 under above-one
truth, and from 0.1964 to 0.0630 under below-one truth.
This is consistent with memberships becoming easier to
estimate when the profiles have more distinct count patterns.

\paragraph{Calibrating either power gives no consistent
predictive improvement under SD-Poisson truth.}
Table~\ref{tab:exp1_calibration} isolates the effect of
calibration. The $\gamma$ gain compares R+$\gamma$ with R,
while the $\beta$ gain compares U+$\beta$ with U. Thus,
each gain is calculated while holding the fitted global
parameters fixed.

\begin{table}[H]
\centering
\small
\setlength{\tabcolsep}{4pt}
\begin{tabular}{@{}llrrrr@{}}
\toprule
Truth & Separation
& Mean $\widehat\gamma$
& $\gamma$ gain [95\% interval]
& Mean $\widehat\beta$
& $\beta$ gain [95\% interval]\\
\midrule
Above one & Weak
& 0.8250 & $+0.0003\;[-0.0005,\,0.0011]$
& 0.6725 & $+0.0028\;[-0.0007,\,0.0063]$\\
& Moderate
& 1.3250 & $+0.0001\;[-0.0042,\,0.0044]$
& 1.0500 & $-0.0014\;[-0.0031,\,0.0004]$\\
& Strong
& 0.8667 & $-0.0019\;[-0.0066,\,0.0028]$
& 1.4000 & $-0.0024\;[-0.0075,\,0.0028]$\\
\addlinespace
Below one & Weak
& 1.2000 & $-0.0029\;[-0.0067,\,0.0009]$
& 0.8500 & $-0.0003\;[-0.0021,\,0.0016]$\\
& Moderate
& 1.5833 & $-0.0028\;[-0.0093,\,0.0037]$
& 1.1750 & $-0.0011\;[-0.0064,\,0.0041]$\\
& Strong
& 1.5000 & $+0.0006\;[-0.0025,\,0.0037]$
& 1.0500 & $-0.0017\;[-0.0083,\,0.0050]$\\
\bottomrule
\end{tabular}
\caption{Experiment 1: selected powers and paired test
log-score gains from calibration. Brackets contain 95\%
$t$ intervals calculated from the five paired repetition
differences. Positive gains favour calibration.}
\label{tab:exp1_calibration}
\end{table}

Calibration does not provide a consistent improvement in this
experiment. Both powers produce small gains in some settings
and small losses in others. Every interval in
Table~\ref{tab:exp1_calibration} includes zero. The selected powers are not always close to one, but their
distance from one does not by itself establish a useful
improvement. 

\paragraph{Calibrated posterior means perform better
than calibrated MAP on average.} The restricted posterior-mean and MAP results are compared
in Table~\ref{tab:exp1_map}. Both use the same restricted
global fit, but their powers are calibrated separately.

\begin{table}[H]
\centering
\small
\setlength{\tabcolsep}{5pt}
\begin{tabular}{@{}llrrrr@{}}
\toprule
& & \multicolumn{2}{c}{Log score}
& \multicolumn{2}{c}{$\mathrm{RMSE}_{\tau}$}\\
\cmidrule(lr){3-4}\cmidrule(lr){5-6}
Truth & Separation & Mean & MAP & Mean & MAP\\
\midrule
Above one & Weak
& \textbf{-2.35729} & -2.38279
& \textbf{0.2864} & 0.4331\\
& Moderate
& \textbf{-2.37076} & -2.38038
& \textbf{0.1367} & 0.1604\\
& Strong
& \textbf{-2.35240} & -2.35410
& \textbf{0.1017} & 0.1022\\
\addlinespace
Below one & Weak
& \textbf{-2.36707} & -2.39273
& \textbf{0.1890} & 0.2053\\
& Moderate
& \textbf{-2.34505} & -2.36388
& \textbf{0.1117} & 0.1121\\
& Strong
& \textbf{-2.30297} & -2.31774
& \textbf{0.0668} & 0.0672\\
\bottomrule
\end{tabular}
\caption{Experiment 1: restricted posterior-mean and MAP
estimates, each with separately calibrated $\gamma$.}
\label{tab:exp1_map}
\end{table}

The calibrated posterior mean has a higher average log score
and lower average membership RMSE than calibrated MAP in all
six settings. The differences in membership recovery are
particularly large under above-one truth with weak separation.
These results support using posterior means as the main
estimator in the subsequent experiments.\\

Overall, this benchmark shows limited predictive benefit
from calibrating either power under SD-Poisson truth.
The shape restriction has a small predictive cost in the
settings considered, although it can affect membership
recovery. The following experiments examine whether
tempering becomes more useful when the observation
distribution is misspecified.

\subsection{Experiment 2: Increasing Overdispersion in the Counts}
\label{subsec:experiment2}

Experiment 1 found little consistent benefit from tempering
under SD-Poisson truth. We now retain the SD membership
distribution but generate counts with more variation than
the Poisson model allows.\\

The aim is to examine whether reducing the influence of the
Poisson likelihood through $\beta$, or increasing the influence
of the SD density through $\gamma$, improves prediction.
We also examine whether better count predictions lead to
more accurate membership estimates.

\subsubsection{Simulation Design}

The shape regimes, scale parameters, sample sizes and
calibration procedure follow the general settings.
We use moderate profile separation throughout this experiment.
The true profile intensities remain fixed as the count-noise
level changes.\\

For each individual and feature, independently generate
\[
V_{ij}
\sim
\operatorname{Gamma}
\left(
\frac{1}{\phi},
\text{rate}=\frac{1}{\phi}
\right),
\qquad \phi>0,
\]
and then generate
\[
X_{ij}\mid\boldsymbol\tau_i,V_{ij}
\sim
\operatorname{Poisson}(\mu_{ij}V_{ij}).
\]
The multiplier satisfies $\mathbb E[V_{ij}]=1$ and $\operatorname{Var}(V_{ij})=\phi$.
Thus, it adds variation without changing the expected count.
After integrating out $V_{ij}$,
\[
\mathbb E[X_{ij}\mid\boldsymbol\tau_i]
=
\mu_{ij},
\qquad
\operatorname{Var}(X_{ij}\mid\boldsymbol\tau_i)
=
\mu_{ij}+\phi\mu_{ij}^{2}.
\]
The resulting conditional count distribution is negative
binomial. Increasing $\phi$ increases the additional variation
beyond the Poisson variance $\mu_{ij}$.\\

We consider
\[
\phi\in\{0,0.025,0.05,0.1,0.2\}.
\]
For $\phi=0$, we set $V_{ij}=1$, recovering ordinary Poisson
counts. This is the moderate-separation clean benchmark
from Experiment 1. The same noise mechanism is applied to the training,
calibration and test counts. The memberships themselves
are not perturbed.

\paragraph{Methods compared.} The main Poisson comparisons are U, R, R+$\gamma$ and
U+$\beta$, as defined in Experiment 1. We additionally
include restricted SD with calibrated $\beta$, denoted
R+$\beta$. This method uses exactly the same fitted global
parameters as R and R+$\gamma$. \\

For these Poisson methods, the global parameters are
estimated using the ordinary Poisson marginal likelihood.
The powers are applied only during individual membership
estimation. We also fit an unrestricted SD model with a negative
binomial observation distribution, denoted NB. Its global
parameters, including the dispersion parameter, are
estimated from the training sample. Memberships are then
estimated using the ordinary NB posterior mean, without
power calibration. This benchmark uses the correct
conditional count family for the present experiment.\\

All methods use the same prediction task and evaluation
criteria. In particular, NB predictions are evaluated
using the same Poisson log score as the other
methods.

\subsubsection{Results}

\paragraph{Tempering improves prediction at higher
levels of overdispersion.} Table~\ref{tab:exp2_prediction} reports test log scores
and count RMSE.
\begin{table}[H]
\centering
\small
\setlength{\tabcolsep}{4pt}
\begin{tabular}{@{}llrrrrrr@{}}
\toprule
Truth & $\phi$ & U & R & R+$\gamma$
& R+$\beta$ & U+$\beta$ & NB\\
\midrule
\multicolumn{8}{c}{Panel A: Mean log score}\\
\midrule
Above one & 0.000
& -2.37162 & -2.37089 & \textbf{-2.37076}
& -2.37210 & -2.37302 & -2.37163\\
& 0.025
& -2.40716 & -2.40703 & \textbf{-2.40511}
& -2.40694 & -2.40697 & -2.40628\\
& 0.050
& -2.52601 & -2.52596 & \textbf{-2.51606}
& -2.51613 & -2.51613 & -2.51612\\
& 0.100
& -2.77846 & -2.77852 & \textbf{-2.73386}
& -2.73749 & -2.73750 & -2.72525\\
& 0.200
& -3.13228 & -3.13216 & -3.03109
& \textbf{-3.03028} & -3.03029 & -3.02203\\
\addlinespace
Below one & 0.000
& -2.34308 & \textbf{-2.34225} & -2.34505
& -2.34348 & -2.34422 & -2.34307\\
& 0.025
& -2.46303 & -2.46357 & -2.46480
& \textbf{-2.46256} & -2.46284 & -2.46116\\
& 0.050
& \textbf{-2.54238} & -2.54307 & -2.54260
& -2.54459 & -2.54409 & -2.53988\\
& 0.100
& -2.69166 & -2.69232 & -2.68879
& \textbf{-2.68517} & -2.68564 & -2.67638\\
& 0.200
& -3.12219 & -3.12270 & -3.09731
& \textbf{-3.09029} & -3.09033 & -3.06779\\
\midrule
\multicolumn{8}{c}{Panel B: Count RMSE}\\
\midrule
Above one & 0.000
& 2.8342 & 2.8322 & \textbf{2.8300}
& 2.8364 & 2.8388 & 2.8342\\
& 0.025
& 2.9353 & 2.9347 & \textbf{2.9301}
& 2.9356 & 2.9360 & 2.9336\\
& 0.050
& 3.2763 & 3.2762 & \textbf{3.2556}
& 3.2567 & 3.2567 & 3.2546\\
& 0.100
& 3.9710 & 3.9711 & \textbf{3.8713}
& 3.8800 & 3.8801 & 3.8528\\
& 0.200
& 4.7189 & 4.7188 & 4.5254
& \textbf{4.5248} & \textbf{4.5248} & 4.5079\\
\addlinespace
Below one & 0.000
& 2.7611 & \textbf{2.7591} & 2.7717
& 2.7620 & 2.7638 & 2.7611\\
& 0.025
& \textbf{3.1736} & 3.1759 & 3.1798
& 3.1753 & 3.1757 & 3.1691\\
& 0.050
& \textbf{3.4216} & 3.4235 & 3.4221
& 3.4276 & 3.4263 & 3.4149\\
& 0.100
& 3.8445 & 3.8461 & 3.8372
& \textbf{3.8284} & 3.8306 & 3.8053\\
& 0.200
& 4.8960 & 4.8973 & 4.8308
& 4.8139 & \textbf{4.8133} & 4.7622\\
\bottomrule
\end{tabular}
\caption{Experiment 2: average test prediction performance
over five repetitions. Higher log scores and lower count
RMSE values are better. All methods use posterior-mean
memberships. Bold values identify the best average among
the Poisson-based methods in each row (NB is reported as a reference
benchmark and is excluded from the bolding).}
\label{tab:exp2_prediction}
\end{table}

At the higher noise levels, both tempering approaches
improve average prediction relative to their ordinary
Poisson counterparts. Under above-one truth with
$\phi=0.2$, calibrating $\beta$ improves the unrestricted
model's log score from $-3.13228$ to $-3.03029$.
Its count RMSE falls from 4.7189 to 4.5248.
Under below-one truth, the corresponding changes are
$-3.12219$ to $-3.09033$ and 4.8960 to 4.8133.\\

The paired log-score gain from U+$\beta$ over U at
$\phi=0.2$ is approximately 0.1020 under above-one truth,
with a 95\% interval of $[0.0241,0.1798]$.
Under below-one truth, the gain is approximately 0.0319,
with an interval of $[0.0193,0.0444]$.
At $\phi=0.1$, the paired intervals also exclude zero
in favour of U+$\beta$ for both shape regimes.
At the lower noise levels, the intervals include zero.\\

Calibrating $\gamma$ also improves prediction at the
highest noise level. Relative to R, the paired log-score
gains are approximately 0.1011 under above-one truth
and 0.0254 under below-one truth. Their respective 95\%
intervals are $[0.0179,0.1843]$ and $[0.0205,0.0303]$.\\

Thus, the benefits in this experiment are not limited
to likelihood tempering. Increasing the contribution
of the fitted SD density can also improve predictions
when the Poisson observation model is misspecified.

\paragraph{Selected powers generally give the fitted
SD distribution more influence.}

Table~\ref{tab:exp2_powers} reports the selected powers.
For above-one truth, the average selected $\gamma$
increases as count noise increases, while the average
selected $\beta$ decreases. The below-one results show
a similar overall movement, although $\beta$ does not
decrease at every noise level.

\begin{table}[H]
\centering
\small
\begin{tabular}{@{}llrrr@{}}
\toprule
Truth & $\phi$
& $\widehat\gamma$: R+$\gamma$
& $\widehat\beta$: R+$\beta$
& $\widehat\beta$: U+$\beta$\\
\midrule
Above one & 0.000 & 1.325 & 1.0500 & 1.0500\\
& 0.025 & 1.508 & 0.6100 & 0.6350\\
& 0.050 & 3.350 & 0.3550 & 0.3550\\
& 0.100 & 5.867 & 0.2300 & 0.2300\\
& 0.200 & 9.100 & 0.1450 & 0.1450\\
\addlinespace
Below one & 0.000 & 1.583 & 0.9000 & 1.1750\\
& 0.025 & 1.883 & 0.6000 & 0.5600\\
& 0.050 & 1.967 & 0.8875 & 0.9875\\
& 0.100 & 2.367 & 0.5500 & 0.6000\\
& 0.200 & 4.300 & 0.3000 & 0.2900\\
\bottomrule
\end{tabular}
\caption{Experiment 2: average selected powers over five
repetitions. R+$\gamma$ varies $\gamma$ with $\beta=1$.
The two $\beta$ methods vary $\beta$ with $\gamma=1$.}
\label{tab:exp2_powers}
\end{table}

Both movements reduce the influence of the counts relative
to the fitted membership distribution. \\

The matched comparison between R+$\gamma$ and R+$\beta$
uses the same restricted global fit. Their prediction
results are often close. Across the ten shape/noise
settings, every paired 95\% interval for the log-score
difference between R+$\beta$ and R+$\gamma$ includes zero.
The results therefore do not establish a consistent
predictive advantage for either power in this comparison.\\

The similar performance of R+$\beta$ and U+$\beta$ at
higher noise levels also shows that useful likelihood
tempering is possible with the restricted SD fit.
Its predictive benefit does not require removing the
shape restriction.

\paragraph{Better expected-count recovery does not
imply more accurate memberships.}

Table~\ref{tab:exp2_recovery} examines the highest noise
level, $\phi=0.2$. 
\begin{table}[H]
\centering
\small
\begin{tabular}{@{}llrr@{}}
\toprule
Truth & Method
& $\mathrm{RMSE}_{\mu}$
& $\mathrm{RMSE}_{\tau}$\\
\midrule
Above one & U
& 1.8825 & 0.1432\\
& R
& 1.8821 & \textbf{0.1430}\\
& R+$\gamma$
& 1.2705 & 0.1457\\
& R+$\beta$
& \textbf{1.2632} & 0.1463\\
& U+$\beta$
& 1.2634 & 0.1466\\
& NB
& 1.2209 & 0.2164\\
\addlinespace
Below one & U
& 1.7265 & \textbf{0.2052}\\
& R
& 1.7289 & 0.2059\\
& R+$\gamma$
& \textbf{1.6040} & 0.2120\\
& R+$\beta$
& 1.6083 & 0.2164\\
& U+$\beta$
& 1.6124 & 0.2165\\
& NB
& 1.5220 & 0.1751\\
\bottomrule
\end{tabular}
\caption{Experiment 2: recovery of expected counts and
memberships at $\phi=0.2$. Results are averages over five
repetitions. Lower values are better. Bold values identify
the best average among the Poisson-based methods within
each shape regime and measure (NB is reported as a reference
benchmark and is excluded from the bolding).}
\label{tab:exp2_recovery}
\end{table}

Tempering improves recovery of the expected counts
at this noise level. For example, U+$\beta$ reduces
$\mathrm{RMSE}_{\mu}$ from 1.8825 to 1.2634 under
above-one truth. This improvement does not extend to membership recovery.
At $\phi=0.2$, both calibrated Poisson methods in the main
comparison have higher membership RMSE than their ordinary
counterparts. More generally, U+$\beta$ has a slightly
higher average membership RMSE than U in every setting
of this experiment. The powers are selected to predict withheld counts, rather
than to minimise membership error. These results show why
the two outcomes must be assessed separately: better
predictions do not necessarily imply membership estimates
closer to the truth.\\

To illustrate how this can occur, recall the
two-profile example in Section~\ref{sec:cond_obs}. Suppose
the true intensities are 4 and 16, and the true
memberships are $(0.5,0.5)^\top$, giving a true
expected count of 8. Now suppose that the fitted
intensities are instead 4 and 64. Using the true memberships with these fitted
intensities gives
\[
\widehat\mu_{ij}=4^{0.5}64^{0.5}=16.
\]
However, using the less accurate membership
vector $(0.75,0.25)^\top$ gives
\[
\widehat\mu_{ij}=4^{0.75}64^{0.25}=8.
\]
In this example, an inaccurate membership estimate
compensates for an inaccurate profile intensity,
recovering the correct expected count. This
illustrates one reason why improvements in
prediction and membership recovery need not
occur together.\\

The fitted NB model gives the best average count RMSE
at the higher noise levels in both shape regimes.
At $\phi=0.2$, it also gives the lowest
$\mathrm{RMSE}_{\mu}$ in both regimes.
Its membership recovery is less consistent: it is best
under below-one truth but has a higher membership RMSE
than every Poisson method under above-one truth.
Correctly specifying the conditional count family therefore
does not guarantee the best membership recovery.

\paragraph{Neither posterior means nor MAP estimates
perform best on every measure.}
Table~\ref{tab:exp2_map} compares restricted posterior-mean
and MAP estimates at $\phi=0.2$. Each estimator has its
own calibrated $\gamma$. Unlike Experiment 1, the posterior
mean does not have the better average result on every
measure.

\begin{table}[H]
\centering
\small
\setlength{\tabcolsep}{4pt}
\begin{tabular}{@{}lrrrrrr@{}}
\toprule
& \multicolumn{2}{c}{Mean selected $\gamma$}
& \multicolumn{2}{c}{Log score}
& \multicolumn{2}{c}{$\mathrm{RMSE}_{\tau}$}\\
\cmidrule(lr){2-3}
\cmidrule(lr){4-5}
\cmidrule(lr){6-7}
Truth & Mean & MAP & Mean & MAP & Mean & MAP\\
\midrule
Above one
& 9.100 & 8.400
& -3.03109 & \textbf{-3.03016}
& 0.1457 & \textbf{0.1449}\\
Below one
& 4.300 & 5.533
& \textbf{-3.09731} & -3.10828
& 0.2120 & \textbf{0.2115}\\
\bottomrule
\end{tabular}
\caption{Experiment 2: restricted posterior-mean and MAP
estimates at $\phi=0.2$, with $\gamma$ calibrated separately
for each estimator.}
\label{tab:exp2_map}
\end{table}

Under above-one truth, calibrated MAP has a slightly
higher average log score and lower membership RMSE.
Under below-one truth, the posterior mean gives the
higher log score, while MAP has a slightly lower
membership RMSE. This secondary comparison does not
identify one estimator as uniformly preferable.\\

The results suggest that both powers can improve count prediction when
the Poisson observation model understates count variation.
The predictive gains are clearer at higher noise levels
than in the clean benchmark. They do not generally
produce better membership recovery however.

\subsection{Experiment 3: Excess Zeros in the Counts}
\label{sec:exp3}

Experiment~2 introduced additional count variation through
Gamma-Poisson noise. This experiment considers a different
departure from the Poisson model: some counts are forced
to zero. We examine whether tempering also helps
under this count distribution, using the same main methods
as in Experiment~2.

\subsubsection{Simulation design}

The shape regimes, scale parameters, sample sizes and
calibration procedure follow the general settings.
We use moderate profile separation and the same true
profile intensities as in Experiment~2.
The SD memberships are not perturbed.\\

For each individual and feature, independently generate
\[
B_{ij}\sim\operatorname{Bernoulli}(1-p),
\qquad
Y_{ij}\mid\boldsymbol\tau_i
\sim\operatorname{Poisson}\left(\frac{\mu_{ij}}{1-p}\right),
\]
with $B_{ij}$ and $Y_{ij}$ independent conditional on
memberships. The observed count is
\[
X_{ij}=B_{ij}Y_{ij}.
\]
If $B_{ij}=0$, the count is forced to zero.
If $B_{ij}=1$, the observed count is the Poisson draw
$Y_{ij}$.\\

Dividing the Poisson mean by $1-p$ compensates for
the forced zeros, giving
\[
\mathbb E[X_{ij}\mid\boldsymbol\tau_i]=\mu_{ij},
\qquad
\operatorname{Var}(X_{ij}\mid\boldsymbol\tau_i)
=
\mu_{ij}+\frac{p}{1-p}\mu_{ij}^{2}.
\]
To connect this experiment with Experiment~2, define
\[
\phi=\frac{p}{1-p},
\qquad
p=\frac{\phi}{1+\phi},
\]
and use $\phi\in\{0,0.025,0.05,0.1,0.2\}$. At a given $\phi$, the two experiments have the same
conditional mean and variance, but different count
distributions. Here, $\phi$ controls the amount of additional variation
through $p=\phi/(1+\phi)$, the probability of forcing
a count to zero. For example, $\phi=0.2$ gives
$p=1/6$.\\

An observed count can equal zero in two ways:
\begin{enumerate}
    \item $B_{ij}=0$: the count is forced to zero,
    regardless of $Y_{ij}$. This occurs with probability $p$.
    \item $B_{ij}=1$ and $Y_{ij}=0$: the Poisson draw
    itself is zero. This occurs with probability
    $(1-p)\Pr(Y_{ij}=0\mid\boldsymbol\tau_i)$.
\end{enumerate}
These cases cannot occur together, so
\[
\begin{aligned}
\Pr(X_{ij}=0\mid\boldsymbol\tau_i)
&=
p+(1-p)\Pr(Y_{ij}=0\mid\boldsymbol\tau_i)\\
&=
p+(1-p)\exp\left(-\frac{\mu_{ij}}{1-p}\right).
\end{aligned}
\]
The second equality uses the fact that a Poisson variable
with mean $\lambda$ equals zero with probability
$e^{-\lambda}$. Thus, $p$ is the probability of forcing
a count to zero. The total probability of observing zero
is larger because the Poisson component can also generate
zeros.\\

The same mechanism is applied independently to training,
calibration and test counts. Setting $p=0$ recovers the
clean Poisson setting. 

\paragraph{Methods compared.}

We use the same six posterior-mean comparisons as in
Experiment~2:
U, R, R+$\gamma$, R+$\beta$, U+$\beta$ and NB.\\

The restricted global fit imposes $a_k\geq1$.
R, R+$\gamma$ and R+$\beta$ share this fit, while
U and U+$\beta$ share the unrestricted fit.
For these Poisson methods, global parameters are estimated
using the ordinary Poisson marginal likelihood and are
then held fixed. The powers act only during individual
membership estimation:
R+$\gamma$ varies $\gamma$ with $\beta=1$, while the
two $\beta$ methods vary $\beta$ with $\gamma=1$.\\

NB uses an unrestricted SD model with a fitted NB
observation distribution and ordinary posterior-mean
inference. Unlike Experiment~2, NB is not the true
conditional count family here. It is an alternative
fitted model that allows overdispersion.

\subsubsection{Results}

\paragraph{Tempering improves average log scores
at higher levels of zero inflation.}
Table~\ref{tab:exp3_prediction} reports the prediction
results. At low zero-inflation levels, the differences
between the Poisson methods are small.
Larger differences appear at $\phi=0.1$ and $\phi=0.2$.

\begin{table}[H]
\centering
\small
\setlength{\tabcolsep}{4pt}
\begin{tabular}{@{}llrrrrrr@{}}
\toprule
Truth & $\phi$ & U & R & R+$\gamma$
& R+$\beta$ & U+$\beta$ & NB\\
\midrule
\multicolumn{8}{c}{Panel A: Mean log score}\\
\midrule
Above one & 0.000
& -2.37162 & -2.37089 & \textbf{-2.37076}
& -2.37210 & -2.37302 & -2.37163\\
& 0.025
& -2.50044 & -2.49825 & \textbf{-2.49783}
& -2.49852 & -2.50083 & -2.50246\\
& 0.050
& -2.66350 & -2.66379 & -2.66100
& \textbf{-2.65989} & -2.66098 & -2.66370\\
& 0.100
& -3.11820 & -2.98670 & -2.95132
& \textbf{-2.94290} & -3.00315 & -3.09895\\
& 0.200
& -4.53861 & -3.79452 & \textbf{-3.44060}
& -3.47652 & -3.95373 & -3.98842\\
\addlinespace
Below one & 0.000
& -2.34308 & \textbf{-2.34225} & -2.34505
& -2.34348 & -2.34422 & -2.34307\\
& 0.025
& -2.47405 & -2.47426 & -2.47451
& -2.47437 & \textbf{-2.47398} & -2.47389\\
& 0.050
& -2.68119 & -2.68207 & -2.67968
& -2.67978 & \textbf{-2.67898} & -2.67378\\
& 0.100
& -2.98352 & -2.98376 & -2.97201
& -2.96475 & \textbf{-2.96468} & -2.95382\\
& 0.200
& -3.42854 & -3.42894 & -3.38073
& -3.35928 & \textbf{-3.35904} & -3.42603\\
\midrule
\multicolumn{8}{c}{Panel B: Count RMSE}\\
\midrule
Above one & 0.000
& 2.8342 & 2.8322 & \textbf{2.8300}
& 2.8364 & 2.8388 & 2.8342\\
& 0.025
& 3.0730 & 3.0646 & \textbf{3.0642}
& 3.0696 & 3.0776 & 3.0790\\
& 0.050
& 3.3672 & 3.3677 & 3.3613
& \textbf{3.3562} & 3.3585 & 3.3685\\
& 0.100
& 4.0427 & 3.9304 & 3.8926
& \textbf{3.8798} & 3.9844 & 4.0828\\
& 0.200
& 5.1316 & 4.8541 & \textbf{4.6407}
& 4.6934 & 5.1621 & 5.1291\\
\addlinespace
Below one & 0.000
& 2.7611 & \textbf{2.7591} & 2.7717
& 2.7620 & 2.7638 & 2.7611\\
& 0.025
& \textbf{3.0897} & 3.0898 & 3.0919
& 3.0903 & 3.0899 & 3.0894\\
& 0.050
& 3.5492 & 3.5510 & 3.5455
& 3.5390 & \textbf{3.5376} & 3.5257\\
& 0.100
& 4.0373 & 4.0371 & 4.0080
& \textbf{3.9992} & 3.9996 & 3.9809\\
& 0.200
& 4.7631 & 4.7638 & 4.6964
& 4.6511 & \textbf{4.6505} & 4.7039\\
\bottomrule
\end{tabular}
\caption{Experiment~3: average test prediction performance
over five repetitions. Higher log scores and lower count
RMSE values are better. Bold entries identify the best
average among the Poisson methods.}
\label{tab:exp3_prediction}
\end{table}

Under above-one truth at $\phi=0.2$, R+$\gamma$ has the
best average log score and count RMSE among the Poisson
methods. Relative to R, the log score increases from
$-3.79452$ to $-3.44060$, and count RMSE falls from
$4.8541$ to $4.6407$. R+$\beta$ also improves both
averages.\\

U+$\beta$ behaves differently in this setting.
Its log score improves from $-4.53861$ to $-3.95373$,
but count RMSE increases from $5.1316$ to $5.1621$.
Thus, a better log score does not necessarily mean
a lower count RMSE.

\paragraph{Average likelihood powers decrease
as zero inflation increases.}
Table~\ref{tab:exp3_powers} reports the average selected
powers. The two $\beta$ methods generally select smaller
powers as zero inflation increases.

\begin{table}[H]
\centering
\small
\begin{tabular}{@{}llrrrr@{}}
\toprule
Truth & $\phi$ & $p$
& $\widehat\gamma$: R+$\gamma$
& $\widehat\beta$: R+$\beta$
& $\widehat\beta$: U+$\beta$\\
\midrule
Above one & 0.000 & 0.0000 & 1.3250 & 1.0500 & 1.0500\\
& 0.025 & 0.0244 & 1.9000 & 0.5025 & 0.5650\\
& 0.050 & 0.0476 & 1.9667 & 0.3950 & 0.4000\\
& 0.100 & 0.0909 & 2.9000 & 0.2400 & 0.2500\\
& 0.200 & 0.1667 & 14.2667 & 0.1400 & 0.0050\\
\addlinespace
Below one & 0.000 & 0.0000 & 1.5833 & 0.9000 & 1.1750\\
& 0.025 & 0.0244 & 1.5000 & 0.7250 & 0.8125\\
& 0.050 & 0.0476 & 2.3833 & 0.5875 & 0.5875\\
& 0.100 & 0.0909 & 2.1667 & 0.4500 & 0.4500\\
& 0.200 & 0.1667 & 5.5500 & 0.3550 & 0.3550\\
\bottomrule
\end{tabular}
\caption{Experiment~3: forced-zero probabilities and
average selected powers over five repetitions.
The forced-zero probability is $p=\phi/(1+\phi)$.}
\label{tab:exp3_powers}
\end{table}

\paragraph{Most log-score gains remain uncertain
across repetitions.}
Table~\ref{tab:exp3_paired} compares each calibrated
method with its corresponding ordinary method.
Thus, R+$\gamma$ and R+$\beta$ are compared with R,
while U+$\beta$ is compared with U.
Each comparison holds the global parameters fixed.

\begin{table}[H]
\centering
\scriptsize
\setlength{\tabcolsep}{3pt}
\begin{tabular}{@{}llrrr@{}}
\toprule
Truth & $\phi$
& R+$\gamma$ minus R
& R+$\beta$ minus R
& U+$\beta$ minus U\\
\midrule
Above one & 0.000
& +0.0001 [-0.0042, 0.0044]
& -0.0012 [-0.0025, 0.0001]
& -0.0014 [-0.0031, 0.0004]\\
& 0.025
& +0.0004 [-0.0024, 0.0032]
& -0.0003 [-0.0024, 0.0018]
& -0.0004 [-0.0063, 0.0055]\\
& 0.050
& +0.0028 [-0.0023, 0.0079]
& +0.0039 [-0.0055, 0.0133]
& +0.0025 [-0.0060, 0.0111]\\
& 0.100
& +0.0354 [-0.0478, 0.1186]
& +0.0438 [-0.0366, 0.1242]
& +0.1151 [-0.0740, 0.3041]\\
& 0.200
& +0.3539 [-0.0321, 0.7400]
& +0.3180 [-0.0659, 0.7019]
& +0.5849 [-0.2173, 1.3870]\\
\addlinespace
Below one & 0.000
& -0.0028 [-0.0093, 0.0037]
& -0.0012 [-0.0068, 0.0044]
& -0.0011 [-0.0064, 0.0041]\\
& 0.025
& -0.0002 [-0.0010, 0.0005]
& -0.0001 [-0.0020, 0.0018]
& +0.0001 [-0.0012, 0.0014]\\
& 0.050
& +0.0024 [-0.0045, 0.0092]
& +0.0023 [-0.0027, 0.0072]
& +0.0022 [-0.0023, 0.0068]\\
& 0.100
& +0.0118 [-0.0050, 0.0286]
& \textbf{+0.0190 [0.0040, 0.0341]}
& \textbf{+0.0188 [0.0038, 0.0339]}\\
& 0.200
& +0.0482 [-0.0208, 0.1172]
& +0.0697 [-0.0032, 0.1425]
& +0.0695 [-0.0019, 0.1409]\\
\bottomrule
\end{tabular}
\caption{Experiment~3: paired test log-score gains
from calibration. Brackets contain 95\% $t$ intervals.
Bold entries have intervals entirely above zero.}
\label{tab:exp3_paired}
\end{table}

All ten intervals for the R+$\gamma$ log-score gain
include zero. For R+$\beta$ and U+$\beta$, the intervals
exclude zero only under below-one truth at $\phi=0.1$.\\

The direct comparison (not shown in any table) between R+$\beta$ and R+$\gamma$
uses the same restricted global fit.
All ten paired intervals for their log-score differences
include zero. These results do not establish a consistent
log-score advantage for either power.
The intervals comparing U+$\beta$ with R+$\beta$ also
include zero in every setting.

\paragraph{Expected-count recovery improves more
consistently than membership recovery.}
Table~\ref{tab:exp3_recovery} reports recovery errors
at $\phi=0.2$. R+$\gamma$ has the lowest average
expected-count RMSE among the methods under
above-one truth, while R+$\beta$ has the lowest average
under below-one truth. U+$\beta$ has the lowest average membership RMSE under
above-one truth. Under below-one truth, ordinary R has
the lowest average membership RMSE.

\begin{table}[H]
\centering
\small
\begin{tabular}{@{}llrr@{}}
\toprule
Truth & Method
& $\mathrm{RMSE}_{\mu}$
& $\mathrm{RMSE}_{\tau}$\\
\midrule
Above one & U
& 2.6159 & 0.3795\\
& R
& 2.1335 & 0.3112\\
& R+$\gamma$
& \textbf{1.6999} & 0.3592\\
& R+$\beta$
& 1.7260 & 0.3005\\
& U+$\beta$
& 2.5536 & \textbf{0.2476}\\
& NB
& 2.5372 & 0.3667\\
\addlinespace
Below one & U
& 1.9727 & 0.1839\\
& R
& 1.9718 & \textbf{0.1826}\\
& R+$\gamma$
& 1.7617 & 0.2001\\
& R+$\beta$
& \textbf{1.6033} & 0.2018\\
& U+$\beta$
& 1.6041 & 0.2025\\
& NB
& 1.6906 & 0.2048\\
\bottomrule
\end{tabular}
\caption{Experiment~3: recovery at $\phi=0.2$,
averaged over five repetitions. Lower values are
better. Bold entries identify the best average
among the methods.}
\label{tab:exp3_recovery}
\end{table}

Table~\ref{tab:exp3_recovery_intervals} assesses uncertainty
in the changes produced by calibration.

\begin{table}[H]
\centering
\small
\setlength{\tabcolsep}{3pt}
\begin{tabular}{@{}llrlrl@{}}
\toprule
& & \multicolumn{2}{c}{Expected-count RMSE difference}
& \multicolumn{2}{c}{Membership RMSE difference}\\
\cmidrule(lr){3-4}
\cmidrule(lr){5-6}
Truth & Comparison
& Mean & 95\% interval
& Mean & 95\% interval\\
\midrule
Above one & R+$\gamma$ minus R
& \textbf{-0.4337}
& $\boldsymbol{[-0.8171,\,-0.0502]}$
& +0.0480
& $[0.0013,\,0.0947]$\\
& R+$\beta$ minus R
& \textbf{-0.4076}
& $\boldsymbol{[-0.7927,\,-0.0224]}$
& \textbf{-0.0107}
& $\boldsymbol{[-0.0189,\,-0.0026]}$\\
& U+$\beta$ minus U
& -0.0623
& $[-0.3041,\,0.1795]$
& \textbf{-0.1319}
& $\boldsymbol{[-0.1631,\,-0.1008]}$\\
\addlinespace
Below one & R+$\gamma$ minus R
& \textbf{-0.2101}
& $\boldsymbol{[-0.4088,\,-0.0115]}$
& +0.0175
& $[-0.0018,\,0.0368]$\\
& R+$\beta$ minus R
& \textbf{-0.3686}
& $\boldsymbol{[-0.6557,\,-0.0814]}$
& +0.0192
& $[0.0047,\,0.0338]$\\
& U+$\beta$ minus U
& \textbf{-0.3686}
& $\boldsymbol{[-0.6540,\,-0.0833]}$
& +0.0185
& $[0.0039,\,0.0332]$\\
\bottomrule
\end{tabular}
\caption{Experiment~3: paired recovery-error differences
at $\phi=0.2$, based on five repetitions.
Negative differences favour calibration.
Bold entries have intervals entirely below zero.}
\label{tab:exp3_recovery_intervals}
\end{table}

For both shape regimes, R+$\gamma$ and R+$\beta$ reduce
expected-count RMSE relative to R, with paired intervals
entirely below zero. U+$\beta$ gives a clear reduction
relative to U only under below-one truth; its above-one
interval includes zero. Membership recovery differs. Under above-one truth,
R+$\gamma$ increases membership RMSE relative to R,
with an interval entirely above zero.
R+$\beta$ and U+$\beta$ reduce membership RMSE relative
to their own baselines, with intervals entirely below zero. Under below-one truth, both $\beta$ methods increase
membership RMSE, with intervals entirely above zero.
The interval for R+$\gamma$ includes zero.
Thus, better recovery of expected counts does not
necessarily mean better recovery of memberships.\\

The results suggest that tempering can improve
prediction and expected-count recovery under excess
zeros as well as Gamma-Poisson overdispersion.
However, the evidence depends on the metric and shape
regime, and no consistent log-score advantage is
established between the two powers.

\subsection{Experiment 4: Why does likelihood tempering help?}
\label{sec:exp4}

Experiment~2 found predictive benefits from tempering
when overdispersion affected both training counts
and the observed counts used to estimate memberships.
However, that experiment changed both sources together.
It therefore did not show whether the benefits depended
on inaccurate global parameter estimates, noisy
individual observations, or both.\\

We investigate this question in two steps.
Part A supplies the true global parameters: $\mathbf a$,
$\boldsymbol\rho$ and $\boldsymbol\Lambda$.
This checks whether tempering can help even when
there are no global estimation errors.\\

Part B then estimates the global parameters and
separately changes overdispersion in training counts
and observed counts. This examines how the benefit
changes when each source is present alone or together
with the other.

\subsubsection{Simulation design}

We use moderate profile separation, both true shape
regimes and five repetitions. The remaining settings
follow the general simulation design. All membership
estimates are posterior means, and the SD power is fixed
at $\gamma=1$.\\

As in Experiment~2, overdispersed counts are generated
using Gamma-Poisson noise:
\[
\mathbb E[X_{ij}\mid\boldsymbol\tau_i]=\mu_{ij},
\qquad
\operatorname{Var}(X_{ij}\mid\boldsymbol\tau_i)
=
\mu_{ij}+\phi\mu_{ij}^{2}.
\]
We call counts \emph{clean} when $\phi=0$ and
\emph{noisy} when $\phi=0.2$.\\

The experiment has two parts.

\paragraph{Part A: Supply the true global parameters.}

We first supply the true values of
$\mathbf a$, $\boldsymbol\rho$ and
$\boldsymbol\Lambda$.
No global parameters are estimated from training counts
in this part. Consequently, any benefit from tempering
cannot be attributed to correcting errors in fitted
global parameters.\\

We consider
\[
\phi\in\{0,0.025,0.05,0.1,0.2\}
\]
and compare:
\begin{enumerate}
    \item ordinary Poisson membership inference,
    using $\beta=1$;
    \item tempered Poisson membership inference,
    with $\beta$ selected using calibration individuals;
    \item correctly specified NB membership inference,
    using the true global parameters, the true $\phi$
    and $\beta=1$.
\end{enumerate}
At $\phi=0$, the NB reference reduces to the ordinary
Poisson method.\\

The calibration rule and prediction formula
remain unchanged. In particular, supplying true global
parameters does not imply that memberships are known:
they must still be estimated from the observed counts.

\paragraph{Part B: Change where overdispersion occurs.}

We then estimate the global parameters and separately
control overdispersion in:
\[
\phi_{\mathrm{train}}
\quad\text{and}\quad
\phi_O,
\]
where $\phi_{\mathrm{train}}$ applies to training counts
and $\phi_O$ applies to the observed features used for
calibration and test membership estimation.\\

Both take values in $\{0,0.2\}$, producing the four cases
in Table~\ref{tab:exp4_design}.

\begin{table}[H]
\centering
\small
\begin{tabular}{@{}ccp{8cm}@{}}
\toprule
$\phi_{\mathrm{train}}$ & $\phi_O$ & Purpose\\
\midrule
0 & 0
& Reference case with clean training and observed counts.\\
\addlinespace
0 & 0.2
& Examine noisy observed counts while fitting the global
parameters using clean training counts.\\
\addlinespace
0.2 & 0
& Examine global parameters fitted to noisy training counts
while keeping observed counts clean.\\
\addlinespace
0.2 & 0.2
& Examine both sources of overdispersion together.\\
\bottomrule
\end{tabular}
\caption{The four noise-location cases in Experiment~4.
The withheld prediction targets are identical across
these cases and have overdispersion $\phi_H=0.2$.}
\label{tab:exp4_design}
\end{table}

Within each repetition, the clean and noisy training
datasets contain the same individuals, with the same
true memberships and expected counts. Only their
realised counts differ. We fit one unrestricted
SD-Poisson model to the clean training counts and
another to the noisy training counts. Each fitted model is then used with both clean and
noisy observed counts. Thus, changing $\phi_O$ does
not trigger another global fit.\\

We use the same calibration individuals in all four cases.
We also use the same test individuals in all four cases.
Each individual's true memberships $\boldsymbol\tau_i$
and expected counts $\mu_{ij}$ stay the same. For each individual, we generate the withheld counts
once, using overdispersion $\phi_H=0.2$. Every case
predicts these same withheld counts. Thus, we change
the training counts or the observed counts used to
estimate memberships, while keeping the counts we
want to predict fixed.\\

Within each case, we compare ordinary unrestricted
SD inference, U, with its tempered version, U+$\beta$.
The two methods share the same fitted global parameters.
We select $\beta$ separately in each case using
calibration individuals only. Global training fits
always use the ordinary Poisson likelihood.

\subsubsection{Results}

\paragraph{Some recovery benefits remain when the
true global parameters are supplied.}

The clearest remaining benefit is improved recovery
of expected counts at $\phi=0.2$.
Tempering lowers expected-count RMSE in both shape
regimes, and both paired confidence intervals exclude
zero (Tables~\ref{tab:exp4_known_recovery}
and~\ref{tab:exp4_known_recovery_intervals}).
Thus, this improvement can occur without global
parameter estimation error.

\begin{table}[H]
\centering
\small
\setlength{\tabcolsep}{4pt}
\begin{tabular}{@{}llrrrr@{}}
\toprule
Truth & Method
& Log score
& Count RMSE
& $\mathrm{RMSE}_{\mu}$
& $\mathrm{RMSE}_{\tau}$\\
\midrule
Above one & Poisson
& -3.00277 & 4.4797 & 1.1733 & 0.1241\\
& Poisson+$\beta$
& -3.00067 & 4.4756 & \textbf{1.0921} & \textbf{0.1160}\\
& True NB
& -2.99691 & 4.4680 & 1.0576 & 0.1122\\
\addlinespace
Below one & Poisson
& -3.07333 & 4.7901 & 1.5052 & 0.1593\\
& Poisson+$\beta$
& -3.06469 & \textbf{4.7615} & \textbf{1.4830} & 0.1573\\
& True NB
& -3.05867 & 4.7497 & 1.4434 & 0.1531\\
\bottomrule
\end{tabular}
\caption{Experiment~4, Part A: performance at
$\phi=0.2$ using true global parameters, averaged
over five repetitions. Higher log scores and lower
RMSE values are better. Bold entries identify
tempered-Poisson improvements supported by paired
95\% intervals excluding zero (True NB is an
unbolded reference using the correct count
distribution and true dispersion).}
\label{tab:exp4_known_recovery}
\end{table}

The average selected powers at this noise level are
$0.5025$ for above-one truth and $0.3850$ for below-one
truth. Giving the Poisson likelihood less influence
therefore improves expected-count recovery even
though the supplied population parameters are correct.\\

The other measures give less consistent evidence.
Membership recovery improves clearly only under
above-one truth, while realised-count RMSE improves
clearly only under below-one truth.
The log-score intervals include zero in both regimes.

\begin{table}[H]
\centering
\small
\begin{tabular}{@{}llrl@{}}
\toprule
Truth & Metric
& Mean change
& Paired 95\% interval\\
\midrule
Above one & Log score
& +0.00210
& $[-0.00859,\,0.01278]$\\
& Count RMSE
& -0.00409
& $[-0.02641,\,0.01822]$\\
& $\mathrm{RMSE}_{\mu}$
& \textbf{-0.08120}
& $\boldsymbol{[-0.13636,\,-0.02605]}$\\
& $\mathrm{RMSE}_{\tau}$
& \textbf{-0.00810}
& $\boldsymbol{[-0.01404,\,-0.00217]}$\\
\addlinespace
Below one & Log score
& +0.00864
& $[-0.00353,\,0.02082]$\\
& Count RMSE
& \textbf{-0.02864}
& $\boldsymbol{[-0.05486,\,-0.00243]}$\\
& $\mathrm{RMSE}_{\mu}$
& \textbf{-0.02224}
& $\boldsymbol{[-0.03866,\,-0.00582]}$\\
& $\mathrm{RMSE}_{\tau}$
& -0.00201
& $[-0.00416,\,0.00015]$\\
\bottomrule
\end{tabular}
\caption{Experiment~4, Part A: changes from tempering
at $\phi=0.2$, calculated as Poisson+$\beta$ minus
ordinary Poisson. Positive changes favour tempering
for the log score; negative changes favour tempering
for RMSE. Intervals are paired 95\% $t$ intervals
based on five repetitions. Bold entries identify
improvements with intervals excluding zero.}
\label{tab:exp4_known_recovery_intervals}
\end{table}

Across the full range of noise levels, no paired
log-score interval establishes a positive gain
from tempering. The conclusion is therefore specific:
some benefit remains in expected-count recovery,
rather than a consistent improvement in every
performance measure.\\

Part A therefore shows that tempering's benefits
need not depend entirely on inaccurate global
parameter estimates. Part B returns to estimated
parameters and examines how the benefits change
when overdispersion affects training counts,
observed counts, or both.

\paragraph{The largest gains occur when training and
observed counts are both noisy.}

Table~\ref{tab:exp4_location_prediction} reports the
paired noise-location comparisons. Define $\Delta_{\mathrm{score}}
=
\operatorname{Score}(\mathrm{U}+\beta)
-
\operatorname{Score}(\mathrm{U})$. Positive differences favour tempering.

\begin{table}[H]
\centering
\small
\setlength{\tabcolsep}{3pt}
\begin{tabular}{@{}lllrrlrr@{}}
\toprule
& & & & & &
\multicolumn{2}{c}{Count RMSE}\\
\cmidrule(lr){7-8}
Truth & Training & Observed
& Mean $
\hat \beta$
& $\Delta_{\mathrm{score}}$
& Paired 95\% interval
& U & U+$\beta$\\
\midrule
Above one & Clean & Clean
& 3.9625 & -0.00340
& $[-0.01452,\,0.00772]$
& \textbf{4.5240} & 4.5302\\
& Clean & Noisy
& 0.4250 & +0.00356
& $[-0.01472,\,0.02185]$
& 4.5707 & \textbf{4.5634}\\
& Noisy & Clean
& 0.6250 & +0.00961
& $[-0.00606,\,0.02528]$
& 4.5944 & \textbf{4.5823}\\
& Noisy & Noisy
& 0.1700 & \textbf{+0.06285}
& $[0.02565,\,0.10006]$
& 4.7359 & \textbf{4.5997}\\
\addlinespace
Below one & Clean & Clean
& 13.7500 & -0.00243
& $[-0.00982,\,0.00495]$
& \textbf{4.6050} & 4.6065\\
& Clean & Noisy
& 0.3950 & \textbf{+0.01098}
& $[0.00019,\,0.02176]$
& 4.6841 & \textbf{4.6687}\\
& Noisy & Clean
& 0.3700 & \textbf{+0.01078}
& $[0.00063,\,0.02093]$
& 4.6735 & \textbf{4.6478}\\
& Noisy & Noisy
& 0.2200 & \textbf{+0.04018}
& $[0.01086,\,0.06951]$
& 4.7759 & \textbf{4.6924}\\
\bottomrule
\end{tabular}
\caption{Experiment~4, Part B: prediction results
across noise locations, averaged over five repetitions.
Bold log-score differences have paired 95\% intervals
entirely above zero. Bold count RMSE values identify
the better method within each row. Withheld counts
are identical across the four cases and have
$\phi_H=0.2$.}
\label{tab:exp4_location_prediction}
\end{table}

With clean training and clean observed counts,
tempering gives no average prediction improvement. With clean training and noisy observed counts,
tempering improves the average log score in both
shape regimes. The paired interval excludes zero
for below-one truth, but not for above-one truth.
Because the fitted global parameters are unchanged
between the clean and noisy observed-count cases,
this comparison allows us to examine how noisy
observed counts affect membership estimates and
the resulting predictions.\\

With noisy training and clean observed counts,
tempering also improves the average log score in
both regimes. Again, the interval excludes zero
only for below-one truth. In this case, the counts used to estimate individual
memberships follow the Poisson model. However, the
global parameters were fitted using overdispersed
training counts and may therefore be inaccurate. The prediction improvement suggests that tempering
can help when the fitted global parameters are
inaccurate, even if an individual's observed counts
are Poisson.\\

The largest average gains occur when both sources
are noisy. Both paired log-score intervals
are entirely above zero. Count RMSE also falls
from $4.7359$ to $4.5997$ for above-one truth and
from $4.7759$ to $4.6924$ for below-one truth.

\paragraph{Membership recovery depends on where the
noise occurs.}

Table~\ref{tab:exp4_location_recovery} shows that
prediction gains and membership gains do not always
occur together.

\begin{table}[H]
\centering
\small
\setlength{\tabcolsep}{4pt}
\begin{tabular}{@{}lllrrrr@{}}
\toprule
& & &
\multicolumn{2}{c}{$\mathrm{RMSE}_{\mu}$}
& \multicolumn{2}{c}{$\mathrm{RMSE}_{\tau}$}\\
\cmidrule(lr){4-5}
\cmidrule(lr){6-7}
Truth & Training & Observed
& U & U+$\beta$
& U & U+$\beta$\\
\midrule
Above one & Clean & Clean
& \textbf{0.9017} & 0.9564
& \textbf{0.1421} & 0.1467\\
& Clean & Noisy
& 1.2491 & \textbf{1.1488}
& 0.1807 & \textbf{0.1586}\\
& Noisy & Clean
& 1.1930 & \textbf{1.1181}
& \textbf{0.1656} & 0.1703\\
& Noisy & Noisy
& 1.7918 & \textbf{1.2728}
& \textbf{0.1763} & 0.1776\\
\addlinespace
Below one & Clean & Clean
& \textbf{1.0148} & 1.0333
& \textbf{0.1091} & 0.1100\\
& Clean & Noisy
& 1.5247 & \textbf{1.4697}
& 0.1585 & \textbf{0.1573}\\
& Noisy & Clean
& 1.2664 & \textbf{1.1688}
& \textbf{0.1816} & 0.1963\\
& Noisy & Noisy
& 1.9024 & \textbf{1.5852}
& \textbf{0.1962} & 0.2170\\
\bottomrule
\end{tabular}
\caption{Experiment~4, Part B: recovery of expected
counts and memberships, averaged over five repetitions.
Lower values are better. Bold entries identify the
better method within each metric and row.}
\label{tab:exp4_location_recovery}
\end{table}

When training counts are clean and observed counts
are noisy, tempering reduces both expected-count
and membership RMSE in both shape regimes. This suggests that giving the noisy observed counts
less influence helps prevent them from pulling
membership estimates away from the true memberships.\\

When training counts are noisy, tempering reduces
expected-count RMSE but increases membership RMSE
in all four comparisons. In these cases, the
membership estimates giving better predictions
under the fitted profiles are not necessarily
closer to the true memberships. For example, with below-one truth and both sources
noisy, expected-count RMSE falls from $1.9024$ to
$1.5852$, while membership RMSE rises from $0.1962$
to $0.2170$. Thus, tempering can improve predictions
without recovering more accurate memberships.\\

Taken together, the results are consistent with
two roles for likelihood tempering. It can reduce
sensitivity to noisy observed counts, and it can
change membership estimates in ways that improve
prediction under global parameters fitted to noisy
training counts. The largest average prediction
benefits occur when both sources are present.

\subsection{Additional Simulations} 

Appendix~\ref{app:separation} examines profile separation.
Under overdispersed counts, likelihood tempering
improves average count prediction at all three
separation levels, although the average log-score
gains are smaller under strong separation.
These prediction benefits do not consistently improve
membership recovery. Appendix~\ref{app:membership_misspecification} instead
changes the membership distribution while retaining
Poisson counts. Increasing the proportion of near-pure
individuals produces little consistent predictive
benefit from calibrating either power.\\

Together, these studies help define the scope of
the main findings. Tempering can help under count
misspecification, but its benefits depend on the
setting and do not automatically extend to
membership misspecification.

\section{Application: Bitcoin event counts}
\label{sec:btc16_application}

The simulations examined when tempering improves prediction
under different departures from the model. We now apply the
same methods to Bitcoin event counts. The application asks
whether the information observed during the first 18 hours
of a day can help predict event counts during its final
6 hours.

\subsection{Data and study design}

We use five-minute candlestick data for the BTC/USDT
spot market from Binance's public monthly archives.
Each raw CSV row represents one five-minute interval.
The files contain opening, highest, lowest and closing
prices, trading volumes, the number of trades, timestamps,
and taker-buy volumes.\\

The event definitions use the four quantities in
Table~\ref{tab:btc16_raw_fields}. Other fields, including
high and low prices, quote-asset volume and the number
of trades, are used in data-quality checks.

\begin{table}[H]
\centering
\small
\begin{tabular}{@{}lll@{}}
\toprule
Raw field & Symbol & Meaning\\
\midrule
Open & $O_t$ & Opening price of five-minute interval $t$\\
Close & $C_t$ & Closing price of five-minute interval $t$\\
Volume & $V_t$ & Total BTC volume traded during the interval\\
Taker-buy base volume & $V_t^{\mathrm B}$
& BTC volume for which the buyer was the taker\\
\bottomrule
\end{tabular}
\caption{Raw quantities used to define the events.
Prices are quoted in USDT and both volume measures
are expressed in BTC.}
\label{tab:btc16_raw_fields}
\end{table}

For each interval with positive volume, we calculate
the taker-buy share
\[
b_t=\frac{V_t^{\mathrm B}}{V_t}.
\]
For example, $b_t=0.60$ means that buyers were the
takers for 60\% of the BTC volume traded during that
interval. We also calculate the within-interval
log return,
\[
r_t=\log\left(\frac{C_t}{O_t}\right).
\]
Thus, the return compares the closing and opening
prices of the same five-minute interval.

\paragraph{The event thresholds are determined from
the training data.}

We calculate three thresholds using only observations
from complete days in the 2023 training sample:
\[
\begin{aligned}
q_{\mathrm L}
&=\widehat Q_{1/3}(b_t)
\approx 0.4484486,\\
q_{\mathrm H}
&=\widehat Q_{2/3}(b_t)
\approx 0.5249490,\\
d
&=\widehat Q_{1/3}(|r_t|)
\approx 0.0002986148,
\end{aligned}
\]
where $\widehat Q_p$ denotes the empirical
$p$-quantile of the relevant training observations.\\

The two buy-share thresholds divide the training
observations into approximately three equally sized
groups. We call the upper group strong buy pressure
and the lower group strong sell pressure. These labels
describe relatively high or low taker-buy shares;
they do not mean that the intervals contain only
buying or only selling.\\

The return threshold separates relatively small
price movements from larger movements. Approximately
one-third of the training absolute returns fall at
or below $d$. We classify these movements as muted.
The threshold is approximately a $0.0299\%$ price
movement.\\

All three thresholds are held fixed when constructing
the calibration and evaluation data. They are not
recalculated separately for each year.

\paragraph{Each feature counts bars satisfying an
event definition.}

We combine the buy-share and return conditions to
define four events:
\[
\begin{array}{lll}
\text{Event 1: Buy pressure / price up}
& b_t>q_{\mathrm H}
& \text{and } r_t>d,\\
\text{Event 2: Buy pressure / price down}
& b_t>q_{\mathrm H}
& \text{and } r_t<-d,\\
\text{Event 3: Sell pressure / price down}
& b_t<q_{\mathrm L}
& \text{and } r_t<-d,\\
\text{Event 4: Sell pressure / price up}
& b_t<q_{\mathrm L}
& \text{and } r_t>d.
\end{array}
\]

Intervals in the middle buy-share band,
$q_{\mathrm L}\leq b_t\leq q_{\mathrm H}$, do not
contribute to these counts. Neither do intervals
with muted returns, $|r_t|\leq d$.
These observations are left unclassified rather
than assigned to another event.\\

Each day is divided into four six-hour UTC windows:
00:00-06:00, 06:00-12:00, 12:00-18:00 and
18:00-24:00. Let $\mathcal B_{iw}$ contain the
five-minute intervals in window $w$ of day $i$.
For event $c\in\{1,2,3,4\}$, the corresponding
feature is
\[
x_{i,\,4(w-1)+c}
=
\sum_{t\in\mathcal B_{iw}}
\mathbf 1\{t\text{ satisfies event }c\},
\qquad w=1,\ldots,4.
\]

For example, the first feature, $x_{i, 1}$, counts five-minute
intervals between midnight and 06:00 with both
strong buy pressure and an upward return exceeding
$d$. A value of $x_{i, 1} = 20$ means that twenty five-minute
intervals satisfy this definition; it does not
mean twenty trades or twenty BTC.\\

Four events across four windows give sixteen
features per day. Each complete window contains
72 five-minute intervals, so every feature lies
between 0 and 72. The four counts within a window
need not sum to 72 because some intervals are
left unclassified. We retain only days with all 288 five-minute
observations and valid required fields. Missing bars
are not treated as zero counts.\\

We retain weekend observations. One incomplete day,
24 March 2023, is excluded. The resulting training sample
contains 364 days from 2023, and the calibration sample
contains all 366 days from 2024. The 2025 observations
are reserved for subsequent test evaluation.

\paragraph{Calibration uses the first eighteen hours to
predict the final six hours.}

Let $\mathcal O$ contain the twelve features from the first
three windows, and let $\mathcal H$ contain the four features
from the final window. For each calibration day $i$, we
estimate memberships using only $\mathbf x_{i,\mathcal O}$.
The four counts in $\mathcal H$ are used to select the
power, but are not used to estimate that day's memberships.\\

All retained days have exposure $e_i=1$. The predicted
mean for a withheld feature is therefore
\[
\widehat\mu_{ij}(\beta,\gamma)
=
\exp\left\{
\sum_{k=1}^{K}
\widehat\tau_{ik}(\beta,\gamma)
\log\widehat\lambda_{kj}
\right\},
\qquad j\in\mathcal H,
\]
where $\widehat{\boldsymbol\tau}_i(\beta,\gamma)$ is the
posterior mean based on the twelve observed features.
Each power is selected by maximising
\[
S_{\mathrm{cal}}(\beta,\gamma)
=
\frac{1}{366\times4}
\sum_{i\in\mathcal C}\sum_{j\in\mathcal H}
\log\operatorname{Pois}\left(
x_{ij};\widehat\mu_{ij}(\beta,\gamma)
\right).
\]
Thus, as before, the score evaluates Poisson predictions obtained
by substituting the estimated memberships into the mean.
Global parameters are estimated from 2023 and remain
fixed throughout calibration.

\subsection{Global fits}

\paragraph{The BIC rankings favour three restricted
profiles and four unrestricted profiles.}

We fit restricted and unrestricted SD models for
$K=2,\ldots,6$. Table~\ref{tab:btc16_bic} reports their
training BIC values. The minimum occurs at $K=3$ for
restricted SD and $K=4$ for unrestricted SD.\\

\begin{table}[H]
\centering
\small
\begin{tabular}{@{}rrr@{}}
\toprule
$K$ & Unrestricted SD & Restricted SD\\
\midrule
2 & 26507.54 & 26558.05\\
3 & 26243.06 & \textbf{26282.30}\\
4 & \textbf{26185.67} & 26285.35\\
5 & 26194.66 & 26300.58\\
6 & 26228.85 & 26340.80\\
\bottomrule
\end{tabular}
\caption{Training BIC values. Lower values are better. Here, $J=16$ and $N_{\mathrm{train}}=364$, so
$p_K=18K-1$.}
\label{tab:btc16_bic}
\end{table}

For the profile and membership comparisons below, we use
$K=3$ for both families, keeping the number of profiles
the same. We calibrate $\gamma$ only for the restricted
fit, where $\widehat a_k\geq1$ allows any finite
$\gamma\geq0$. In an unrestricted fit, shapes below
one impose an upper bound on the admissible power.
Likelihood-power calibration through $\beta$ does
not require this shape restriction. The unrestricted $K=3$
model is a matched comparison; it is not the unrestricted
BIC minimum.\\

The saved $K=3$ shape estimates are
\[
\widehat{\mathbf a}_{\mathrm R}
\approx(1.549,\,1.000,\,29.307),
\qquad
\widehat{\mathbf a}_{\mathrm U}
\approx(8.608,\,0.302,\,419.960).
\]
The restricted fit places one shape at the permitted
boundary of one. The unrestricted fit includes a shape
below one. We compare R with R+$\gamma$, and U with
U+$\beta$. 

\subsubsection{Profiles}

\begin{figure}[H]
\centering
\includegraphics[width=\textwidth]{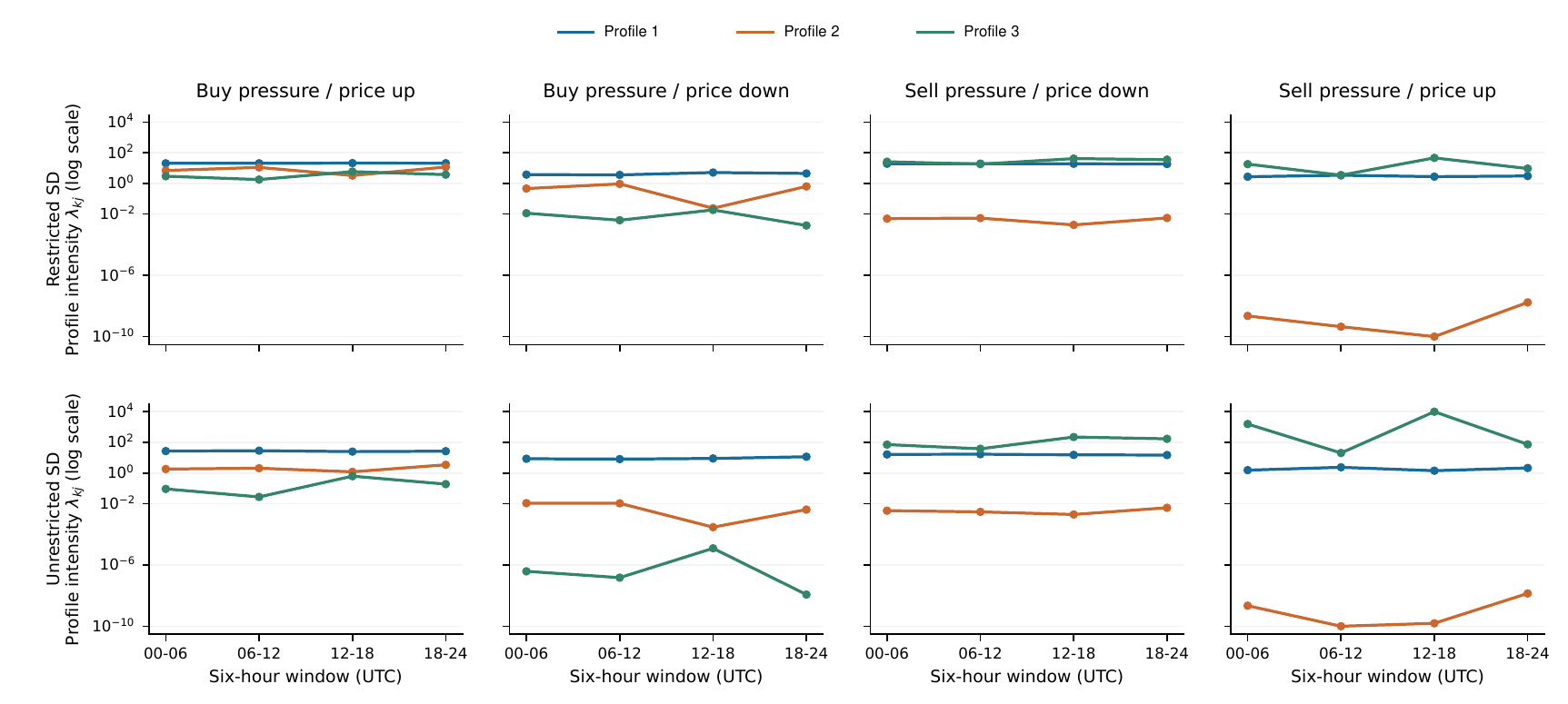}
\caption{Fitted $K=3$ profile intensities from the 2023
training sample.}
\label{fig:btc16_profiles}
\end{figure}

Figure~\ref{fig:btc16_profiles} shows the fitted
profile intensities, $\widehat\lambda_{kj}$, for all sixteen features\footnote{Profile labels are
aligned between the two fits by minimising the sum of
squared differences between corresponding log intensities
over the six possible permutations. This only relabels
profiles; it does not change either fitted model.}. The intensity $\lambda_{kj}$ is the expected count
for feature $j$ on a day belonging entirely to
Profile $k$. To see this, recall that $\mu_{ij}
=
\prod_{\ell=1}^{K}
\lambda_{\ell j}^{\tau_{i\ell}}$. If day $i$ belongs entirely to Profile $k$, then
$\tau_{ik}=1$ and all its other memberships are
zero. Consequently, $\mu_{ij}=\lambda_{kj}$.
For example, a buy pressure/price up intensity of 20 implies that
the model expects twenty qualifying five-minute
bars in that window for a day belonging entirely
to that profile.\\

Each colour in Figure \ref{fig:btc16_profiles} represents one profile.
The horizontal axis identifies the six-hour window,
and the vertical axis gives its fitted intensity
for the event type named above the panel.
A higher point therefore means a larger expected
count for that event and window under the profile.
Reading the same colour across the four panels
reveals the profile's overall event pattern.\\

\paragraph{Profile 1 has the highest buy-event
intensities.}

In both fits, the blue lines lie above the other
profiles in the buy pressure/price up and buy pressure/price down panels
throughout the day. Thus, a day belonging entirely
to Profile 1 would have higher expected counts
of both buy-event types than a day belonging
entirely to either of the other profiles.
This supports describing Profile 1 as having
the strongest buy-event pattern among the
three profiles.\\

Profile 1 also has substantial sell-event
intensities, so it does not represent exclusively
buying activity: its distinguishing
feature is its higher buy-event intensities relative
to the other profiles, rather than an absence
of sell events.

\paragraph{Profile 2 has very low sell-event
intensities.}
The orange lines lie close to zero in both
sell-event panels, particularly the sell pressure/price up
panel. This pattern appears across all four windows
in both fits. Profile 2 is therefore distinguished
by very low expected counts of events involving
strong selling pressure, whether prices move
upward or downward.

\paragraph{Profile 3 places greater emphasis on
sell events.}

The green lines show relatively low buy-event
intensities, especially for buy pressure/price down events,
alongside larger sell-event intensities.
Both sell pressure/price down and sell pressure/price up intensities are
particularly pronounced in the 12:00-18:00
window. This supports describing Profile 3
as a sell-event-dominated pattern.\\

The profile descriptions above provide one possible
interpretation of the fitted event patterns;
other interpretations may also be reasonable.
We therefore retain numerical profile labels
rather than assign definitive economic meanings
to the profiles. The figure alone does not
establish distinct market regimes or causal
relationships between trading pressure and
price movements.

\subsection{Calibration of the powers}

\paragraph{Calibration favours a larger SD power, while
the likelihood-power gain is small.}

\begin{figure}[H]
\centering
\includegraphics[width=\textwidth]{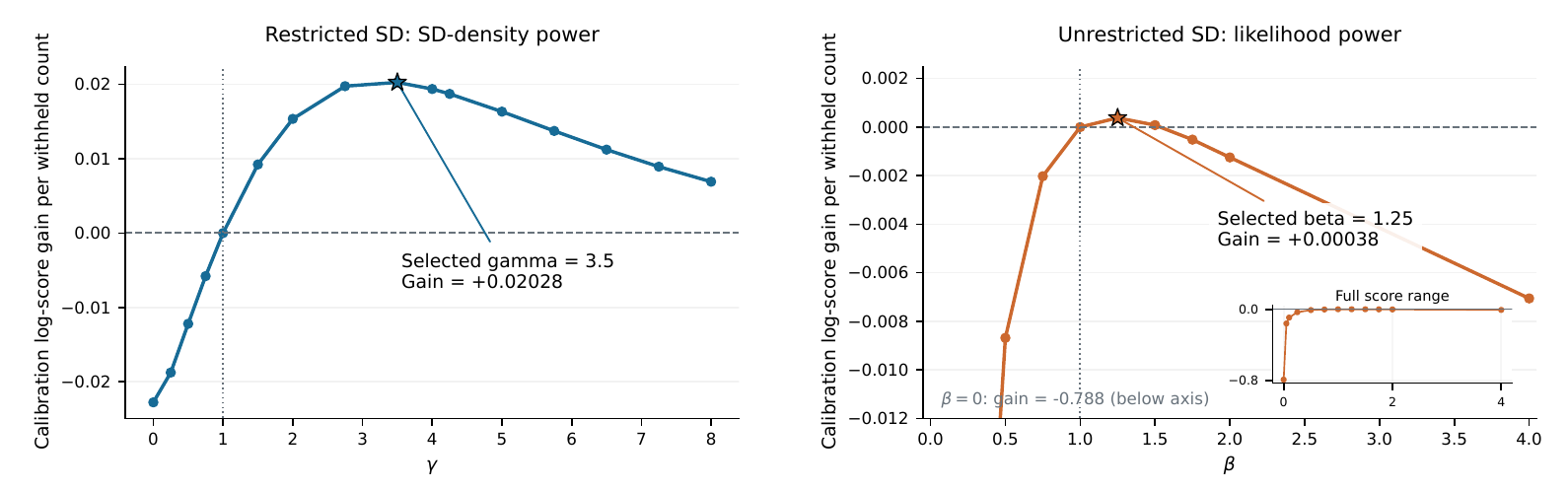}
\caption{Calibration log-score gains relative to each
fit's ordinary method. Stars identify the selected powers. The right-panel inset includes the full
score range, including $\beta=0$.}
\label{fig:btc16_calibration}
\end{figure}

Figure~\ref{fig:btc16_calibration} shows the calibration
curves. For each family, scores are expressed as gains
over its own ordinary method.
Table~\ref{tab:btc16_calibration} reports the corresponding
values.

\begin{table}[H]
\centering
\small
\setlength{\tabcolsep}{5pt}
\begin{tabular}{@{}llrrrr@{}}
\toprule
Fit & Power & Selected value
& Ordinary score & Selected score & Gain\\
\midrule
Restricted $K=3$ & $\gamma$ & 3.50
& -2.57009 & -2.54981 & +0.02028\\
Unrestricted $K=3$ & $\beta$ & 1.25
& -2.58826 & -2.58788 & +0.00038\\
\bottomrule
\end{tabular}
\caption{Calibration log scores per withheld count.
The ordinary score uses $\beta=\gamma=1$.
Each gain compares the selected power with its own
ordinary method.}
\label{tab:btc16_calibration}
\end{table}

For restricted SD, calibration selects
$\widehat\gamma=3.5$, giving greater weight to the
fitted SD distribution relative to the observed-count
likelihood. For unrestricted SD, $\widehat\beta=1.25$ slightly
upweights the observed-count likelihood relative
to the fitted SD distribution. However, the calibration
curve is nearly flat around $\beta=1$ to $1.5$,
and the gain over ordinary estimation is small.\\

Furthermore, choosing a power away from one does not
identify whether the membership distribution, the
conditional count distribution, or both are misspecified.

\subsection{Daily membership estimates}

\paragraph{Most estimated membership is assigned to
the first profile throughout the calibration year.}

\begin{figure}[H]
\centering
\includegraphics[width=\textwidth]{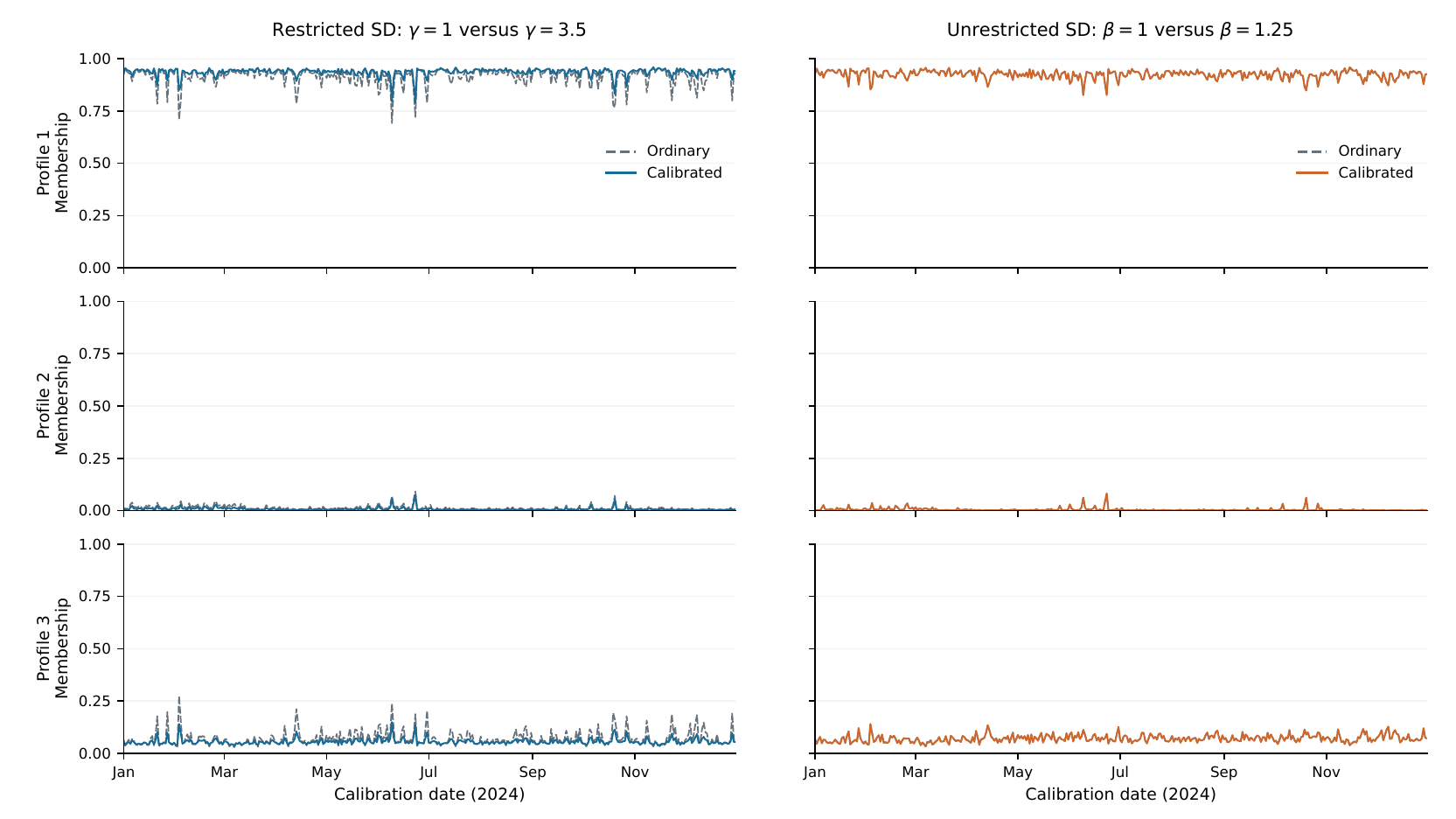}
\caption{Daily posterior-mean memberships during 2024.
The left column compares R with R+$\gamma$; the right
compares U with U+$\beta$.}
\label{fig:btc16_trajectories}
\end{figure}

Figure~\ref{fig:btc16_trajectories} plots the posterior-mean
memberships for the 366 calibration days (of 2024). Every estimate
uses only that day's first eighteen hours of counts.\\

All four methods place most membership on Profile 1.
Profiles 2 and 3 account for smaller contributions, with
occasional daily increases. These weights describe how the model combines the
three latent profiles to represent each day's expected
event counts. Specifically, each membership weights
the corresponding profile's log intensity: $\log\widehat\mu_{ij}
=
\sum_{k=1}^{3}
\widehat\tau_{ik}\log\widehat\lambda_{kj}$. For example, $\widehat\tau_{i1}=0.9$ means that
Profile 1 receives 90\% of the weight in this
combination of log intensities. It does not mean
that 90\% of the day's observed events belong to
Profile 1. A day can combine several profiles,
with the same membership vector used across
its features.\\

In the unrestricted comparison in Figure \ref{fig:btc16_trajectories}, the ordinary
and calibrated daily memberships are almost
identical. Consequently, the solid orange lines
largely cover the dashed grey lines, making the
ordinary estimates difficult to see. This overlap
indicates that the selected likelihood power,
$\widehat\beta=1.25$, changes the estimated
memberships very little.

\paragraph{The selected SD power changes memberships
more visibly than the selected likelihood power.}

\begin{figure}[H]
\centering
\includegraphics[width=\textwidth]{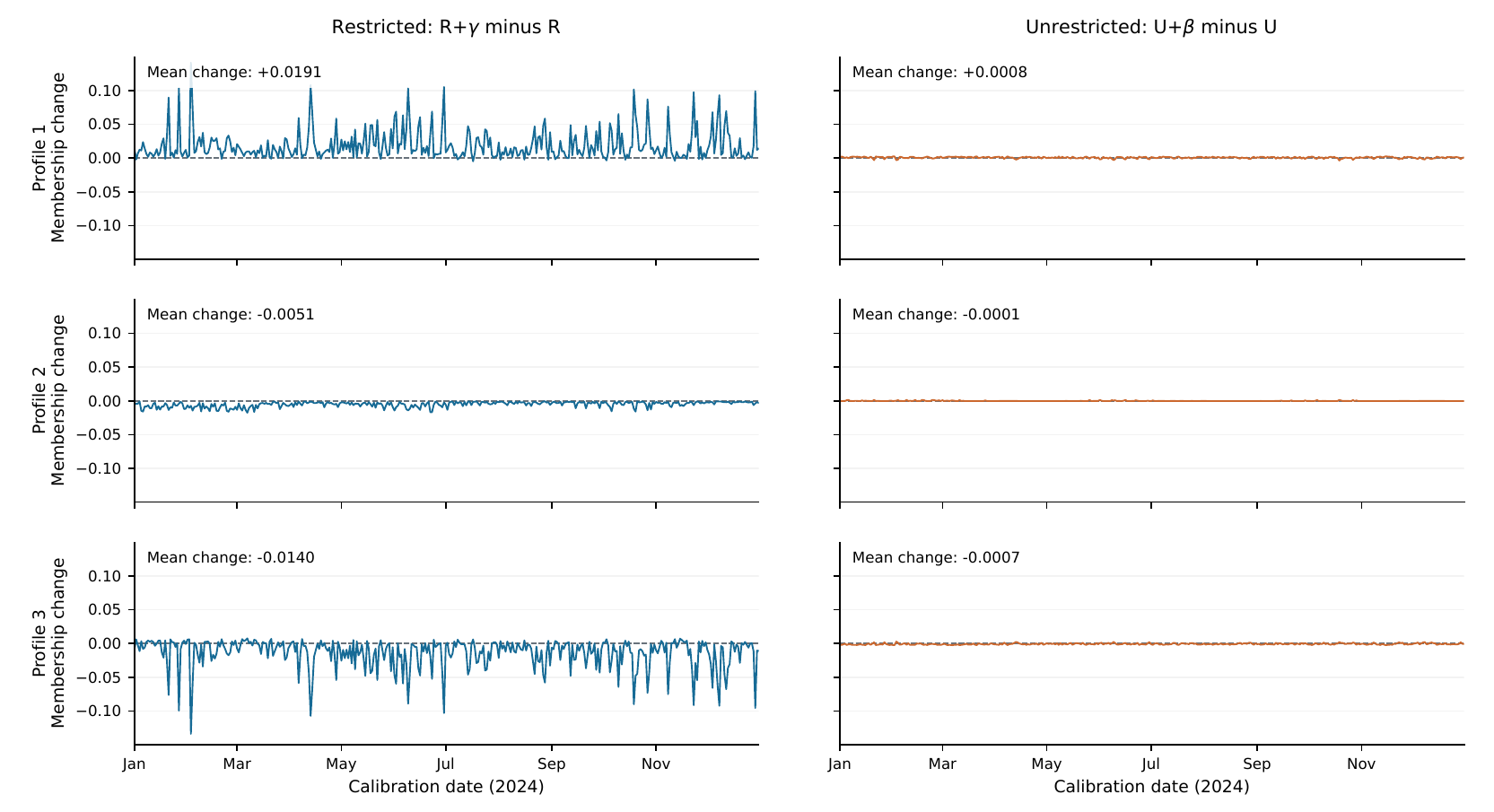}
\caption{Daily changes in posterior-mean memberships
after calibration. Positive values indicate greater
membership in that profile.}
\label{fig:btc16_changes}
\end{figure}

The ordinary and calibrated unrestricted trajectories
almost overlap. The restricted comparison shows more
visible changes. To display these differences directly,
Figure~\ref{fig:btc16_changes} plots
\[
\Delta\widehat\tau_{ik}^{(\gamma)}
=
\widehat\tau_{ik}^{\mathrm{R}+\gamma}
-
\widehat\tau_{ik}^{\mathrm R},
\qquad
\Delta\widehat\tau_{ik}^{(\beta)}
=
\widehat\tau_{ik}^{\mathrm{U}+\beta}
-
\widehat\tau_{ik}^{\mathrm U}.
\]
A positive value means that calibration assigns more
membership to that profile on the same day. Since
memberships sum to one, the three changes also satisfy $\sum_{k=1}^{3}\Delta\widehat\tau_{ik}^{(\gamma)}=0$ and $\sum_{k=1}^{3}\Delta\widehat\tau_{ik}^{(\beta)}=0$.\\

On average, the selected $\gamma$ increases membership
in Profile 1 and reduces membership in Profiles 2 and 3
(Table~\ref{tab:btc16_mean_memberships}). The changes
from the selected $\beta$ are much smaller. This agrees
with its small calibration-score gain in Table \ref{tab:btc16_calibration}. 

\begin{table}[H]
\centering
\small
\begin{tabular}{@{}lrrr@{}}
\toprule
Method & Profile 1 & Profile 2 & Profile 3\\
\midrule
R & 0.9179 & 0.0123 & 0.0698\\
R+$\gamma$ & 0.9370 & 0.0072 & 0.0558\\
U & 0.9238 & 0.0050 & 0.0711\\
U+$\beta$ & 0.9246 & 0.0049 & 0.0705\\
\bottomrule
\end{tabular}
\caption{Average posterior-mean memberships across the
366 calibration days, using the first eighteen hours
of each day.}
\label{tab:btc16_mean_memberships}
\end{table}

\subsection{Prediction on the 2025 test sample}
The global parameters estimated from 2023 and the
powers selected using 2024 are held fixed during
the 2025 evaluation. For each test day, we estimate
a new membership vector using only its first
eighteen hours of counts. We then use these
memberships and the fitted final-window intensities
to predict the four counts from 18:00 to midnight:
\[
\widehat\mu_{ij}
=
\exp\left\{
\sum_{k=1}^{K}
\widehat\tau_{ik}\log\widehat\lambda_{kj}
\right\},
\qquad j\in\mathcal H.
\]

The actual final-window counts are excluded from
membership estimation and revealed only to assess
the predictions. We do not refit the global
parameters or select the powers again using the 2025 test sample.\\

The main comparison uses four methods with $K=3$:
U, R, R+$\gamma$ and U+$\beta$.
The calibrated methods use
$\widehat\gamma=3.5$ and $\widehat\beta=1.25$,
respectively. We also retain ordinary unrestricted
SD with $K=4$ as a reference because it has the
lowest saved training BIC within the unrestricted
family.\\

There are 365 test days and four withheld counts
per day, giving 1,460 predictions per method.
We evaluate them using the average Poisson log
score and count RMSE:
\[
S_{\mathrm{test}}
=
\frac{1}{365\times4}
\sum_{i\in\mathcal T}\sum_{j\in\mathcal H}
\log\operatorname{Pois}
\left(x_{ij};\widehat\mu_{ij}\right),
\]
\[
\mathrm{RMSE}_{X}
=
\left[
\frac{1}{365\times4}
\sum_{i\in\mathcal T}\sum_{j\in\mathcal H}
\left(x_{ij}-\widehat\mu_{ij}\right)^2
\right]^{1/2}.
\]
Higher log scores and lower RMSE values indicate
better prediction. Unlike the simulations, the
true memberships and expected counts are unknown,
so their recovery errors cannot be calculated.

\paragraph{The calibrated restricted model has
the highest average test log score.}

Table~\ref{tab:btc16_test} reports the prediction
results. At $K=3$, ordinary restricted SD performs
better on both measures than ordinary unrestricted
SD. Calibrating $\gamma$ further improves the
restricted model's average log score, although
the reduction in count RMSE is small.\\

Calibrating $\beta$ produces a small deterioration
in both averages relative to ordinary unrestricted
SD. Its small 2024 calibration-year advantage therefore
does not carry over to the test year.

\begin{table}[H]
\centering
\small
\setlength{\tabcolsep}{6pt}
\begin{tabular}{@{}lrrrrr@{}}
\toprule
Method & $K$ & $\beta$ & $\gamma$
& Log score & Count RMSE\\
\midrule
U & 3 & 1.00 & 1.00
& -2.85961 & 3.9291\\
R & 3 & 1.00 & 1.00
& -2.81926 & 3.8704\\
R+$\gamma$ & 3 & 1.00 & 3.50
& \textbf{-2.76706} & \textbf{3.8656}\\
U+$\beta$ & 3 & 1.25 & 1.00
& -2.86091 & 3.9334\\
\midrule
U: additional reference & 4 & 1.00 & 1.00
& -2.89934 & 3.9498\\
\bottomrule
\end{tabular}
\caption{Prediction of the final six-hour counts
during 2025, using memberships estimated from the
first eighteen hours. Higher log scores and lower
count RMSE values are better.}
\label{tab:btc16_test}
\end{table}

\paragraph{The paired intervals support a log-score
gain from $\gamma$, but not a clear RMSE reduction.}

To isolate the effect of each power, we compare
R+$\gamma$ with R and U+$\beta$ with U.
Each comparison uses the same fitted global
parameters and the same test days.\\

Table~\ref{tab:btc16_test_paired} reports paired
95\% percentile intervals from 1,000 circular
block-bootstrap samples with seven-day blocks.
The four withheld features are kept together
when resampling a day. This retains dependence
within each day's predictions and allows for
dependence between nearby days.

\begin{table}[H]
\centering
\small
\setlength{\tabcolsep}{4pt}
\begin{tabular}{@{}llrl@{}}
\toprule
Comparison & Measure
& Mean difference & Paired 95\% interval\\
\midrule
R+$\gamma$ minus R
& Log score
& \textbf{+0.05220}
& $\boldsymbol{[0.01928,\,0.09162]}$\\
& Count RMSE
& -0.00472
& $[-0.05488,\,0.04392]$\\
\addlinespace
U+$\beta$ minus U
& Log score
& -0.00129
& $[-0.00490,\,0.00198]$\\
& Count RMSE
& +0.00430
& $[-0.00089,\,0.00939]$\\
\bottomrule
\end{tabular}
\caption{Paired test-performance differences.
Positive log-score differences and negative RMSE
differences favour calibration. Bold entries
identify an interval entirely in the favourable
direction. The bootstrap holds the fitted global
parameters and selected powers fixed.}
\label{tab:btc16_test_paired}
\end{table}

For R+$\gamma$, the log-score interval is entirely
above zero, while the count-RMSE interval includes
zero. Thus, the clearest predictive benefit is
an improvement in the Poisson log score, rather
than a consistent reduction in squared count error. For U+$\beta$, both intervals include zero.
The results therefore provide no clear evidence
that likelihood-power calibration improves
prediction in this application.

\subsubsection{Memberships during 2025}

\paragraph{Profile 1 remains the main component of
the estimated test-day memberships.}

\begin{figure}[H]
\centering
\includegraphics[width=\textwidth]{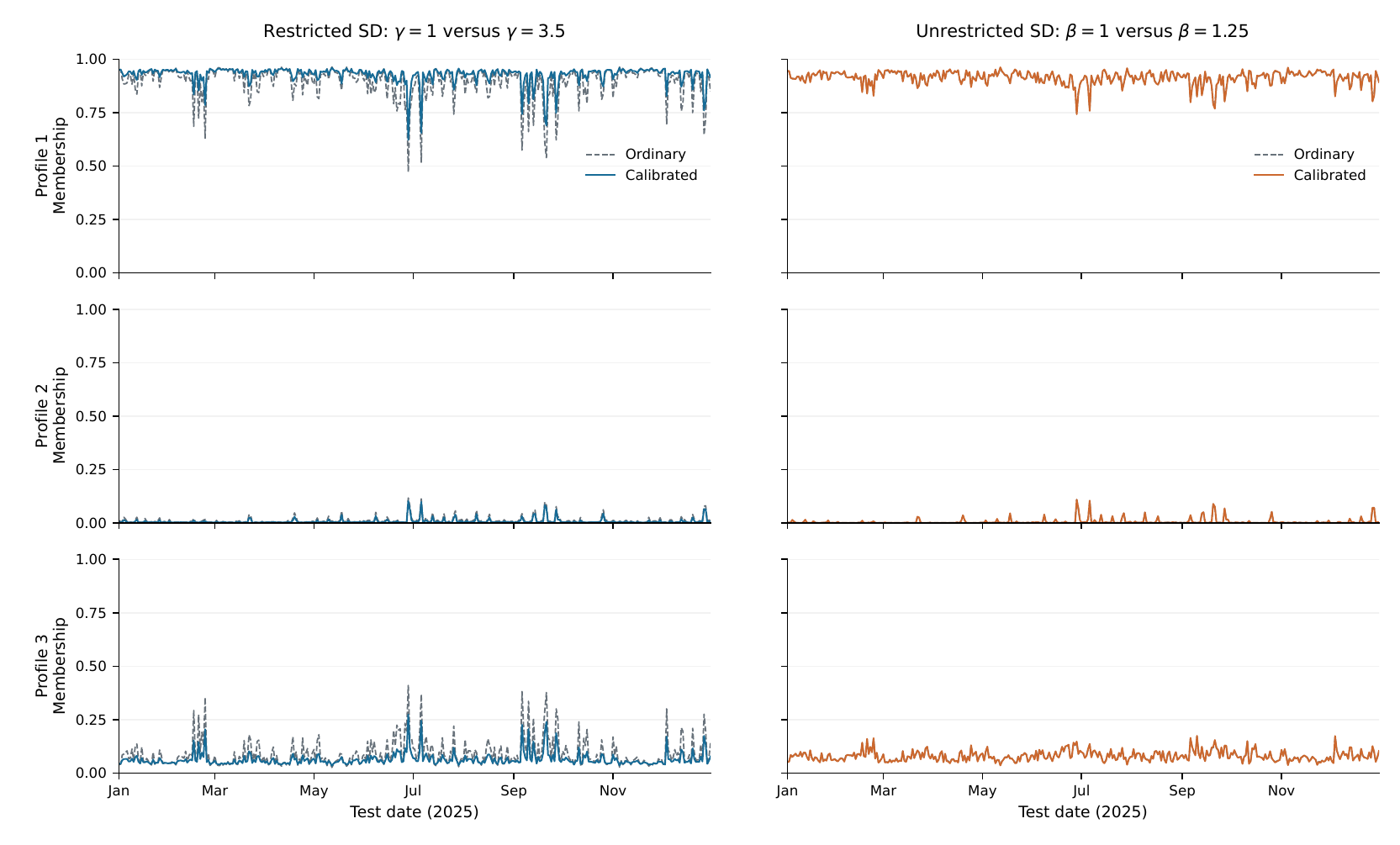}
\caption{Daily posterior-mean memberships for the 365
test days in 2025. The left column compares R with
R+$\gamma$ using $\widehat\gamma=3.5$; the right
compares U with U+$\beta$ using $\widehat\beta=1.25$. All models
have $K=3$ and use the first eighteen hours of counts.}
\label{fig:btc16_test_memberships}
\end{figure}

Figure~\ref{fig:btc16_test_memberships} shows the daily
posterior-mean memberships during 2025. Each estimate
uses only the first eighteen hours of that day, with
the global parameters and selected powers held fixed.\\

All four methods assign most membership to Profile 1.
Profiles 2 and 3 receive smaller weights, although some
days show larger contributions from these profiles.

\paragraph{The SD power changes the memberships
more visibly than the likelihood power.}

In the restricted comparison, ordinary estimation
sometimes produces sharp falls in Profile 1 membership
and corresponding increases in Profile 3. Many of these
changes are smaller after calibrating $\gamma$.
On average, R+$\gamma$ assigns more membership to
Profile 1 and less to Profiles 2 and 3 than ordinary R
(Table~\ref{tab:btc16_test_memberships}). This is
consistent with the greater influence given to the
fitted SD distribution: with $\widehat\gamma=3.5$, membership estimation
places greater weight on membership vectors favoured
by the fitted SD distribution. This can limit large
departures driven by an individual day's observed
counts.\\

In the unrestricted comparison, the ordinary and
calibrated trajectories almost overlap: the solid
orange lines therefore largely cover the dashed grey
lines (in Figure \ref{fig:btc16_test_memberships}). The selected likelihood power changes the daily
memberships very little.

\begin{table}[H]
\centering
\small
\begin{tabular}{@{}lrrr@{}}
\toprule
Method & Profile 1 & Profile 2 & Profile 3\\
\midrule
R & 0.8971 & 0.0118 & 0.0911\\
R+$\gamma$ & 0.9273 & 0.0077 & 0.0649\\
U & 0.9132 & 0.0061 & 0.0807\\
U+$\beta$ & 0.9133 & 0.0060 & 0.0807\\
\bottomrule
\end{tabular}
\caption{Average posterior-mean memberships across
the 365 test days. All estimates use the first eighteen
hours of each day.}
\label{tab:btc16_test_memberships}
\end{table}

\subsubsection{Count predictions for 2025}
\begin{figure}[H]
\centering
\includegraphics[width=\textwidth]{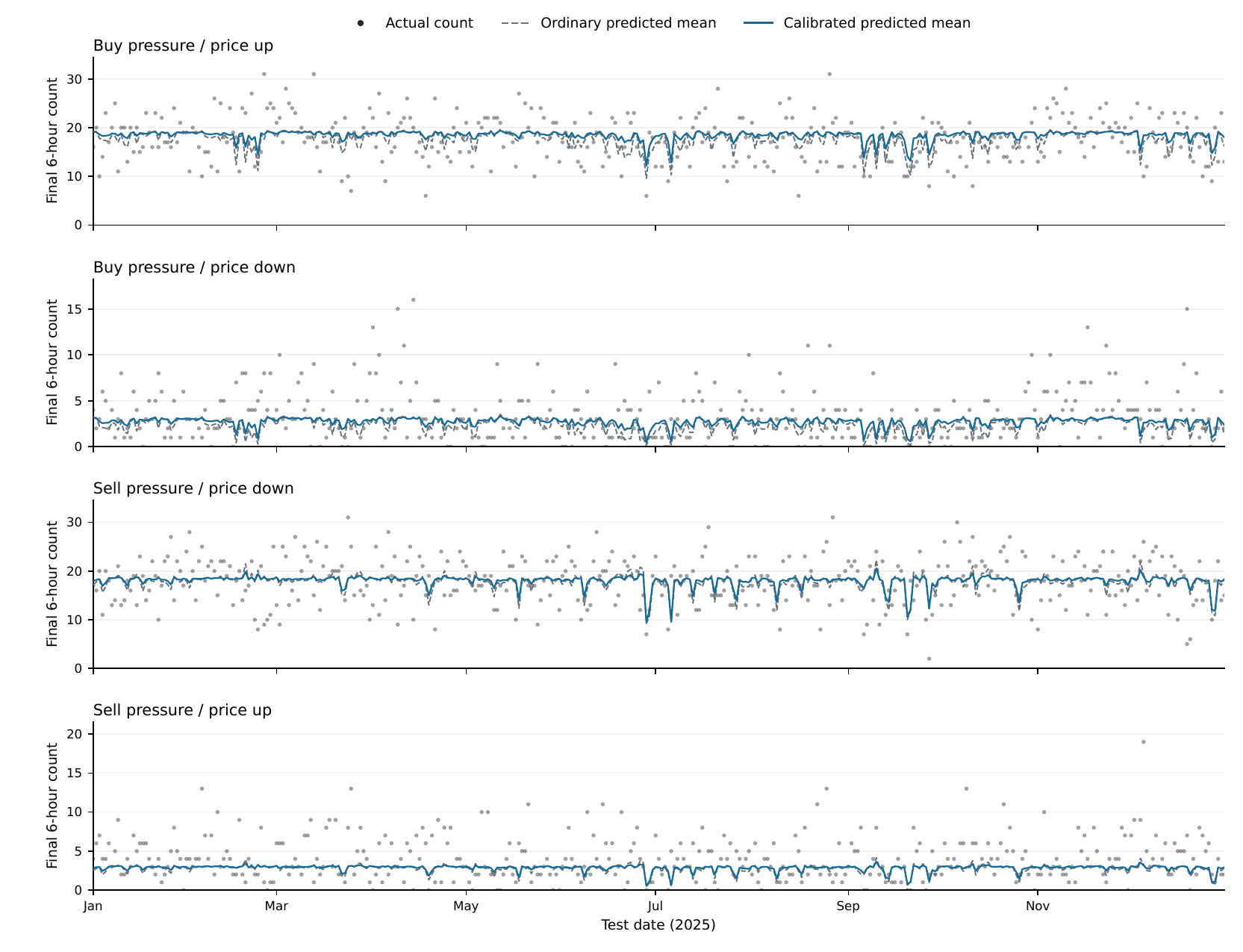}
\caption{Actual final six-hour counts and predicted
means for restricted SD with $K=3$ during 2025.
Dots show actual counts, dashed grey lines show
ordinary R predictions and solid blue lines show
R+$\gamma$ predictions with $\widehat\gamma=3.5$.
All predictions use memberships estimated from the
first eighteen hours.}
\label{fig:btc16_test_counts_restricted}
\end{figure}

\begin{figure}[H]
\centering
\includegraphics[width=\textwidth]{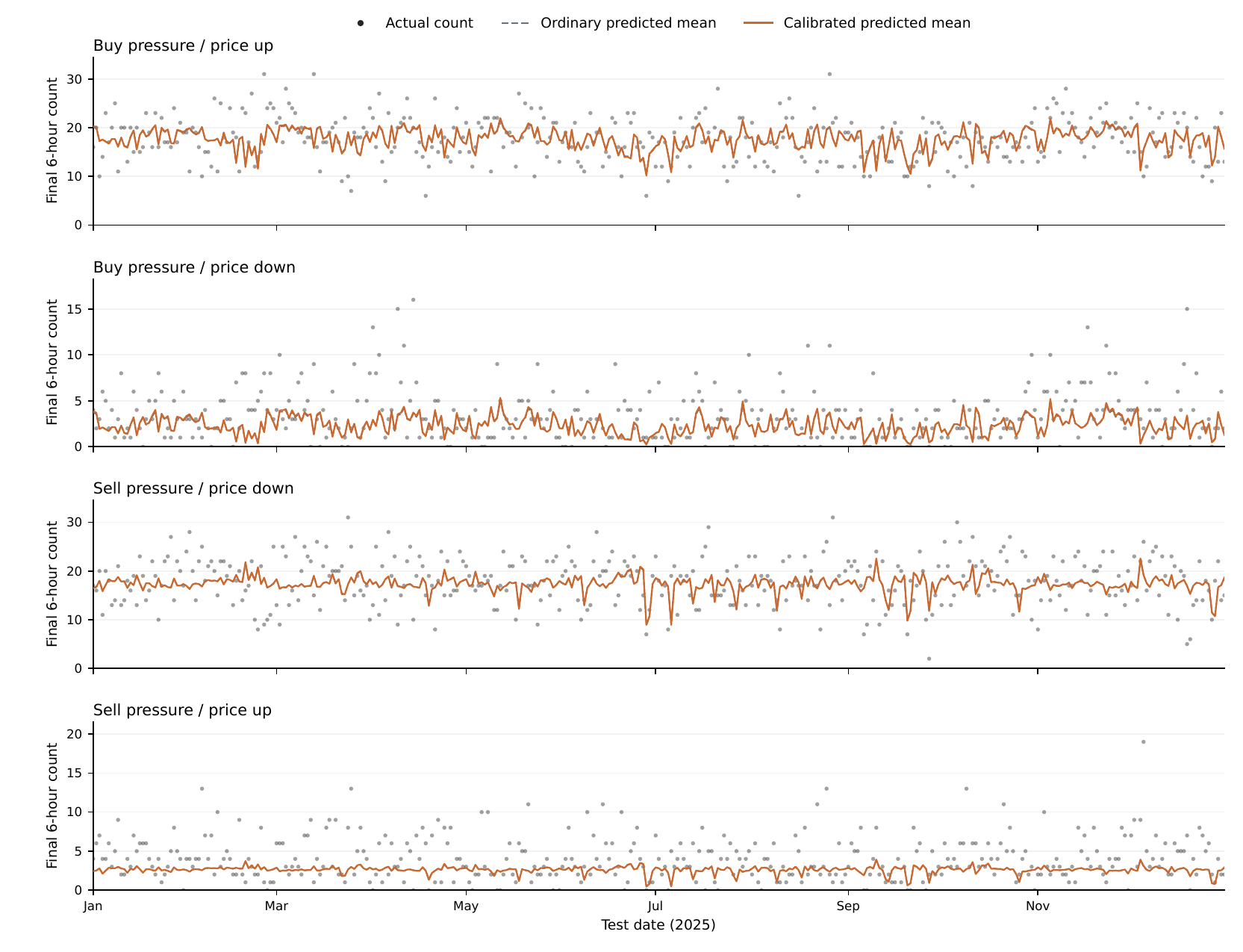}
\caption{Actual final six-hour counts and predicted
means for unrestricted SD with $K=3$ during 2025.
Dots show actual counts, dashed grey lines show
ordinary U predictions and solid orange lines show
U+$\beta$ predictions with $\widehat\beta=1.25$.
All predictions use memberships estimated from the
first eighteen hours.}
\label{fig:btc16_test_counts_unrestricted}
\end{figure}

Figures~\ref{fig:btc16_test_counts_restricted}
and~\ref{fig:btc16_test_counts_unrestricted} compare
the predicted final-window means with the actual
counts. Each dot is an observed count between 18:00
and midnight. The lines are predicted means obtained
from the same day's first eighteen hours.\\

The predicted means vary less than the observed counts,
and many large daily spikes are not tracked. A predicted
mean is not expected to reproduce every random change
in the realised count. Nevertheless, the plots show
where the model's predictions remain limited, including
large buy pressure/price down and sell pressure/price up counts that lie well above
the predicted means. For restricted SD, calibrating $\gamma$ changes the
predictions more visibly on days when ordinary and
calibrated memberships differ (see Figure \ref{fig:btc16_test_memberships}). \\

Table~\ref{tab:btc16_test_score_by_event} shows that
the overall log-score gain is mainly driven by
buy pressure/price down counts. Calibration improves the average
score for three event types, but worsens it for
buy pressure/price up counts.

\begin{table}[H]
\centering
\small
\begin{tabular}{@{}lrrr@{}}
\toprule
Event type & R & R+$\gamma$ & Gain\\
\midrule
Buy pressure/price up
& \textbf{-2.89792} & -2.92796 & -0.03004\\
Buy pressure/price down
& -2.67123 & \textbf{-2.49680} & +0.17442\\
Sell pressure/price down
& -3.03618 & \textbf{-3.01892} & +0.01726\\
Sell pressure/price up
& -2.67172 & \textbf{-2.62458} & +0.04715\\
\midrule
Overall
& -2.81926 & \textbf{-2.76706} & +0.05220\\
\bottomrule
\end{tabular}
\caption{Average test log scores by event type
for the final six-hour window during 2025.
Both methods use the same restricted $K=3$ fit,
with $\gamma=1$ for R and $\widehat\gamma=3.5$
for R+$\gamma$. Gains are R+$\gamma$ minus R.}
\label{tab:btc16_test_score_by_event}
\end{table}
For unrestricted SD, the ordinary and calibrated
predicted means also almost overlap (Figure \ref{fig:btc16_test_counts_unrestricted}). This agrees
with the small membership changes and the absence
of a clear overall predictive benefit from calibrating
$\beta$ in this application.

\section{Conclusion}
This paper investigates whether prediction in partial
membership models can be improved when the assumed
count or membership distribution is misspecified.
We develop two approaches that adjust the relative
influence of individual observations and population
membership patterns. Both approaches retain the
original fitted model and use predictive calibration
to determine how strongly each source of information
should influence membership estimation.\\

The principal finding is that power calibration
can substantially improve prediction when the
Poisson model understates count variation. Under
Gamma-Poisson overdispersion, both likelihood and
membership-density tempering improve count prediction
and recovery of expected counts at higher noise
levels. Benefits also arise under excess zeros,
although the evidence for log-score improvements
is less consistent.\\

An important finding is that improvements can be
obtained by adjusting either component of the
membership estimation procedure. Even when the
membership distribution is correctly specified,
giving it greater influence can improve prediction
when the count distribution is misspecified.
Consequently, useful adjustments can be made without
first identifying which model assumption is
responsible for the predictive difficulties.\\

The simulation results also provide insight into
why tempering helps. When the true global parameters
are supplied, likelihood tempering still improves
recovery of expected counts under substantial
overdispersion. This demonstrates that some benefits
remain even in the absence of global estimation
errors. Tempering can also improve prediction when
global parameters are estimated from noisy training
counts. The largest average prediction gains occur
when overdispersion affects both the training counts
and the observations used to estimate individual
memberships.\\

The benefits of calibration depend on the nature
of the misspecification. Under correctly specified
SD memberships and Poisson counts, ordinary estimation
already performs well and calibration offers little
consistent improvement. Similarly, introducing
near-pure memberships while retaining Poisson counts
produces little additional benefit from either power.
The strongest evidence for regularisation therefore
concerns the misspecified count distributions
considered in this study.\\

The Bitcoin application demonstrates the practical
value of the proposed framework. Using the first
eighteen hours of trading activity to predict event
counts in the final six hours, increasing the
influence of the fitted membership distribution
improves the restricted model's out-of-sample log
score. These improvements are obtained using global
parameters and a calibration power determined
entirely from earlier years.\\

Overall, power calibration provides a practical
way to improve prediction while retaining the
original partial membership model. Its flexibility
allows the data to determine how strongly individual
estimates should respond to observed counts and
population membership patterns. Since calibration
targets prediction, improvements need not imply
more accurate latent memberships or identify the
source of model misspecification.

\newpage
\appendix
\section{Algorithm for Numerical Evaluation of the Marginal Likelihood} \label{app:num_eval}

\begin{tcolorbox}[
  breakable,
  colback=white,
  colframe=black,
  boxrule=0.5pt,
  sharp corners,
  left=8pt,
  right=8pt,
  top=6pt,
  bottom=6pt
]

\begin{enumerate}
\item \textbf{Construct a Gaussian quadrature rule for each Beta variable.}

For each \(k=1,\ldots,K-1\), define $V_k
\sim
\operatorname{Beta}
\left(
a_k,
\sum_{h=k+1}^{K}a_h
\right)$. An \(n_q\)-point Gaussian quadrature rule is obtained for each Beta distribution, producing nodes \(v_{kr}\) and weights \(q_{kr}\), \(r=1,\ldots,n_q\): $\left\{(v_{kr},q_{kr})\right\}_{r=1}^{n_q}$.

\textit{R implementation:}
\begin{verbatim}
statmod::gauss.quad.prob(
  n = n_quad,
  dist = "beta",
  alpha = a[k],
  beta = sum(a[(k + 1L):K])
)
\end{verbatim}

\item \textbf{Form all combinations of the Beta quadrature nodes.}

One quadrature node is selected from each of the \(K-1\) Beta dimensions, and all possible combinations are formed. For example, when \(K=3\), two independent Beta variables are required. If \(n_q=3\) nodes are used for each Beta variable, let the nodes for \(V_1\) be: $v_{11},\;v_{12},\;v_{13}$
and those for \(V_2\) be: $v_{21},\;v_{22},\;v_{23}$. All possible pairs are then formed: $
(v_{11},v_{21}),\;
(v_{11},v_{22}),\;
(v_{11},v_{23})$ and $
(v_{12},v_{21}),\;
(v_{12},v_{22}),\;
(v_{12},v_{23})$ and $
(v_{13},v_{21}),\;
(v_{13},v_{22}),\;
(v_{13},v_{23})$. Each pair is one joint quadrature point, $
\mathbf V_g=(V_{g1},V_{g2})$ for $g=1,\ldots,9$. Thus, when \(K=3\) and \(n_q=3\), $
G=3^2=9$.

More generally, with \(K-1\) Beta dimensions and \(n_q\) nodes in each dimension, the total number of joint quadrature points is $G=n_q^{K-1}$, with joint quadrature points,
\[
\mathbf{V}_g
=
(V_{g1},\ldots,V_{g,K-1})^{\top},
\qquad
g=1,\ldots,G.
\]

Here, \(V_{gk}=v_{k,r_k(g)}\), where \(r_k(g)\) identifies the node selected in dimension \(k\) for joint point \(g\).

\textit{R implementation:}
\begin{verbatim}
expand.grid(...)
\end{verbatim}

The function \texttt{expand.grid()} constructs the Cartesian product of the separate one-dimensional Beta quadrature nodes, producing the full set of joint points required.

\item \textbf{Calculate the weight of each joint quadrature point.}

Because the \(K-1\) Beta variables are independent, the weight attached to a joint quadrature point is the product of the corresponding one-dimensional weights:
\[
w_g
=
\prod_{k=1}^{K-1}q_{k,r_k(g)}.
\]

The implementation performs this multiplication on the logarithmic scale:
\[
\log w_g
=
\sum_{k=1}^{K-1}\log q_{k,r_k(g)}.
\]

\textit{R implementation:}
\begin{verbatim}
log_w <- log_w + log(quad_list[[k]]$weights[ii])
\end{verbatim}

These are numerical integration weights; they are not model parameters.

\item \textbf{Transform each joint Beta node into a Dirichlet node.}

For each \(\mathbf{V}_g\), construct
\[
\mathbf{U}_g
=
(U_{g1},\ldots,U_{gK})^{\top}
\]
using the Beta representation:
\begin{align*}
U_{g1}
&=
V_{g1},\\
U_{gk}
&=
V_{gk}\prod_{h=1}^{k-1}(1-V_{gh}),
\qquad k=2,\ldots,K-1,\\
U_{gK}
&=
\prod_{h=1}^{K-1}(1-V_{gh}).
\end{align*}

\textit{R implementation:}
\begin{verbatim}
remaining <- rep(1, nrow(V))

for (k in seq_len(K - 1L)) {
  U[, k] <- remaining * V[, k]
  remaining <- remaining * (1 - V[, k])
}

U[, K] <- remaining
\end{verbatim}

\item \textbf{Transform each Dirichlet node into a scaled Dirichlet membership node.}

Each \(\mathbf{U}_g\) is transformed according to
\[
\tau_{gk}
=
\frac{\rho_k U_{gk}}
{\sum_{h=1}^{K}\rho_h U_{gh}},
\qquad k=1,\ldots,K.
\]

Thus, $\boldsymbol{\tau}_g
=
T_{\boldsymbol{\rho}}(\mathbf{U}_g).$

\textit{R implementation:}
\begin{verbatim}
tau_grid <- scaled_dirichlet_transform(U, rho)
\end{verbatim}

The transformation is implemented as
\begin{verbatim}
Y <- sweep(U, 2L, rho, FUN = "*")
Y / rowSums(Y)
\end{verbatim}

\item \textbf{Calculate the log Poisson means at every quadrature membership vector.}

For individual \(i\), quadrature point \(g\) and feature \(j\),
\[
\log\mu_{igj}
=\log e_i+\sum_{k=1}^{K}\tau_{gk}\log\lambda_{kj}.
\]
The following code calculates the baseline log means. The conditional
likelihood must include the known exposure. For the simulation scenarios
with a common multiplier $e$, this is implemented by using effective
profiles $\lambda_{kj}^{*}=e\lambda_{kj}$ in the same calculation.

\textit{R implementation:}
\begin{verbatim}
log_mu <- tau_grid %*% log(lambda)
\end{verbatim}

\item \textbf{Evaluate the conditional likelihood of each observation at every quadrature point.}

For each observation \(i\) and each quadrature point \(g\), calculate
\[
\ell_{ig}
=
\log f\left(
\mathbf{x}_i
\mid
\boldsymbol{\tau}_g,
\boldsymbol{\lambda},e_i
\right).
\]

This produces an \(N\times G\) matrix of conditional log-likelihood values. 

% Conceptually, each entry asks: ``How likely is \(\mathbf{x}_i\) if its membership vector were \(\boldsymbol{\tau}_g\)?''

\item \textbf{Combine each conditional likelihood with its quadrature weight.}

For each observation \(i\) and quadrature point \(g\), calculate
\[
\log w_g+\ell_{ig}.
\]

\textit{R implementation:}
\begin{verbatim}
log_terms <- sweep(
  ll_grid,
  2L,
  quad$log_weights,
  FUN = "+"
)
\end{verbatim}

Define the quadrature approximation to the marginal likelihood contribution of observation \(i\) as
\[
\widetilde{m}_i(\boldsymbol{\theta})
=
\sum_{g=1}^{G}
w_g
f\left(
\mathbf{x}_i
\mid
\boldsymbol{\tau}_g,
\boldsymbol{\lambda},e_i
\right)
\approx
m_i(\boldsymbol{\theta}).
\]

In the implementation, this weighted sum is evaluated on the logarithmic scale:
\begin{verbatim}
log_m_i <- row_log_sum_exp(log_terms)
\end{verbatim}

Thus, $\log\widetilde{m}_i(\boldsymbol{\theta})
=
\log
\left[
\sum_{g=1}^{G}
w_g
f\left(
\mathbf{x}_i
\mid
\boldsymbol{\tau}_g,
\boldsymbol{\lambda},e_i
\right)
\right]$.

\item \textbf{Sum the marginal log-likelihood contributions across observations.}

Finally, the approximate marginal log-likelihood is
\[
\widetilde{\ell}(\boldsymbol{\theta})
=
\sum_{i=1}^{N}
\log\widetilde{m}_i(\boldsymbol{\theta}).
\]

\textit{R implementation:}
\begin{verbatim}
sum(log_m_i)
\end{verbatim}

This quantity is returned to the optimisation routine and used to estimate the global model parameters.

\end{enumerate}
\end{tcolorbox}
\noindent\begin{minipage}{\linewidth}
\captionsetup{type=algorithm}
\caption{Gaussian Quadrature for the Scaled Dirichlet Partial Membership Model}
\label{alg:gauss_quad}
\end{minipage}

\section{Numerical Evaluation of Tempered Posterior Means}
\label{app:regularised_mean_computation}

For fixed global estimates, the tempered posterior mean from Equation \eqref{eq:reg_mean} is
\[
\widehat{\boldsymbol\tau}_i(\beta,\gamma)
=
\frac{
\displaystyle
\int_{\Delta_{K-1}}
\boldsymbol\tau\,
L_{i,O}(\boldsymbol\tau)^\beta
f_{\mathrm{SD}}(\boldsymbol\tau)^\gamma
\,d\boldsymbol\tau
}{
\displaystyle
\int_{\Delta_{K-1}}
L_{i,O}(\boldsymbol\tau)^\beta
f_{\mathrm{SD}}(\boldsymbol\tau)^\gamma
\,d\boldsymbol\tau
}.
\]
These integrals generally cannot be evaluated in closed form.
We therefore rewrite them as expectations under a distribution
from which numerical integration nodes can be constructed.

\subsection{Choosing the Integration Distribution}
To simplify the notation, define $D(\boldsymbol\tau)
=
\sum_{k=1}^{K}\frac{\tau_k}{\widehat\rho_k}$ and $
\widehat a_+
=
\sum_{k=1}^{K}\widehat a_k$. The fitted SD density can then be written as $f_{\mathrm{SD}}(\boldsymbol\tau)
=
C_{\mathrm{SD}}
\left(
\prod_{k=1}^{K}\tau_k^{\widehat a_k-1}
\right)
D(\boldsymbol\tau)^{-\widehat a_+}$, 
where $C_{\mathrm{SD}}$ collects the factors that do not depend
on $\boldsymbol\tau$. Raising this density to $\gamma$ gives 
\[
f_{\mathrm{SD}}(\boldsymbol\tau)^\gamma
=
C_{\mathrm{SD}}^\gamma
\left(
\prod_{k=1}^{K}
\tau_k^{\gamma(\widehat a_k-1)}
\right)
D(\boldsymbol\tau)^{-\gamma\widehat a_+}.
\]
The membership powers determine how this expression behaves
when a membership approaches zero. We choose an integration
distribution that contains exactly the same powers, so that
they cancel when we divide the powered density by the
integration density.

\paragraph{Choosing matching shapes.}

An SD density with shapes $\mathbf b$ contains the factors
$\tau_k^{b_k-1}$. To match the powers above, we require
\[
b_k-1=\gamma(\widehat a_k-1).
\]
Solving for $b_k$ gives
\[
b_k(\gamma)
=
1+\gamma(\widehat a_k-1),
\qquad k=1,\ldots,K.
\]

We therefore choose
\[
g_\gamma(\boldsymbol\tau)
=
f_{\mathrm{SD}}
\left(
\boldsymbol\tau;
\mathbf b(\gamma),
\widehat{\boldsymbol\rho}
\right).
\]
This is an SD distribution with the modified shapes
$\mathbf b(\gamma)$ and the original fitted scales
$\widehat{\boldsymbol\rho}$. Every $b_k(\gamma)$ must be positive for this to be a valid
SD distribution. This is the same condition required for
the powered membership density to be integrable. It holds
for every finite $\gamma\geq0$ when all fitted shapes satisfy
$\widehat a_k\geq1$.

\paragraph{Dividing the two densities.}

Let $b_+=\sum_{k=1}^{K}b_k(\gamma)$. The integration density has the form
\[
g_\gamma(\boldsymbol\tau)
=
C_g
\left(
\prod_{k=1}^{K}\tau_k^{b_k-1}
\right)
D(\boldsymbol\tau)^{-b_+},
\]
where $C_g$ does not depend on $\boldsymbol\tau$. Dividing the powered SD density by this density gives
\[
\frac{
f_{\mathrm{SD}}(\boldsymbol\tau)^\gamma
}{
g_\gamma(\boldsymbol\tau)
}
=
\frac{C_{\mathrm{SD}}^\gamma}{C_g}
\left(
\prod_{k=1}^{K}
\tau_k^{\gamma(\widehat a_k-1)-(b_k-1)}
\right)
D(\boldsymbol\tau)^{b_+-\gamma\widehat a_+}.
\]

By construction,
$b_k-1=\gamma(\widehat a_k-1)$.
Each exponent in the product is therefore zero, and the
product equals one.

For the remaining exponent, we have
\[
\begin{aligned}
b_+-\gamma\widehat a_+
&=
\sum_{k=1}^{K}
\left[1+\gamma(\widehat a_k-1)\right]
-\gamma\widehat a_+\\
&=
K+\gamma\widehat a_+-\gamma K
-\gamma\widehat a_+\\
&=
K(1-\gamma).
\end{aligned}
\]
Consequently,
\[
\frac{
f_{\mathrm{SD}}(\boldsymbol\tau)^\gamma
}{
g_\gamma(\boldsymbol\tau)
}
=
C_\gamma D(\boldsymbol\tau)^{K(1-\gamma)},
\]
where $C_\gamma=\frac{C_{\mathrm{SD}}^\gamma}{C_g}$
is constant with respect to $\boldsymbol\tau$. Equivalently,
\[
f_{\mathrm{SD}}(\boldsymbol\tau)^\gamma
=
C_\gamma
D(\boldsymbol\tau)^{K(1-\gamma)}
g_\gamma(\boldsymbol\tau).
\]
This identity is the reason for choosing $g_\gamma$:
the membership powers have been absorbed into a known
integration distribution, leaving a correction involving
only $D(\boldsymbol\tau)$.

\paragraph{Substituting into the posterior mean.}

Replacing $f_{\mathrm{SD}}(\boldsymbol\tau)^\gamma$
in both integrals gives
\[
\widehat{\boldsymbol\tau}_i(\beta,\gamma)
=
\frac{
\displaystyle
C_\gamma
\int_{\Delta_{K-1}}
\boldsymbol\tau
L_{i,O}(\boldsymbol\tau)^\beta
D(\boldsymbol\tau)^{K(1-\gamma)}
g_\gamma(\boldsymbol\tau)
\,d\boldsymbol\tau
}{
\displaystyle
C_\gamma
\int_{\Delta_{K-1}}
L_{i,O}(\boldsymbol\tau)^\beta
D(\boldsymbol\tau)^{K(1-\gamma)}
g_\gamma(\boldsymbol\tau)
\,d\boldsymbol\tau
}.
\]
The same constant $C_\gamma$ appears in the numerator and
denominator, so it cancels. We therefore do not need to
calculate it. An expectation under a density $g_\gamma$ is defined by $\mathbb E_{g_\gamma}[h(\boldsymbol\tau)]
=
\int_{\Delta_{K-1}}
h(\boldsymbol\tau)
g_\gamma(\boldsymbol\tau)
\,d\boldsymbol\tau$. Both integrals above now have this form. Thus,
\begin{align}
    \widehat{\boldsymbol\tau}_i(\beta,\gamma)
=
\frac{
\mathbb E_{g_\gamma}
\left[
\boldsymbol\tau
L_{i,O}(\boldsymbol\tau)^\beta
D(\boldsymbol\tau)^{K(1-\gamma)}
\right]
}{
\mathbb E_{g_\gamma}
\left[
L_{i,O}(\boldsymbol\tau)^\beta
D(\boldsymbol\tau)^{K(1-\gamma)}
\right]
}.
\label{eq:exp_rep}
\end{align}
This is a ratio of two expectations and is an exact rewriting
of the original posterior mean. The benefit is computational: we can construct membership
nodes representing $g_\gamma$ and approximate each expectation
by taking a weighted sum of its integrand over those nodes. The following
subsections explain how the nodes and their final weights
are calculated.

\paragraph{The simplification for likelihood tempering.}

For the $\beta$ approach, $\gamma=1$. In this case,
\[
b_k(1)=\widehat a_k,
\qquad
g_1(\boldsymbol\tau)=f_{\mathrm{SD}}(\boldsymbol\tau),
\qquad
D(\boldsymbol\tau)^{K(1-1)}=1.
\]
The expression therefore simplifies to
\[
\widehat{\boldsymbol\tau}_i(\beta,1)
=
\frac{
\mathbb E_{\widehat{\mathrm{SD}}}
\left[
\boldsymbol\tau L_{i,O}(\boldsymbol\tau)^\beta
\right]
}{
\mathbb E_{\widehat{\mathrm{SD}}}
\left[
L_{i,O}(\boldsymbol\tau)^\beta
\right]
},
\]
where the expectations are taken under the fitted SD
distribution. Thus, for likelihood tempering, the integration
distribution stays fixed as $\beta$ changes. 

\subsection{Constructing Gaussian Quadrature Nodes}

We approximate the expectations under $g_\gamma$ using the
Gaussian quadrature construction described in Appendix~A.
The same steps apply, except that the fitted shapes
$\widehat{\mathbf a}$ are replaced by
\[
b_k(\gamma)=1+\gamma(\widehat a_k-1),
\qquad k=1,\ldots,K.
\]
The scales remain $\widehat{\boldsymbol\rho}$.\\

For each $k=1,\ldots,K-1$, construct an $n_q$-point Gaussian
quadrature rule for
\[
V_k\sim
\operatorname{Beta}
\left(
b_k(\gamma),
\sum_{h=k+1}^{K}b_h(\gamma)
\right).
\]
Write its nodes and weights as
\[
\{v_{kr},q_{kr}\}_{r=1}^{n_q}.
\]
These weights approximate expectations under the corresponding
Beta distribution and sum to one.\\

Form all combinations of the nodes across the $K-1$ Beta
dimensions. This gives $G=n_q^{K-1}$ joint nodes. If joint
node $g$ uses node $r_k(g)$ in dimension $k$, its weight is
\[
w_g=\prod_{k=1}^{K-1}q_{k,r_k(g)}.
\]

Apply the Beta-to-Dirichlet construction in Appendix~A to each
joint node to obtain $\mathbf u_g$. Then apply the fitted
scale transformation:
\[
\tau_{gk}
=
\frac{
\widehat\rho_k u_{gk}
}{
\sum_{h=1}^{K}\widehat\rho_h u_{gh}
},
\qquad k=1,\ldots,K.
\]
The resulting membership nodes $\boldsymbol\tau_g$ and
weights $w_g$ approximate expectations under $g_\gamma$:
\[
\mathbb E_{g_\gamma}[h(\boldsymbol\tau)]
\approx
\sum_{g=1}^{G}w_g h(\boldsymbol\tau_g).
\]

\subsection{Calculating the Tempered Posterior Mean}

From the expectation representation in Equation \eqref{eq:exp_rep},
\[
\widehat{\boldsymbol\tau}_i(\beta,\gamma)
=
\frac{
\mathbb E_{g_\gamma}
\left[
\boldsymbol\tau
L_{i,O}(\boldsymbol\tau)^\beta
D(\boldsymbol\tau)^{K(1-\gamma)}
\right]
}{
\mathbb E_{g_\gamma}
\left[
L_{i,O}(\boldsymbol\tau)^\beta
D(\boldsymbol\tau)^{K(1-\gamma)}
\right]
}.
\]
Applying the Gaussian quadrature rule to the numerator and
denominator gives
\[
\widehat{\boldsymbol\tau}_i(\beta,\gamma)
\approx
\frac{
\displaystyle
\sum_{g=1}^{G}
w_g\boldsymbol\tau_g
L_{i,O}(\boldsymbol\tau_g)^\beta
D(\boldsymbol\tau_g)^{K(1-\gamma)}
}{
\displaystyle
\sum_{g=1}^{G}
w_g
L_{i,O}(\boldsymbol\tau_g)^\beta
D(\boldsymbol\tau_g)^{K(1-\gamma)}
}.
\]

For each individual, define the normalised weights\footnote{
For numerical stability, calculate: $s_{ig}
=
\log w_g
+
\beta\log L_{i,O}(\boldsymbol\tau_g)
+
K(1-\gamma)\log D(\boldsymbol\tau_g)$. Writing $m_i=\max_g s_{ig}$, the normalised weights become
\[
\omega_{ig}
=
\frac{
\exp(s_{ig}-m_i)
}{
\sum_{h=1}^{G}\exp(s_{ih}-m_i)
}.
\]}
\[
\omega_{ig}(\beta,\gamma)
=
\frac{
w_g L_{i,O}(\boldsymbol\tau_g)^\beta
D(\boldsymbol\tau_g)^{K(1-\gamma)}
}{
\displaystyle
\sum_{h=1}^{G}
w_h L_{i,O}(\boldsymbol\tau_h)^\beta
D(\boldsymbol\tau_h)^{K(1-\gamma)}
}.
\]
The estimated membership vector is therefore
\[
\widehat{\boldsymbol\tau}_i(\beta,\gamma)
\approx
\sum_{g=1}^{G}
\omega_{ig}(\beta,\gamma)\boldsymbol\tau_g.
\]

For likelihood tempering, $\gamma=1$. The integration
distribution is then the fitted SD distribution, and the
correction involving $D$ equals one. Thus,
\[
\widehat{\boldsymbol\tau}_i(\beta,1)
\approx
\frac{
\displaystyle
\sum_{g=1}^{G}
w_g\boldsymbol\tau_g
L_{i,O}(\boldsymbol\tau_g)^\beta
}{
\displaystyle
\sum_{g=1}^{G}
w_g L_{i,O}(\boldsymbol\tau_g)^\beta
}.
\]
The nodes, quadrature weights and likelihood evaluations
can all be reused across candidate values of $\beta$.
Only the likelihood power changes.\\

At $\beta=0$, the likelihood contribution equals one.
Since the quadrature weights sum to one, the estimate reduces to
\[
\widehat{\boldsymbol\tau}_i(0,1)
\approx
\sum_{g=1}^{G}w_g\boldsymbol\tau_g,
\]
which approximates the mean of the fitted SD distribution.\\

For membership density tempering, $\beta=1$. Changing
$\gamma$ changes the shapes $\mathbf b(\gamma)$, so the
quadrature nodes and weights must be reconstructed.
The factor $D(\boldsymbol\tau_g)^{K(1-\gamma)}$ supplies
the remaining correction.

\section{Additional Simulations}
\label{app:add_sims} 

 \subsection{Sensitivity to profile separation}
\label{app:separation}

This additional experiment examines whether the benefit of
likelihood tempering depends on how different the profiles
are. When profiles have similar intensities, different
membership vectors can produce similar expected counts.
Memberships are therefore harder to distinguish from the
observed counts. Stronger separation makes the profiles
easier to distinguish.

\subsubsection{Simulation design}

We use the weak, moderate and strong separation settings
defined in Table~\ref{tab:profile_patterns}, corresponding to $\delta\in\{0.5,1,2\}$.
The profile intensities are rescaled using the same procedure
as in the main simulation study, so that $\mathbb E[\mu_{ij}]\approx m_j$
across separation levels and shape regimes. This keeps the
average count level approximately fixed while changing the
differences between profiles.\\

For each separation level, we consider both true shape
regimes and two count settings:
\[
\phi\in\{0,0.2\}.
\]
The count distribution is the Gamma-Poisson construction
used in Experiment~2, with
\[
\mathbb E[X_{ij}\mid\boldsymbol\tau_i]=\mu_{ij},
\qquad
\operatorname{Var}(X_{ij}\mid\boldsymbol\tau_i)
=
\mu_{ij}+\phi\mu_{ij}^{2}.
\]
Thus, $\phi=0$ gives ordinary Poisson counts, while
$\phi=0.2$ introduces overdispersion. The membership
distribution remains SD in both settings.\\

We compare three posterior-mean methods:
\begin{itemize}
    \item U: unrestricted SD with an ordinary Poisson
    likelihood;
    \item U+$\beta$: the same fitted unrestricted SD model,
    with $\beta$ selected using calibration individuals;
    \item NB: unrestricted SD with a fitted negative
    binomial observation distribution and no tempering.
\end{itemize}
U and U+$\beta$ use exactly the same fitted global
parameters. Their difference is therefore the likelihood
power used when estimating individual memberships.
The SD power is fixed at $\gamma=1$. All other settings follow the general simulation design as before.

\subsubsection{Results}

\paragraph{Tempering helps mainly under overdispersion,
with smaller average gains under strong separation.}
Table~\ref{tab:app_sep_powers} reports the average selected
$\beta$ and the test log-score difference: $\Delta_{\mathrm{score}}
=
\operatorname{Score}(\mathrm{U}+\beta)
-
\operatorname{Score}(\mathrm{U})$. Positive differences favour likelihood tempering.

\begin{table}[H]
\centering
\small
\setlength{\tabcolsep}{4pt}
\begin{tabular}{@{}llrrrl@{}}
\toprule
Truth & Separation & $\phi$
& Mean $\hat \beta$
& $\Delta_{\mathrm{score}}$
& Paired 95\% interval\\
\midrule
Above one & Weak     & 0
& 0.6725 & +0.00280 & $[-0.00071,\,0.00630]$\\
& Moderate & 0
& 1.0500 & -0.00139 & $[-0.00314,\,0.00035]$\\
& Strong   & 0
& 1.4000 & -0.00235 & $[-0.00755,\,0.00284]$\\
\addlinespace
& Weak     & 0.2
& 0.0300 & \textbf{+0.07691}
& $[0.04976,\,0.10406]$\\
& Moderate & 0.2
& 0.1450 & \textbf{+0.10199}
& $[0.02414,\,0.17983]$\\
& Strong   & 0.2
& 0.5200 & +0.03041
& $[-0.00690,\,0.06772]$\\
\midrule
Below one & Weak     & 0
& 0.8500 & -0.00026 & $[-0.00215,\,0.00163]$\\
& Moderate & 0
& 1.1750 & -0.00114 & $[-0.00636,\,0.00407]$\\
& Strong   & 0
& 1.0500 & -0.00166 & $[-0.00832,\,0.00500]$\\
\addlinespace
& Weak     & 0.2
& 0.2000 & +0.05811
& $[-0.00861,\,0.12483]$\\
& Moderate & 0.2
& 0.2900 & \textbf{+0.03186}
& $[0.01934,\,0.04437]$\\
& Strong   & 0.2
& 0.2700 & \textbf{+0.01493}
& $[0.00361,\,0.02625]$\\
\bottomrule
\end{tabular}
\caption{Selected likelihood powers and test log-score
differences across separation levels. Results are averages
over five repetitions. Bold differences have paired
95\% intervals entirely above zero.}
\label{tab:app_sep_powers}
\end{table}

With correctly specified Poisson counts, tempering provides
little benefit. All six intervals at $\phi=0$ include zero,
even though the average selected power is not always one.\\

With overdispersed counts, the average selected power is
below one in every setting, and all six average log-score
differences favour U+$\beta$. However, the intervals include
zero for above-one truth with strong separation and
below-one truth with weak separation.\\

The average benefit is smaller under strong separation
than under weak or moderate separation in both shape
regimes. This does not mean that the selected power must
increase steadily with separation. For example, under
below-one truth, the average powers are $0.20$, $0.29$
and $0.27$ for weak, moderate and strong separation,
respectively.

\paragraph{Average count prediction improves across
separation levels under overdispersion.}

Table~\ref{tab:app_sep_prediction} gives the test prediction
results at $\phi=0.2$. U+$\beta$ improves both the average
log score and count RMSE relative to U at every separation
level.

\begin{table}[H]
\centering
\small
\begin{tabular}{@{}llrrr@{}}
\toprule
Truth & Separation & U & U+$\beta$ & NB\\
\midrule
\multicolumn{5}{c}{Panel A: Mean log score}\\
\midrule
Above one & Weak
& -3.02255 & \textbf{-2.94565} & -2.96232\\
& Moderate
& -3.13228 & \textbf{-3.03029} & -3.02203\\
& Strong
& -3.11860 & \textbf{-3.08820} & -3.06335\\
\addlinespace
Below one & Weak
& -3.02173 & \textbf{-2.96362} & -2.96465\\
& Moderate
& -3.12219 & \textbf{-3.09033} & -3.06779\\
& Strong
& -3.05041 & \textbf{-3.03548} & -3.00033\\
\midrule
\multicolumn{5}{c}{Panel B: Count RMSE}\\
\midrule
Above one & Weak
& 4.4648 & \textbf{4.2825} & 4.3184\\
& Moderate
& 4.7189 & \textbf{4.5248} & 4.5079\\
& Strong
& 4.8780 & \textbf{4.8031} & 4.7548\\
\addlinespace
Below one & Weak
& 4.4871 & \textbf{4.3713} & 4.3726\\
& Moderate
& 4.8960 & \textbf{4.8133} & 4.7622\\
& Strong
& 5.3130 & \textbf{5.2582} & 5.1692\\
\bottomrule
\end{tabular}
\caption{Test prediction performance at $\phi=0.2$,
averaged over five repetitions. Higher log scores and
lower RMSE values are better. Bold entries identify the
better of U and U+$\beta$ (NB is shown as an unbolded
reference).}
\label{tab:app_sep_prediction}
\end{table}

The NB model has better average prediction performance
than U+$\beta$ under moderate and strong separation.
Under weak separation, U+$\beta$ has slightly better
average performance than NB. Although the NB observation
family is correct here, its parameters are estimated,
so it is not guaranteed to give the best prediction in
every sample.

\paragraph{Better expected-count recovery does not
imply better membership recovery.}

Table~\ref{tab:app_sep_recovery} separates recovery of
the true expected counts from recovery of memberships.
Tempering reduces expected-count RMSE in every setting.
It does not provide the same improvement in membership
RMSE.

\begin{table}[H]
\centering
\small
\setlength{\tabcolsep}{4pt}
\begin{tabular}{@{}llrrrrrr@{}}
\toprule
& & \multicolumn{3}{c}{$\mathrm{RMSE}_{\mu}$}
& \multicolumn{3}{c}{$\mathrm{RMSE}_{\tau}$}\\
\cmidrule(lr){3-5}
\cmidrule(lr){6-8}
Truth & Separation
& U & U+$\beta$ & NB
& U & U+$\beta$ & NB\\
\midrule
Above one & Weak
& 1.3134 & \textbf{0.6964} & 0.7851
& 0.1833 & \textbf{0.1821} & 0.3453\\
& Moderate
& 1.8825 & \textbf{1.2634} & 1.2209
& \textbf{0.1432} & 0.1466 & 0.2164\\
& Strong
& 1.8345 & \textbf{1.6520} & 1.5569
& \textbf{0.1118} & 0.1133 & 0.1200\\
\addlinespace
Below one & Weak
& 1.5785 & \textbf{1.1983} & 1.2103
& \textbf{0.2616} & 0.2713 & 0.3257\\
& Moderate
& 1.7265 & \textbf{1.6124} & 1.5220
& \textbf{0.2052} & 0.2165 & 0.1751\\
& Strong
& 2.1546 & \textbf{2.0241} & 1.8211
& \textbf{0.1229} & 0.1288 & 0.0924\\
\bottomrule
\end{tabular}
\caption{Recovery of expected counts and memberships
at $\phi=0.2$, averaged over five repetitions.
Lower values are better. Bold entries identify the
better of U and U+$\beta$ within each metric (NB remains an unbolded reference).}
\label{tab:app_sep_recovery}
\end{table}

U+$\beta$ has slightly lower membership RMSE than U
only for above-one truth with weak separation.
In the other five settings, membership RMSE is higher
after tempering. Thus, better count prediction should
not be interpreted as better recovery of the true
memberships. The calibration rule selects $\beta$ for
count prediction, rather than membership recovery. For both Poisson methods, membership RMSE decreases as
separation increases in these overdispersed settings.
This is consistent with more distinct profiles providing
more information about memberships.\\

The results suggest that likelihood tempering can improve
prediction under overdispersion across different levels
of profile separation. Its average log-score benefit is
smaller under strong separation. One possible explanation
is that more distinct profiles make membership estimation
less sensitive to count noise. However, global parameters
are also estimated from noisy training counts, so this
study alone cannot separate these two effects. The
mechanism study (Experiment 4 in Section \ref{sec:exp4} of the main study) examines them separately.

\subsection{Near-pure membership contamination}
\label{app:membership_misspecification}

This study examines whether tempering helps when the
membership distribution is misspecified, while the counts
remain Poisson. We gradually increase the proportion of
individuals whose memberships are close to a single profile.\\

The aim is to distinguish the benefits found under
misspecified count distributions from the benefits, if any,
under a misspecified membership distribution.

\subsubsection{Simulation design}

We use moderate profile separation, both starting shape
regimes and five repetitions. Sample sizes, calibration,
prediction and evaluation follow the general simulation
settings.

\paragraph{Generating the memberships.}

First, generate each individual's starting membership
vector from the SD distribution:
\[
\boldsymbol\tau_i^{(0)}
\sim
\operatorname{SD}(\mathbf a,\boldsymbol\rho).
\]
Independently of this vector, draw
\[
A_i\sim\operatorname{Bernoulli}(\varepsilon),
\qquad
C_i\sim\operatorname{Uniform}\{1,2,3\}.
\]
Here, $A_i$ determines whether the individual is modified,
and $C_i$ selects a profile with equal probability.\\

Let $\mathbf e_c$ be the vector assigning full membership
to profile $c$. For example,
\[
\mathbf e_1=(1,0,0),
\qquad
\mathbf e_2=(0,1,0),
\qquad
\mathbf e_3=(0,0,1).
\]
The final memberships are
\[
\boldsymbol\tau_i
=
\begin{cases}
\boldsymbol\tau_i^{(0)}, & A_i=0,\\[3pt]
0.1\boldsymbol\tau_i^{(0)}+0.9\mathbf e_{C_i},
& A_i=1.
\end{cases}
\]

Thus, unmodified individuals retain their SD memberships.
Modified individuals have at least $90\%$ membership in
the selected profile. For example, if $\boldsymbol\tau_i^{(0)}=(0.2,0.3,0.5)$ and $C_i=2$, then modification gives $\boldsymbol\tau_i=(0.02,0.93,0.05)$.\\

We consider
\[
\varepsilon\in\{0,0.1,0.25,0.5,0.75\}.
\]
At $\varepsilon=0$, the population follows the original
SD distribution. Increasing $\varepsilon$ increases the
expected proportion deliberately made near-pure.
The total proportion of near-pure individuals can be
larger than $\varepsilon$, because the original SD
distribution can also generate near-pure memberships. For $\varepsilon>0$, the population mixes the original
SD memberships with memberships concentrated near the
three profiles. We nevertheless fit a single SD
distribution to this population.

\paragraph{Generating the counts.}

After modifying the memberships, calculate
\[
\mu_{ij}
=
\exp\left\{
\sum_{k=1}^{3}\tau_{ik}\log\lambda_{kj}
\right\},
\]
and generate
\[
X_{ij}\mid\boldsymbol\tau_i
\sim\operatorname{Poisson}(\mu_{ij}).
\]
The profile intensities are held fixed as $\varepsilon$
changes. They are constructed using the starting SD
population, as in the general design. The population
average count can therefore change after memberships
are modified.\\

The same membership-generation mechanism is applied to
the training, calibration and test samples. The Poisson
count distribution remains correct throughout.

\paragraph{Methods compared.}

We compare the four main posterior-mean methods:
U, R, R+$\gamma$ and U+$\beta$.
R and R+$\gamma$ share the restricted global fit,
while U and U+$\beta$ share the unrestricted fit. Both global models are fitted from the training counts.
Their parameters are then held fixed while the powers
are calibrated and test memberships are estimated.
Calibration uses withheld-count prediction, as in the
main experiments.

\subsubsection{Results}

\paragraph{Increasing near-pure contamination does not
produce consistent predictive gains from tempering.}

Table~\ref{tab:app_membership_prediction} shows little
consistent predictive benefit from tempering.
R+$\gamma$ performs similarly to R, and U+$\beta$
performs similarly to U. Increasing the proportion
of near-pure individuals does not produce a clear
advantage for either calibrated power.

\begin{table}[H]
\centering
\small
\setlength{\tabcolsep}{4pt}
\begin{tabular}{@{}llrrrr@{}}
\toprule
Starting shapes & $\varepsilon$
& U & R & R+$\gamma$ & U+$\beta$\\
\midrule
\multicolumn{6}{c}{Panel A: Mean log score}\\
\midrule
Above one & 0.00
& -2.37162 & -2.37089 & \textbf{-2.37076} & -2.37302\\
& 0.10
& \textbf{-2.36755} & -2.37070 & -2.37227 & -2.36887\\
& 0.25
& -2.35351 & -2.35343 & \textbf{-2.35305} & -2.35380\\
& 0.50
& \textbf{-2.40139} & -2.41128 & -2.41063 & -2.40143\\
& 0.75
& -2.38554 & -2.40384 & -2.40555 & \textbf{-2.38549}\\
\addlinespace
Below one & 0.00
& -2.34308 & \textbf{-2.34225} & -2.34505 & -2.34422\\
& 0.10
& \textbf{-2.33801} & -2.34001 & -2.34261 & -2.34160\\
& 0.25
& -2.35072 & -2.35235 & -2.35286 & \textbf{-2.34998}\\
& 0.50
& \textbf{-2.36715} & -2.37511 & -2.37700 & -2.36955\\
& 0.75
& \textbf{-2.32577} & -2.35559 & -2.35623 & -2.32749\\
\midrule
\multicolumn{6}{c}{Panel B: Count RMSE}\\
\midrule
Above one & 0.00
& 2.8342 & 2.8322 & \textbf{2.8300} & 2.8388\\
& 0.10
& \textbf{2.8470} & 2.8605 & 2.8630 & 2.8491\\
& 0.25
& \textbf{2.7948} & 2.7962 & 2.7961 & 2.7983\\
& 0.50
& \textbf{2.9718} & 2.9959 & 2.9920 & 2.9754\\
& 0.75
& 2.9406 & 3.0015 & 3.0043 & \textbf{2.9379}\\
\addlinespace
Below one & 0.00
& 2.7611 & \textbf{2.7591} & 2.7717 & 2.7638\\
& 0.10
& \textbf{2.7841} & 2.7897 & 2.7972 & 2.7957\\
& 0.25
& \textbf{2.8212} & 2.8282 & 2.8290 & 2.8230\\
& 0.50
& \textbf{2.8689} & 2.8893 & 2.8934 & 2.8783\\
& 0.75
& \textbf{2.7685} & 2.8655 & 2.8687 & 2.7757\\
\bottomrule
\end{tabular}
\caption{Prediction under near-pure membership
contamination, averaged over five repetitions.
Higher log scores and lower count RMSE values are
better. Bold entries identify the best average
within each row.}
\label{tab:app_membership_prediction}
\end{table}

At higher contamination levels, the larger differences
are between restricted and unrestricted fits.
Unrestricted methods have better average predictions,
while tempering does little to close this gap.

\paragraph{Powers can move away from one without
giving clear log-score improvements.}
Table~\ref{tab:app_membership_powers} reports the average
selected powers and paired log-score changes.

\begin{table}[H]
\centering
\scriptsize
\setlength{\tabcolsep}{3pt}
\begin{tabular}{@{}llrrrr@{}}
\toprule
Starting shapes & $\varepsilon$
& Mean $\widehat\gamma$
& Mean $\widehat\beta$
& R+$\gamma$ minus R [95\% interval]
& U+$\beta$ minus U [95\% interval]\\
\midrule
Above one & 0.00 & 1.3250 & 1.0500
& +0.00013 [-0.00419, 0.00445]
& -0.00139 [-0.00314, 0.00035]\\
& 0.10 & 0.8083 & 1.0500
& -0.00157 [-0.00476, 0.00161]
& -0.00132 [-0.00386, 0.00123]\\
& 0.25 & 1.2833 & 0.7625
& +0.00037 [-0.00087, 0.00162]
& -0.00029 [-0.00434, 0.00376]\\
& 0.50 & 1.7167 & 0.9000
& +0.00064 [-0.00207, 0.00336]
& -0.00004 [-0.00175, 0.00168]\\
& 0.75 & 2.1250 & 0.4750
& -0.00170 [-0.00309, -0.00031]
& +0.00005 [-0.00654, 0.00664]\\
\addlinespace
Below one & 0.00 & 1.5833 & 1.1750
& -0.00279 [-0.00929, 0.00371]
& -0.00114 [-0.00636, 0.00407]\\
& 0.10 & 2.1333 & 0.9375
& -0.00260 [-0.00664, 0.00144]
& -0.00360 [-0.00891, 0.00171]\\
& 0.25 & 1.0667 & 0.5125
& -0.00051 [-0.00390, 0.00288]
& +0.00074 [-0.00334, 0.00482]\\
& 0.50 & 1.9167 & 0.6100
& -0.00189 [-0.00657, 0.00279]
& -0.00240 [-0.00694, 0.00215]\\
& 0.75 & 0.9333 & 0.9000
& -0.00065 [-0.00216, 0.00087]
& -0.00172 [-0.00630, 0.00287]\\
\bottomrule
\end{tabular}
\caption{Average selected powers and paired test
log-score changes over five repetitions.
Intervals are 95\% $t$ intervals based on the five
repetition-level differences. Each calibrated method
is compared with its corresponding ordinary method.}
\label{tab:app_membership_powers}
\end{table}

Neither power provides a clear log-score improvement
in any setting. Every $\beta$ interval includes zero.
For $\gamma$, the intervals also include zero except
under above-one starting shapes at $\varepsilon=0.75$,
where the interval indicates a small loss.\\

The selected powers do not follow a common pattern
as contamination increases. Some average $\beta$
values are below one even though the counts are
generated from the Poisson distribution.
A selected power below one therefore does not, by
itself, establish that the count distribution is
misspecified.

\paragraph{Tempering provides little consistent benefit
for expected-count or membership recovery.}

Table~\ref{tab:app_membership_recovery} shows that
tempering also provides little consistent benefit
for recovery at $\varepsilon=0.75$.

\begin{table}[H]
\centering
\small
\begin{tabular}{@{}llrr@{}}
\toprule
Starting shapes & Method
& $\mathrm{RMSE}_{\mu}$
& $\mathrm{RMSE}_{\tau}$\\
\midrule
Above one & U
& \textbf{0.8178} & 0.0770\\
& R
& 1.0289 & 0.1430\\
& R+$\gamma$
& 1.0290 & 0.1428\\
& U+$\beta$
& 0.8344 & \textbf{0.0755}\\
\addlinespace
Below one & U
& \textbf{0.7607} & \textbf{0.0810}\\
& R
& 0.9956 & 0.1520\\
& R+$\gamma$
& 1.0003 & 0.1522\\
& U+$\beta$
& 0.7801 & 0.0827\\
\bottomrule
\end{tabular}
\caption{Recovery under near-pure membership
contamination at $\varepsilon=0.75$, averaged over
five repetitions. Lower values are better.
Bold entries identify the best average within
each starting shape regime and metric.}
\label{tab:app_membership_recovery}
\end{table}

Calibrating $\gamma$ barely changes membership error
and does not improve average expected-count recovery.
Its paired membership-error intervals include zero
throughout the study. Calibrating $\beta$ slightly improves membership
recovery under above-one starting shapes, with a
paired interval supporting this reduction.
However, this benefit does not extend to below-one
starting shapes. \\

Together with the prediction results, these findings
suggest that changing the powers offers little
additional benefit under near-pure membership
contamination. The occasional improvement in one
measure does not translate into a consistent
improvement across measures or shape regimes.\\

To conclude, the study finds little
consistent predictive benefit from calibrating
either power under this form of membership
misspecification. Tempering does not automatically
solve the problem of fitting a single SD distribution
to a population containing many near-pure individuals. The benefits of
tempering under misspecified count distributions
also do not automatically extend to misspecified
membership distributions.

\bibliographystyle{unsrtnat}

\bibliography{main}

\end{document}